\documentclass[11pt]{article}
\usepackage[a4paper,margin=1in]{geometry}
\usepackage{amsmath,amssymb,amsthm}
\usepackage{microtype}
\usepackage{booktabs,tabularx,array,tikz}
\usepackage{fancyhdr}
\usepackage[hidelinks]{hyperref}
\numberwithin{equation}{section}
\newtheorem{theorem}{Theorem}[section]
\newtheorem{lemma}[theorem]{Lemma}
\newtheorem{proposition}[theorem]{Proposition}
\newtheorem{corollary}[theorem]{Corollary}
\newtheorem{remark}[theorem]{Remark}
\definecolor{ink}{HTML}{182734}
\definecolor{teal}{HTML}{126662}
\title{Conditional and Unconditional Superlinear\\Gate Lower Bounds for the Quantum Fourier Transform}
\author{Ziyuan Dong$^{1}$ and Xiang Fan$^{2,*}$\\[0.5ex]
\small $^{1}$Institute of Quantum Computing and Software, School of Computer Science and Engineering,\\
\small Sun Yat-sen University, Guangzhou 510006, China\\
\small $^{2}$School of Mathematics, Sun Yat-sen University, Guangzhou 510275, China\\[0.5ex]
\small E-mail: \href{mailto:dongzy5@mail2.sysu.edu.cn}{dongzy5@mail2.sysu.edu.cn} (Z. Dong)\\
\small \href{mailto:fanx8@mail.sysu.edu.cn}{fanx8@mail.sysu.edu.cn} (X. Fan)\\
\small $^{*}$Corresponding author: Xiang Fan}
\date{}
\hypersetup{bookmarksnumbered=true,bookmarksopen=true,bookmarksopenlevel=1,
pdftitle={Conditional and Unconditional Superlinear Gate Lower Bounds for the Quantum Fourier Transform},pdfauthor={Ziyuan Dong and Xiang Fan}}

\newcommand{\Z}{\mathbb Z}
\newcommand{\C}{\mathbb C}
\newcommand{\Q}{\mathbb Q}
\newcommand{\F}{\mathbb F}

\newcommand{\ket}[1]{\lvert #1\rangle}
\newcommand{\rank}{\operatorname{rank}}
\newcommand{\tw}{\operatorname{tw}}
\newcommand{\crs}{\operatorname{cr}}
\newcommand{\osc}{\operatorname{osc}}

\newcommand{\oairef}[2]{%
  {\frenchspacing\spaceskip=0.29em minus 0.12em
   \href{https://github.com/openai/math/blob/main/preprints/#1/paper.pdf}{#2}.
   {\footnotesize OpenAI Math Release preprint}}\newline
  \href{https://github.com/openai/math/blob/main/preprints/#1/paper.pdf}%
       {{\footnotesize\ttfamily OAI:#1}}~(2026)}
\newcommand{\proofstep}[1]{\par\smallskip\noindent\emph{#1.}\enspace}
\newcommand{\E}{\mathbb E}

\newcommand{\op}{\mathrm{op}}

\newcommand{\ii}{\mathrm i}
\newcommand{\ee}{\mathrm e}
\newcommand{\Tr}{\operatorname{Tr}}
\newcommand{\diag}{\operatorname{diag}}
\newcommand{\norm}[1]{\lVert #1\rVert}

\begin{document}
\maketitle

\begin{abstract}
Under variable-count Weak \#ETH, we prove a superlinear lower bound
of $\Omega(n\sqrt{\log n})$ two-qubit gates for the exact $n$-qubit
quantum Fourier transform (QFT) with arbitrary connectivity and
unlimited clean ancillas. With Zhou's upper bound, we obtain the
optimal total gate count $n(\log n)^{1/2+o(1)}$ with
unit-cost exact rotations. Our lower bound extends additively to cyclic
transforms of different orders.

At diamond-norm error $2^{-n^{1/3}}$ topology yields an unconditional
$\Omega(\log n)$ separation. Mele, Eisert and Bittel use $O(n)$
quantum operations with arbitrary connectivity. With product ancillas,
trace-preserving circuits whose time-unfolded quantum graph is planar
on every branch need $\Omega(n\log n)$ two-qubit operations even in
expectation on the maximally mixed input. This bound also holds at
$2^{-n}$. At fixed error in $(0,1)$ it is $\Omega(n\log\log n)$.

We prove an exponential strong converse and a sharp asymptotic
threshold for entangled resources. With a free joint state on at
most $(2-\delta)n$ qubits for fixed $0<\delta\le1$, the bounds
persist and linear cost per branch forces the diamond error to approach two
exponentially. At fixed error, linear expected planar cost requires
at least $2n-o(n)$ resource qubits. A $2n$-qubit QFT Choi state allows
deterministic exact synthesis on a line with $O(n)$ two-qubit operations
and classical feedforward.

With product ancillas and postselection, optimal planar size and
nearest-neighbor depth on a line are $\Theta(n\log\log n)$ and
$\Theta(\log\log n)$ at fixed conditional trace-norm error in $(0,1)$.
Success may be exponentially rare. For bounded-degree trees the
optimal bond dimension at fixed relative Frobenius or absolute
operator-norm error in $(0,1)$ is $\Theta(\log n/\log\log n)$.
Deleting controlled rotations totaling at least $2\pi$ makes the
standard circuit perfectly distinguishable from the QFT.
\end{abstract}


\section{Introduction and main results}\label{sec:intro}

Scott Aaronson~\cite{aar} asked whether the exact quantum Fourier
transform (QFT) on $n$ qubits can be implemented with $O(n)$ gates.
The textbook circuit~\cite[Sec.~5.1]{nc} uses $n$ Hadamard gates,
$n(n-1)/2$ controlled rotations and at most $\lfloor n/2\rfloor$
swaps. We show that under Weak \#ETH, every exact circuit needs
$\Omega(n\sqrt{\log n})$ two-qubit gates, even if one-qubit gates
are free. For approximate synthesis we show that the topology of
the circuit matters even at constant error. The full QFT requires
$\Omega(n\log\log n)$ two-qubit gates on planar time-unfolded graphs,
without any counting assumption.

How much shared entanglement would it take to recover linear size
on a plane? We prove that the circuit must receive at least
$2n-o(n)$ qubits in a joint resource state. A specific resource on
$2n$ qubits suffices even for deterministic exact implementation
(Theorem~\ref{thm:resource}). In this comparison the resource is
supplied before the computation and its preparation is free.

Our reduction for the exact lower bound uses three copies of a QFT tensor network to realize
every cyclic shift of $\lfloor n/2\rfloor$ bits on a fixed graph.
To bound its size, we apply OpenAI's geometric methods for the
asymptotic spectrum of tensors~\cite{mm,geo,hc}. We extend the
uniform destinations lemma to handle registers of unequal widths
on the same circuit graph.

For $N\ge2$ let $\zeta_N=\exp(2\pi i/N)$ and write
\begin{equation}\label{eq:fourier}
 F_N\ket{x}=N^{-1/2}\sum_{y=0}^{N-1}\zeta_N^{xy}\ket y
 \qquad(0\le x<N).
\end{equation}
We use $d=\lceil\log N\rceil$ qubits with the ordinary binary
encoding. We write $\log$ for base two and $\ln$ for the natural logarithm. A circuit must implement the
map coherently on the span of the valid labels, up to a global phase.
It may act arbitrarily on the orthogonal complement.

\subsection{Gate bounds}

The lower bounds count two-qubit gates, denoted by $S_2$. We allow
arbitrary one- and two-qubit unitaries, all-to-all connectivity and
any number of clean ancillas returned to zero. Single-qubit gates
are free. We impose no uniformity or computability restriction on the
gate entries. For upper bounds we count \emph{all} one- and two-qubit
gates, including uncomputation. We allow exact rotations at unit cost
when their angles can be computed to $b$ bits of precision in time
polynomial in the input width and $b$. The classical circuit generator
runs in polynomial time.

We use the weak counting exponential time hypothesis
(\emph{Weak \#ETH}) in the variable-count formulation of~\cite{sh}. For every fixed $0<\eta<1$, there is no deterministic
algorithm that counts the satisfying assignments of every $3$-CNF
with $v$ variables and input length $s$ in time
\begin{equation}\label{eq:power}
 2^{O(v^{1-\eta})}\operatorname{poly}(s).
\end{equation}
A saving by a power of $\log v$ in the exponent, as in~\cite{eth},
is consistent with this hypothesis. Decision Weak ETH implies the
counting hypothesis, since an exact count decides satisfiability.

\begin{theorem}[Direct sum for cyclic transforms]\label{thm:cond}
Assume Weak \#ETH. There is an absolute $c>0$ such that every joint
circuit implementing $\bigotimes_{i=1}^b F_{N_i}$ satisfies
\begin{equation}\label{eq:lower}
 S_2\ \ge\ c\sum_{i=1}^b d_i\sqrt{\log d_i},
 \qquad d_i=\lceil\log N_i\rceil,\quad N_i\ge2 .
\end{equation}
For exact adaptive implementations with product ancillas, even
with postselection, the same bound holds on every successful branch
whose operation is nonzero on the valid input subspace.
\end{theorem}

For $b$ transforms of order $2^n$, the lower bound is
$\Omega(bn\sqrt{\log n})$. The factor $b$ matters because gates
can connect different registers. Applying the single-register
bound to each register in turn gives only the maximum of the
individual lower bounds. Theorem~\ref{thm:cond} gives their sum up to a constant,
even when the orders share factors. A factor with $N_i=2$
contributes zero because a Hadamard gate is free.

To specify the truncation, write $x=\sum_i2^i x_i$ and
$y=\sum_j2^{n-1-j}y_j$. The reversed indexing of the output pairs
the bits that meet in a Hadamard gate. For $1\le L\le n$ set
\begin{equation}\label{eq:band}
 (U_{n,L})_{y,x}=2^{-n/2}
 \exp\!\left(2\pi i\!\!\sum_{\substack{0\le i\le j<n\\ j-i<L}}
              \frac{x_i y_j}{2^{j-i+1}}\right).
\end{equation}
Thus $U_{n,n}=F_{2^n}$. The transform $U_{n,L}$ is the unitary obtained
by omitting the smaller rotations in the usual circuit~\cite{cop}.
Processing $j$ from $n-1$ down to zero gives the diagonal term
$i=j$ from the Hadamard and the other retained terms from controlled
phases on the unprocessed bits. Any required output permutation
costs at most $O(n)$ additional gates.

\begin{theorem}[A prescribed cutoff]\label{thm:band}
Under Weak \#ETH every exact implementation of
$\bigotimes_i U_{n_i,L_i}$ requires
\begin{equation}\label{eq:bandlower}
 S_2=\Omega\!\left(\sum_i n_i\sqrt{\log L_i}\right).
\end{equation}
For every fixed $\delta>0$, $U_{n,L}$ has a uniform exact circuit
with $O_\delta(n(1+\log L)^{1/2+\delta})$ elementary gates in the
rotation model above.
\end{theorem}

Theorem~\ref{thm:band} concerns exact synthesis of a specified unitary.
How large must $L$ be to approximate the full QFT? Write $\mathcal F_n$
and $\mathcal U_{n,L}$ for the channels of $F_{2^n}$ and $U_{n,L}$.
We use the diamond norm without a factor of $1/2$.
Proposition~\ref{prop:omitted} gives
\[
 \|\mathcal F_n-\mathcal U_{n,L}\|_\diamond
 =\Theta\!\left(\min\{1,(n-L)2^{-L}\}\right).
\]
In fact the distance equals two whenever $n-L\ge2^L+1$.
More generally, deleting any set of controlled rotations with
total angle at least $2\pi$ makes the channels perfectly
distinguishable in one use. For fixed $\alpha>0$, the least
cutoff achieving error $n^{-\alpha}$
is $(1+\alpha)\log n+O(1)$. Under Weak \#ETH, exact synthesis of
\emph{any} such sufficiently accurate cutoff therefore requires
$\Omega(n\sqrt{\log\log n})$ two-qubit gates. The cost can be lower
when the circuit may choose how to approximate the QFT.

\subsection{Upper bounds and the optimal logarithmic exponent}

Cleve and Watrous~\cite{cw} reduced exact QFT synthesis to fast
multiplication. Kahanamoku-Meyer and Yao~\cite{kmy} obtained size
$O_\epsilon(n^{1+\epsilon})$ for each $\epsilon>0$ without ancillas.
Kayal et al.~\cite[Theorem~1.1]{kay} showed that an
$O(n(\log n)^\alpha)$ bound for multiplication gives the same
upper bound for the exact QFT when $\alpha>0$ is fixed. Using the multiplication algorithm
of~\cite{mult}, Zhou~\cite[Proposition~3 and Corollary~5]{zhou}
obtained polynomial-time uniform circuits of size
$O_\delta(n(\log n)^{1/2+\delta})$ for both tasks, for every
fixed $\delta>0$. Our lower bound is independent of these
constructions.

Two constructions extend this gate count. A rotation cutoff discards
terms of a binary product before carries propagate.
Section~\ref{sec:upper} corrects the carries to reproduce exactly
the phases in~\eqref{eq:band}. For an arbitrary order $N$,
Appendix~\ref{sec:mod-upper} adapts the Fourier-state decoding method
of Mosca and Zalka~\cite{mz}. It uses at most three calls to a
power-of-two QFT or its inverse, a constant number of multiplications
and linear additional work.

There is a related lower bound for the classical linear circuit
computing a length-$N$ Fourier transform~\cite{dft}. Its gates form
weighted sums of two field elements. A quantum gate on two of the
$d$ qubits can update $\Theta(N)$ amplitudes at once. Thus a bound
of $\Omega(N\sqrt{\log N})$ in the linear circuit model would yield
only $\Omega(\sqrt d)$ by direct gate simulation even without
ancillas. Our proof instead tracks the destinations of
individual input bits. Table~\ref{tab:bounds} summarizes the gate bounds.

\begin{table}[ht]
\centering\small
\renewcommand{\arraystretch}{1.19}
\begin{tabular}{@{}lll@{}}
\toprule
Transform & Two-qubit lower bound & Elementary-gate upper bound\\
\midrule
$F_N$, $d=\lceil\log N\rceil$ & $\Omega(d\sqrt{\log d})$ &
$O_\delta(d(1+\log d)^{1/2+\delta})$\\
$U_{n,L}$, $2\le L\le n$ & $\Omega(n\sqrt{\log L})$ &
$O_\delta(n(1+\log L)^{1/2+\delta})$\\
$U_{n,L}$, planar, $2\le L\le n$ & $\Omega(nL)$ & $O(nL)$\\
$F_N$, planar & $\Omega(d^2)$ & $O(d^2)$\\
\bottomrule
\end{tabular}
\caption{Exact synthesis. The first two lower bounds assume Weak
\#ETH. The planar rows concern the time-unfolded circuit graph with
freely placed terminals. All upper bounds use exact rotations.}
\label{tab:bounds}
\end{table}

\begin{corollary}[Logarithmic exponent]\label{cor:exp}
Let $C(U)$ be the minimum total number of one- and two-qubit gates
for $U$ in the exact rotation model above. Under Weak \#ETH,
with $d=\lceil\log N\rceil$,
\[
 \lim_{N\to\infty}\frac{\log(C(F_N)/d)}{\log\log d}=\frac12,
 \qquad
 \lim_{\substack{L\to\infty\\n\ge L}}
       \frac{\log(C(U_{n,L})/n)}{\log\log L}=\frac12 .
\]
\end{corollary}
\begin{proof}
Both ratios have lower limit at least $1/2$ by
Theorems~\ref{thm:cond} and~\ref{thm:band}, since the total
includes every two-qubit gate.

For the upper limit, fix $\delta>0$. By Table~\ref{tab:bounds},
for all sufficiently large $d$ we have
\[
 \frac{\log(C(F_N)/d)}{\log\log d}
 \le \frac12+\delta+\frac{\log K_\delta}{\log\log d}
\]
for a constant $K_\delta$. Taking the upper limit as $d\to\infty$
eliminates the last term. Since this holds for every fixed
$\delta>0$, the upper limit is at most $1/2$. The same argument
applies to the second limit uniformly in $n\ge L$.
\end{proof}

For $N=2^n$ the first limit reads
$C(F_{2^n})=n(\log n)^{1/2+o(1)}$. Here $o(1)$ describes how the
exponent of the minimum gate count approaches $1/2$. The constants
in Zhou's upper bound can depend on $\delta$, so the bound leaves
open whether $O(n\sqrt{\log n})$ gates suffice.

\subsection{Tensor geometry and the direct sum bound}

A single shift is easy if we can choose the wiring after learning
the shift. Lemma~\ref{lem:shift} fixes the wiring first, as in the
shift problem studied by Tomar~\cite[Section~5.8]{tomar}. Choosing a
cyclic shift of $h$ bits uniformly at random gives each input $h$
equally likely destinations.

In a spectral space, a binary wire costs the distance between its
endpoints. The sum of the distances from inputs to their assigned
outputs cannot exceed the total length of the network edges.
Over a field without ports, OpenAI's uniform destinations
lemma~\cite[Lemma~4.1]{mm} gives a size lower bound of
$\Omega(r\sqrt{\log q})$ for a fixed trivalent topology supporting
a distribution of permutations of $r$ bits in which each input
has $q$ equally likely destinations.
Weak \#ETH rules out ports over $\C$ (Proposition~\ref{prop:count}).

We extend this bound to $\Omega(\sum_j\sqrt{\log q_j})$ when input
$j$ has $q_j$ equally likely destinations. We apply the entropy
bound~\cite[Corollary~5.2]{hc} to mixtures of distributions and use
minimax to find one spectral placement for all inputs and destination
sets (Lemma~\ref{lem:metric} and Corollary~\ref{cor:price}).
Each block of $h_i$ bits thus contributes $h_i\sqrt{\log h_i}$ to the sum.
Relabeling Galois-conjugate copies of the network at each register
boundary lets us choose the shifts independently even when the
orders share factors (Lemma~\ref{lem:joint}).

\subsection{What planarity adds}

When the circuit graph is planar, we can prove a quadratic
lower bound for the full QFT without Weak \#ETH. Draw a vertex
for each two-qubit gate and each data input and output. Join successive
vertices on a wire, ignoring one-qubit gates. The graph is planar
if it can be drawn so that edges meet only at common endpoints.
For example, gates between adjacent qubits on a line give a planar
graph, with time along the other axis. A swap counts as a gate.

Let $S$ be the number of vertices. Since each vertex meets at
most four wires, the planar separator theorem~\cite{lt} gives a
cut with at least $n/3$ inputs on each side and only $O(\sqrt S)$
crossing wires.

Group the input and output bits on one side into a row index and
the rest into a column index. If $k$ wires cross the cut, summing
over their binary values expresses the matrix as a sum of at most
$2^k$ matrices of rank at most one. For the full QFT,
Theorem~\ref{thm:rank} gives a rank of at least $2^{n/3}$ for
this cut, regardless of where the outputs lie. Hence
$n/3\le k=O(\sqrt S)$. As only $2n$ vertices are terminals, the
circuit requires $\Omega(n^2)$ two-qubit gates. A nearest-neighbor
construction on a line attains this order~\cite{maslov}.

Section~\ref{sec:graphs} uses repeated separators to obtain the
tight $\Theta(nL)$ bound for all cutoffs $2\le L\le n$.
Appendix~\ref{sec:trees} gives the corresponding bounds on tensor
layouts. Appendix~\ref{sec:barrier} shows why even all the cut rank
lower bounds together cannot rule out linear-size circuits with
unrestricted connectivity.

\subsection{Approximation and circuit topology}\label{sec:intro-approx}

Mele, Eisert and Bittel~\cite[Secs.~V--VI]{meb-adaptive} give an
adaptive circuit using $O(n+\log^3(n/\varepsilon))$ elementary
quantum operations at diamond-norm error $\varepsilon$.
Thus linear size suffices even at error $2^{-n^{1/3}}$. Their companion
preprint~\cite[Theorem~I.1 and Eq.~(3)]{meb-unitary} reports a unitary
construction of size $O(n+\log(1/\varepsilon))$ with the auxiliary
qubits discarded at the end. Both constructions allow unrestricted
connectivity. What happens if the time-unfolded graph is planar?

For approximation we allow product ancillas, discards and classical
feedforward. We use the finite circuits of Section~\ref{sec:gatebranch}
and require the implemented channel $\mathcal E$ to be trace preserving.
For a fixed sequence of measurement outcomes, draw only the quantum
wires, as in Section~\ref{sec:graphs}. We call a circuit planar if
every such branch has a planar graph. This condition concerns the
entire computation. A planar hardware coupling graph alone does not
imply it.

\begin{theorem}[Approximation on planar graphs]\label{thm:apx}
Let $0<\varepsilon\le\varepsilon_0$ for a fixed $\varepsilon_0<2$.
A planar circuit with $\|\mathcal E-\mathcal U_{n,L}\|_\diamond
\le\varepsilon$, $2\le L\le n$, requires
\[
 \Omega\!\left(n\min\{L,\log\log(n/\varepsilon)\}\right)
\]
two-qubit operations, even in expectation on the maximally mixed
input. For the full QFT this gives $\Omega(n\log\log n)$ at fixed
error and $\Omega(n\log n)$ at error $2^{-n}$. These lower bounds
are unconditional.
\end{theorem}

\begin{corollary}[Unconditional separation by topology]\label{cor:toposep}
Let $C_{\rm all}(n,\varepsilon)$ and $C_{\rm pl}(n,\varepsilon)$
denote the infima of the expected two-qubit operation counts on the
maximally mixed input for approximating $\mathcal F_n$ to diamond
error at most $\varepsilon$, with unrestricted and planar time-unfolded graphs,
respectively. Both models allow the adaptive operations above.
Fix $0<\varepsilon_0<1$ and put $\varepsilon_n=2^{-n^{1/3}}$.
Uniformly for $\varepsilon_n\le\varepsilon\le\varepsilon_0$,
\[
 C_{\rm all}(n,\varepsilon)=\Theta(n),\qquad
 C_{\rm pl}(n,\varepsilon)=\Omega\!\left(n\log\log(n/\varepsilon)\right).
\]
In particular, at error $\varepsilon_n$ we obtain the unconditional bounds
\[
 C_{\rm pl}(n,\varepsilon_n)=\Omega(n\log n),\qquad
 \frac{C_{\rm pl}(n,\varepsilon_n)}{C_{\rm all}(n,\varepsilon_n)}
 =\Omega(\log n).
\]
For each fixed $\alpha>0$ and $n^{-\alpha}\le\varepsilon\le\varepsilon_0$,
the planar cost lies between $c_0n\log\log n$ and $c_\alpha n\log n$
for some positive constants $c_0,c_\alpha$ and all sufficiently large $n$.
All these bounds also hold for worst-case gate counts.
\end{corollary}

We prove the separation in Section~\ref{sec:approx}.
For a prescribed target $U_{n,L}$ with $2\le L=O(\log\log n)$,
Theorems~\ref{thm:apx} and~\ref{thm:graph} give the tight planar
bound $\Theta(nL)$ even at fixed error.

The difficulty is that a small change to a matrix can remove many
small singular values. For example, the QFT admits accurate matrix
product approximations along the usual ordering of the paired
digits~\cite{csw,cl}. We find many disjoint parts of the circuit
whose boundaries carry too few bits. In each part we retain a small
set of matched digits and bound the loss in overlap caused by the
rank constraint. We choose the sets far enough apart that these
losses accumulate. Section~\ref{sec:approx} proves the result for
joint circuits and gives bounds in terms of genus and crossing
number. In particular, with a linear gate budget on every planar
branch, the diamond distance from the full QFT approaches its
maximum value of two exponentially fast
(Corollary~\ref{cor:strong}). Section~\ref{sec:cones} studies depth
when both quantum and classical signals are subject to locality.

One can already see the strong converse on product inputs.
Choose each qubit uniformly and independently from the four
eigenstates of $X$ and $Z$. Under the same linear budget, the
probability of passing the projection onto the ideal output is
exponentially small on average (Proposition~\ref{prop:bb}).
We extend the size bound and the strong converse to circuits
with shared entanglement in Theorem~\ref{thm:resource}.

\subsection{Postselection, tensor approximation and depth}\label{sec:intro-post}

How small can a planar circuit be if it only has to succeed with
positive probability? Let $U=F_{2^n}$, $n\ge2$, and let $\mathcal S$
be the sum of the operations associated with all successful records.
For every pure input state $\psi$ we require
\[
 p(\psi)=\operatorname{Tr}\mathcal S(\psi)>0,\qquad
 \left\|\frac{\mathcal S(\psi)}{p(\psi)}-U\psi U^\dagger\right\|_1
 \le\varepsilon.
\]
We impose no uniform lower bound on $p(\psi)$. We allow finite
adaptive circuits of one- and two-qubit instruments with finitely
many outcomes, product ancillas and discards. Success may depend
on the entire classical record. For $0<\varepsilon\le\varepsilon_0<1$
with $\varepsilon_0$ fixed, set
\begin{equation}\label{eq:postscale}
 W=\ln(2n/\varepsilon),\qquad h=\min\{n,\ln(2+W)\}.
\end{equation}

\begin{theorem}[Optimal planar size with postselection]\label{thm:posttight}
If every successful branch is planar, the optimal two-qubit operation
count is $\Theta(nh)$, both in the worst case over successful
records and in expectation on $I/2^n$ conditional on success.
A nearest-neighbor circuit on a line attains the upper bound with
one successful record of probability at least $\exp(-O(n))$ on
every input. Its error guarantee also holds with a reference system.
\end{theorem}

Corollary~\ref{cor:post} gives the lower bound. Appendix~\ref{app:elementary}
gives a second proof for the full binary transform.
For the upper bound, Section~\ref{sec:gaussian} expresses the QFT
approximately as a finite sum over a complex grid. Its local
factors can be implemented by two-qubit operations, up to an
overall scalar. This scalar disappears upon conditioning but
affects the probability of success. The count covers only a successful trial. On failure, the original
input may be lost.

The same construction gives a planar tensor network of optimal
size. To minimize the largest bond dimension we use a different
construction based on Taylor coefficients.

\begin{theorem}[Optimal approximate bond dimension]\label{thm:apptree}
Fix $\Delta\ge3$ and suppose $\ln W=o(n)$. Among tree tensor
networks of maximum degree at most $\Delta$ that approximate $U$
to error at most $\varepsilon$, the least possible maximum bond
dimension is
\[
 \Theta_\Delta(W/\ln W).
\]
The result holds for relative Frobenius error and for absolute
operator-norm error. The $2n$ binary legs may be assigned to the
leaves in any order, one per leaf, with no physical legs at
internal vertices. Bonds incident to leaves count. The same
optimum up to constant factors holds for tensor trains optimized
over all orders of the individual legs and for matrix product
operators (MPOs) in the usual paired order.
\end{theorem}

For the usual paired order, Proposition~\ref{prop:leading} sharpens
the relative Frobenius bound to $(1+o(1))M/(2\ln M)$, where
$M=\ln(n/\varepsilon^2)$. In particular, even a change of tree and
leg order cannot keep the bond dimension bounded at fixed global
error. The proof in Section~\ref{sec:aptree} locates many disjoint
sets of digits on which the layout forces an approximation loss.

\begin{theorem}[Quantum depth and treewidth with postselection]\label{thm:linetight}
Under the success and accuracy requirements above, the optimal
quantum depth on a nearest-neighbor line is $\Theta(h)$. There is
one qubit per site, with unboundedly many sites available and free
placement of input and output terminals at the initial and final
times. Classical feedforward and the decision to accept are
unrestricted. With arbitrary connectivity, the optimal treewidth
of the time-unfolded quantum graph is also $\Theta(h)$. Both
bounds hold in the worst case over successful records and in
expectation on $I/2^n$ conditional on success.
\end{theorem}

The construction of Section~\ref{sec:gaussian} attains both bounds
simultaneously. Section~\ref{depth} derives the lower bounds from
the tensor layouts of individual branches.

\subsection{The threshold for entangled resource qubits}
\label{sec:resource-intro}

We now give the circuit an arbitrary $a$-qubit state independent of
the data input, in addition to the product ancillas. We count the
number of qubits supplied in this joint state. Its preparation is
free and it may be consumed. We require planarity of the quantum
wiring on each relevant branch with the $a$ resource inputs drawn
as separate terminals, before inserting the joint state. Classical
feedforward remains unrestricted. Under these conventions the
leading coefficient of the resource requirement for linear size
is two.

\begin{theorem}[Threshold for entangled resource qubits]\label{thm:resource}
Let the target be $F_{2^n}$. Fix $0<\delta\le1$ and suppose that
$a\le(2-\delta)n$.
\begin{enumerate}
\item For $0<\varepsilon\le\varepsilon_0<2$, a trace-preserving
planar circuit of diamond-norm error at most $\varepsilon$ requires
\[
 \Omega_{\delta,\varepsilon_0}\!\left(
 n\min\{n,\log\log(n/\varepsilon)\}\right)
\]
two-qubit operations in expectation on $I/2^n$. The bound also
holds conditional on success under the pure-input criterion of
Section~\ref{sec:intro-post}, with error up to $\varepsilon_0<2$
and planarity required only on successful branches. Exact
implementation requires $\Omega_\delta(n^2)$ operations on every
nonzero successful branch.
\item If every branch of a trace-preserving planar circuit uses
at most $A_0 n$ two-qubit operations for fixed $A_0>0$, its
diamond-norm error is at least $2(1-\exp(-\kappa n))$ for some
$\kappa=\kappa(A_0,\delta)>0$ and all sufficiently large $n$.
\end{enumerate}
Conversely, with the $2n$-qubit QFT Choi state supplied, a
trace-preserving circuit on a nearest-neighbor line implements
the QFT exactly with $O(n)$ two-qubit operations on every branch.
\end{theorem}

At fixed error at most $\varepsilon_0<2$, the quantitative bound
in Section~\ref{sec:resources} shows that expected cost at most $A_0n$
for fixed $A_0$ requires
$a\ge 2n-O_{A_0,\varepsilon_0}(n/\sqrt{\log\log n})$. This determines the limiting ratio
of resource qubits to data qubits. The smallest sufficient number
at a given finite $n$ remains open. The proof marks both input
and output terminals. It matches every terminal away from two short end intervals
across the boundary of its part and charges each resource input
to exactly one part of the partition.

\section{From Fourier kernels to shifts}\label{sec:lower}

A binary tensor network is a graph with a table of complex numbers
at each vertex. Each wire carries one bit, and the bits incident to
a vertex select an entry of its table. For fixed external bits,
multiply the selected entries and sum over all assignments to the
internal bits. This sum is the \emph{contraction} of the network.

The graph, including its external wires (or \emph{legs}), specifies
the \emph{topology}. We count vertices plus external legs and keep
the number of wires at each vertex bounded. A two-qubit gate, for
example, gives a table indexed by two input bits and two output
bits. We allow arbitrary tables in the reduction. Only the starting
circuit has to be quantum mechanically realizable.

Write $K_N$ for the unnormalized Fourier matrix
$(\zeta_N^{xy})_{y,x}$, with zero entries whenever $x$ or $y$ lies
outside $[0,N)$. We first show how to use a network for $K_N$ to
shift bits. We then bound the size of a graph supporting these shifts
and translate that bound back to the number of gates.

\subsection{A fixed network for every shift}

For $h$ bits numbered from zero, let $\sigma_s$ send bit $i$ to
$(i+s)\bmod h$. A tensor implementing a wire permutation has entry
one for the prescribed input-output relation and zero otherwise.
The key observation is that multiplying $x$ by $2^s$ shifts its
binary digits by $s$ places. We reserve a second block of $h$ bits
for the overflow and fold it back onto the first block.

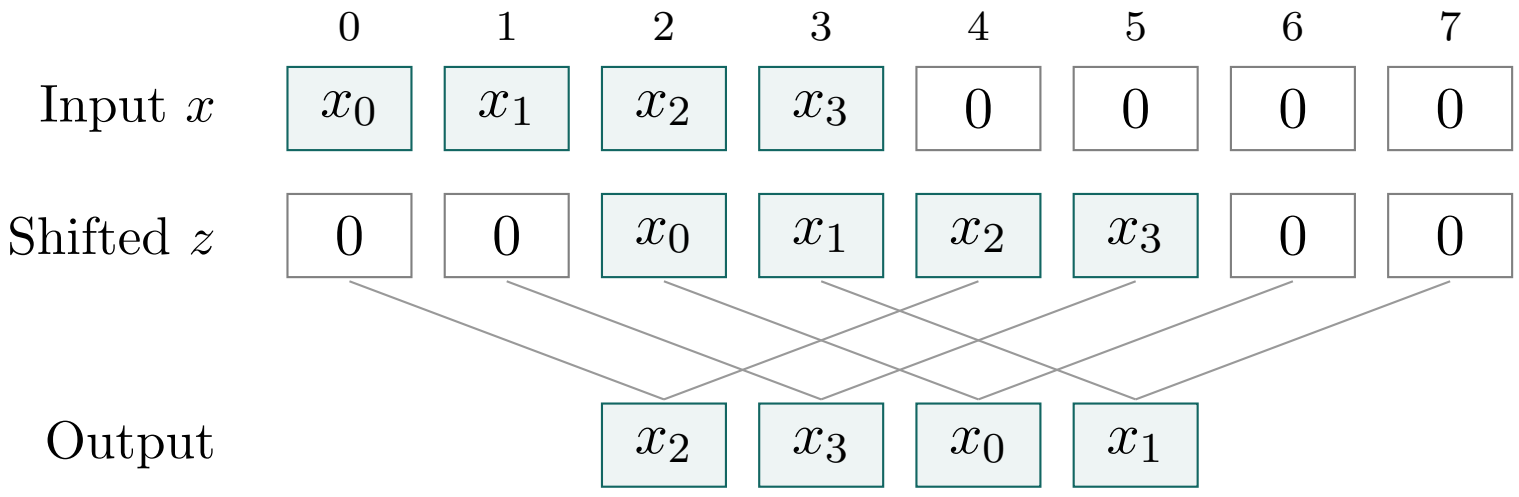
\begin{figure}[ht]
\centering
\begin{tikzpicture}[x=1.04cm,y=.84cm,
sq/.style={draw=black!50,minimum width=.82cm,minimum height=.55cm,inner sep=0pt},
live/.style={sq,draw=teal,fill=teal!7},lab/.style={anchor=east,font=\small}]
\node[lab] at (-.72,2.0) {Input $x$};
\node[lab] at (-.72,1.0) {Shifted $z$};
\node[lab] at (-.72,-.65) {Output};
\foreach \j in {0,...,7}{\node[font=\scriptsize] at (\j,2.65) {$\j$};}
\foreach \j in {0,...,3}{
 \node[live] at (\j,2) {$x_{\j}$};
 \node[sq] at (\j+4,2) {$0$};
 \node[live] at (\j+2,1) {$x_{\j}$};}
\foreach \j in {0,1,6,7}{\node[sq] at (\j,1) {$0$};}
\foreach \i/\j in {0/2,1/3,2/0,3/1}{
 \draw[black!40] (\i,.64)--(\i+2,-.29);
 \draw[black!40] (\i+4,.64)--(\i+2,-.29);
 \node[live] at (\i+2,-.65) {$x_{\j}$};}
\end{tikzpicture}
\caption{One block for $n=8$, $h=4$, $s=2$. Positions increase from left to right. The same four OR tables combine positions $i$ and $i+4$ for every shift. For powers of two, only the second Fourier kernel changes with $s$.}\label{fig:shift}
\end{figure}

\begin{lemma}[Three Fourier kernels]\label{lem:shift}
Let $h=\lfloor(\log N)/2\rfloor\ge2$.
A network of size $V$ realizing $K_N$ gives a single topology of
size $O(V+\log N)$ realizing all $\sigma_s$, $1\le s\le h$.
\end{lemma}
\begin{proof}
\proofstep{Changing the phases while keeping the wires fixed}
We want to replace $\zeta_N^{xy}$ by $\zeta_N^{axy}$ without
moving a wire. The key is that the network uses only sums and
products. For $\gcd(a,N)=1$, a standard fact about roots of unity
lets us extend the substitution $\zeta_N\mapsto\zeta_N^a$ to a
bijection $\tau_a$ of the complex numbers that preserves both
operations.\footnote{The substitution is an automorphism of
$K=\Q(\zeta_N)$~\cite[Ch.~VI, Theorem~3.1]{lang}. Extend it to
$K(B)$ by fixing a transcendence basis $B$ of $\C$ over $K$.
Since $\C$ is an algebraic closure of $K(B)$, the extension theorem
gives an automorphism of $\C$~\cite[Ch.~VIII, Sec.~1, and Ch.~V,
Theorem~2.8]{lang}.}

Apply $\tau_a$ to every entry of every local table. Since it
commutes with the sums and products in the contraction, the new
network has entries $\tau_a(\zeta_N^{xy})=\zeta_N^{axy}$ on valid
labels and $\tau_a(0)=0$ elsewhere. Call this matrix $K_{N,a}$.
The argument works for arbitrary complex gate entries. We need
only the existence of these tables, which need not be unitary.

\proofstep{Testing whether $z=2^s x$}
For $N=2^n$, we cannot send $\zeta_N$ directly to
$\zeta_N^{2^s}$ because the latter has smaller order. We can,
however, write $2^s=1+(2^s-1)$. Both summands are odd, so each
is coprime to $N$. Multiplying the entries of two Fourier kernels
adds their exponents and gives the phase $\zeta_N^{2^sxy}$.
A third kernel supplies the opposite phase $\zeta_N^{-zy}$.
Summing over $y$ tests whether the two labels agree modulo $N$.

For general $N$, write $N=2^e M$ with $M$ odd. By the Chinese
remainder theorem we can choose $u_s,v_s$ coprime to $N$ satisfying
the following congruences, omitting any with modulus one.
\[
 (u_s,v_s)\equiv
 \begin{cases}
 (1,2^s-1)\pmod{2^e},\\
 (2^{s-1},2^{s-1})\pmod M .
 \end{cases}
\]
Their sum equals $2^s$ modulo $N$. For $x<2^h$ and $z<2^{2h}$,
character orthogonality gives
\begin{equation}\label{eq:shift}
 \frac1N\sum_{y=0}^{N-1}
 K_{N,u_s}(y,x) K_{N,v_s}(y,x) K_{N,-1}(y,z)
  =[z=2^s x].
\end{equation}
Indeed, the summand is $\zeta_N^{(2^s x-z)y}$. Its average is one
if $N$ divides $2^s x-z$ and zero otherwise. Both $2^s x$ and $z$
lie in $[0,2^{2h})\subseteq[0,N)$, so the congruence is an equality.

To implement~\eqref{eq:shift}, connect corresponding bits of the two
$x$ labels and the three $y$ labels by tables that enforce equality.
Fix the unused high bits of $x,z$ to zero. The zero padding removes
invalid values of $y$ from the sum.

\proofstep{Folding the shifted bits}
The $h$ possible nonzero positions of $z$ form the interval
$[s,s+h)$. For each $0\le i<h$ this interval contains exactly one
of $i,i+h$. A fixed OR gate on that pair thus returns bit
$(i-s)\bmod h$ of $x$. There is exactly one contributing $z$ for
each $x$. For example, when $h=4$ and $s=2$, the four input bits
occupy positions $2,3,4,5$ in $z$. The output bits in increasing
position order are $x_2,x_3,x_0,x_1$ (Figure~\ref{fig:shift}).
The equality, pinning and OR tables use $O(\log N)$ vertices
and have the same wiring for every $s$.
\end{proof}

For $N=2^n$, choosing $s$ uniformly from $1,\ldots,h$ sends each
input bit to a uniform destination among the $h$ outputs.
The uniform destinations lemma~\cite[Lemma~4.1]{mm} then gives a
network size of $\Omega(h\sqrt{\log h})$ over a field without
ports. We explain this field condition below. Since
$h=\lfloor n/2\rfloor$, a network of size $O(V+n)$ for the shifts
forces $V=\Omega(n\sqrt{\log n})$.

The cited lemma uses vertices of degree three. Any table of bounded
arity can be realized with a constant number of such vertices.
Copy its index bits with equality tables and test each possible
assignment using binary AND gates and negations. Attach a weight
of one to a failed test and the specified table entry to a successful
test. Exactly one test succeeds. This construction fixes the wiring
independently of the entries.

\subsection{The spectral estimates and the counting assumption}
\label{sec:external}

We need to count how many wires the graph must contain. Imagine
placing its vertices in a metric space. For each shift, we want the
sum of the distances from inputs to their assigned outputs to be at
most the total length of all graph edges. A placement with short
edges and distant destinations would then force many edges.

The tensor network results of~\cite{geo,hc,mm} give this inequality
in a class of metric spaces called spectral spaces. In such a space,
a tensor has a \emph{price} that depends on where its legs are placed. We use three properties from
\cite[Section~2]{geo} and \cite[Section~2]{hc}. The price of a
binary equality wire is the distance between its endpoints, prices
add under tensor products, and local linear maps at a site cannot
increase price. Thus, starting with an equality wire on each edge
and applying the local tables shows that the output price is at most
the sum of the edge lengths. Nonzero scalar factors have no effect.

The next definition describes an obstruction to finding such
placements. A field \emph{has ports} if there are regular symmetric multigraphs
of unbounded order and bounded degree and a constant $\gamma$ such
that for every graph in the family and every placement in any
spectral space over the field,
\[
 \E_{u,v} d(u,v)^2\le\gamma\,\E_{(i,j)}d(i,j)^2.
\]
The first pair is independent and uniform on vertices and the second
is a uniform directed edge. This property depends only on the
characteristic~\cite[Definition~11.1 and the following paragraph]{geo}.
We use the counting hypothesis only to rule out this obstruction
over $\C$.

\begin{proposition}\label{prop:count}
If characteristic zero has ports, there is a deterministic algorithm
with running time~\eqref{eq:power} for some fixed $\eta>0$.
\end{proposition}
\begin{proof}
The enumerable contraction theorem~\cite[Theorem~13.1]{hc} gives,
for some $0<\epsilon<1$, deterministic exact contraction in
$2^{O(t^{1-\epsilon})}$ bit operations plus entry query time for a
closed binary network of volume at most $t$, maximum degree at most
$t^{1/20}$ and polynomial-bit integer entries. This includes generation
of the topology-dependent formula. At bounded degree the volume
is linear in the number of vertices.

Encode a $3$-CNF with $v$ variables and $m$ clauses by its clause
indicators and ternary trees of equalities joining occurrences of a
variable. Use a wire for two occurrences, an all-ones unary table for
one, and a scalar two for an absent variable. The contraction counts
satisfying assignments. It has degree at most three and volume
$O(v+m)$. The counting version of disjoint sparsification
\cite[Lemma~2.2 and Corollary~2.3]{sh} converts this power saving
in $v+m$ into one in $v$. Explicitly, for sufficiently small fixed
$a>0$ it suffices to sum at most $2^{O(v^{1-a})}$ counts on instances
of size $O(v^{1+Ca})$, with polynomial input overhead and $C$ fixed.
Choose $a$ so that $(1+Ca)(1-\epsilon)<1$.
\end{proof}

We next explain how the absence of ports gives a useful placement.
Let $G$ be a connected graph of bounded degree and let
$\alpha$ be the law of a uniformly oriented edge. If $\C$ has no ports,
there is a compact convex set $\mathcal K$ of squared distance tables
$D=d^2$ of spectral placements on $V(G)$ with $\E_\alpha D\le1$
such that for every probability law $\lambda$ on ordered vertex pairs,
\begin{equation}\label{eq:entropy}
 H_\lambda(Y\mid X)\le C\left(1+\max_{D\in\mathcal K}\E_\lambda D\right).
\end{equation}
Here $C$ depends only on the degree bound and entropy is in bits.
For example, if $X$ is fixed and $Y$ is uniform on $q$ destinations,
the left side is $\log q$. The placement attaining the maximum on
the right may depend on the chosen input and destinations.

To prove~\eqref{eq:entropy}, take the class of Hadamard spectral spaces used in the
proof of~\cite[Lemma~4.1]{mm}. The product theorem
\cite[Theorem~6.1]{hc} supplies a subclass without ports closed under
rescaling, finite $\ell_2$ products, closed convex subspaces and pointed
ultralimits. Let $\mathcal K$ consist of the normalized tables in that
subclass. Products of rescaled placements give convexity. Connectivity
bounds the entries and pointed ultralimits give closedness. Rescaling
gives $\E_\lambda d^2\le(\max_{\mathcal K}\E_\lambda D)\E_\alpha d^2$
on the subclass, including the constant placements. The pair-law
entropy bound~\cite[Corollary~5.2]{hc} now gives~\eqref{eq:entropy}.

\subsection{One placement for unequal destination sets}

A joint circuit may contain registers of different lengths. To
add their contributions, we need \emph{one} placement that works
for every input and every set of possible destinations. The next
lemma obtains it by applying~\eqref{eq:entropy} to mixtures of
the corresponding distributions.

\begin{lemma}[Simultaneous distance bound]\label{lem:metric}
If $\C$ has no ports, the graph above admits a spectral placement
with $\E_\alpha d^2\le1$ such that for every vertex $x$ and every
nonempty subset $B$ of vertices,
\begin{equation}\label{eq:spread}
 \frac1{|B|}\sum_{y\in B} d(x,y)^2\ge C^{-1}\log |B|-1 .
\end{equation}
Consequently the mean \emph{distance} from $x$ to $q$ distinct
vertices is $\Omega(\sqrt{\log q})$ for all sufficiently large $q$.
\end{lemma}
\begin{proof}
Consider the finite family of laws $\lambda_{x,B}$ for which $X=x$
and $Y$ is uniform on $B$. For any probability vector $\theta$ on
this family set $\lambda=\sum\theta_{x,B}\lambda_{x,B}$.
Conditioning on the chosen member can only decrease conditional entropy.
Thus $H_\lambda(Y\mid X)\ge\sum\theta_{x,B}\log|B|$. By~\eqref{eq:entropy},
\[
 \max_{D\in\mathcal K}\sum_{x,B}\theta_{x,B}
 \big(\E_{\lambda_{x,B}}D+1-C^{-1}\log |B|\big)\ge0 .
\]
Bilinear minimax on the probability simplex and $\mathcal K$ gives
one table satisfying all these inequalities for point masses
$\theta$. This proves~\eqref{eq:spread}. For the last assertion take
$B$ to be the closest $\lceil q/2\rceil$ destinations. The largest
distance to this half is at least the square root of the right side,
and at least half the destinations are at least this far away.
\end{proof}

\begin{corollary}\label{cor:price}
Let $a_i,b_i$ be distinct input and output terminals in $G$,
$1\le i\le r$. Suppose that, for each supported permutation $\pi$
of a distribution, every spectral placement obeys
\[
 \sum_i d(a_i,b_{\pi(i)})\le\sum_{uv\in E(G)}d(u,v).
\]
If the destination of $a_i$ is uniform on $q_i$ outputs and $\C$
has no ports, then
$|E(G)|=\Omega(\sum_i\sqrt{\log q_i})$.
\end{corollary}
\begin{proof}
Average the inequality at the placement in Lemma~\ref{lem:metric}.
The right side is at most $|E(G)|$ by Cauchy--Schwarz. Large $q_i$
give the asserted contributions on the left. Bounded $q_i$ are
covered by $|E(G)|\ge 2r-1$.
\end{proof}

\subsection{Different moduli on one circuit graph}\label{sec:joint}

Why can we not just choose a separate shift for each register in
Lemma~\ref{lem:shift}? A gate can act on two registers, so we have
only one network. For example, $\zeta_{16}=\zeta_{32}^2$.
The image of $\zeta_{32}$ therefore fixes the image of $\zeta_{16}$.
We resolve this dependence by taking one copy for every allowed
substitution on the whole network. At the boundary of each register
we can reorder these copies independently.

\begin{lemma}[Joint shifts for different orders]\label{lem:joint}
Suppose $\C$ has no ports and a bounded-arity binary network of size
$V$ realizes $\bigotimes_{i=1}^b K_{N_i}$. Set
$h_i=\lfloor(\log N_i)/2\rfloor\ge2$ and $D_0=\sum_i d_i$. Then
\[
 V+D_0=\Omega\!\left(\sum_i h_i\sqrt{\log h_i}\right).
\]
The assertion also holds for membership in the Zariski closure of
the tensors realized on the given topology.
\end{lemma}
\begin{proof}
Form a graph $G$ from three copies of the topology with the
identifications, pins and folds of Lemma~\ref{lem:shift} separately
for each register. Give each exterior bit a distinct equality leaf.
If disconnected, join the components in a path by extra edges used
only to measure distances. The graph has bounded degree and
$O(V+D_0)$ edges.

Fix a shift $s_i$ in each block. Write $m=\operatorname{lcm}_i N_i$,
$\Gamma=(\Z/m\Z)^\times$, and choose lifts $U_i,V_i\in\Gamma$ of the
two units $u_{s_i},v_{s_i}$ for that block. Such lifts exist because
the reduction of unit groups is onto, as is seen prime power by
prime power. Let $P=|\Gamma|$.

At each vertex of $G$, place $P$ copies of the local table at the
same point. In each of the three networks, index the copies by
$\tau\in\Gamma$ and apply the substitution
$\zeta_m\mapsto\zeta_m^\tau$ throughout copy $\tau$.
Since $\zeta_{N_i}=\zeta_m^{m/N_i}$, this sends every
$\zeta_{N_i}$ to $\zeta_{N_i}^\tau$. The boundary tensor is a product
over both $\tau$ and $i$.

Now fix register $i$. To produce output copy $\tau$, use the copies
indexed by $\tau U_i$, $\tau V_i$ and $-\tau$ in the three networks,
respectively. This reorders the parallel wires at each boundary site
of register $i$ and supplies the three factors
\begin{equation}\label{eq:lanes}
 K_{N_i,\tau U_i}(y,x),\qquad
 K_{N_i,\tau V_i}(y,x),\qquad
 K_{N_i,-\tau}(y,z).
\end{equation}
These relabelings are local linear maps. For each register and each
of the three positions, multiplication by the indicated unit permutes
$\Gamma$. The same permutation is used on every leg of that factor.
Hence all factors are used exactly once. In~\eqref{eq:shift} the
resulting congruence is $\tau(2^{s_i}x-z)=0\bmod N_i$, which is
equivalent to the original congruence. The contracted tensor is $P$
copies of the desired blockwise wire permutation.

At every placement the internal wires cost at most
$P\sum_{uv\in E(G)}d(u,v)$. The external price is $P$ times the
sum of the destination distances. Dividing by $P$ gives exactly the
hypothesis of Corollary~\ref{cor:price} on the original bounded-degree
graph. The very large number $P$ has disappeared from the bound.
Choosing uniform shifts in each block gives the claim.

\proofstep{Extension to the closure}
For a fixed topology, the Zariski closure consists of the tensors
satisfying every polynomial identity shared by the realizable tensors.
The image of the contraction map and its
Zariski closure are invariant under automorphisms of $\C$, since
the map is defined over $\Z$. Products and the subsequent wiring
preserve closure membership by polynomial continuity, taking one
factor at a time. The same wire-price upper bound passes to any
nonzero tensor in the closure by~\cite[Lemma~2.1]{geo}. Apply it to
the final permutation tensor.
\end{proof}

\subsection{From networks back to quantum gates}\label{sec:gatebranch}

\begin{proof}[Proof of Theorem~\ref{thm:cond}]
By Proposition~\ref{prop:count}, Weak \#ETH excludes ports in
characteristic zero. First retain only registers with $d_i\ge d_0$,
for a sufficiently large absolute constant $d_0$. Pin all other
data inputs and outputs to the zero label. Their ideal contributions
are nonzero scalars. In this proof $D_0$ denotes the sum of the
retained widths.

Put a four-index table at each two-qubit gate and combine successive
one-qubit gates along each wire segment. Absorb the resulting matrices
into adjacent vertices or terminal tables. Contract fixed ancilla
endpoints. A wire with no two-qubit gate and no retained endpoint
contributes only a scalar. The network has size $O(S_2+D_0)$, regardless
of the original workspace. Multiplying by the indicators $[x_i<N_i]$
on the retained inputs takes $O(D_0)$ further vertices, using binary
comparisons with constants. Valid columns already vanish on invalid
output rows. Removing a common nonzero scalar now gives precisely
the padded product in Lemma~\ref{lem:joint}. Consequently
\[
 C_0(S_2+D_0)\ge c_0\sum_{d_i\ge d_0}d_i\sqrt{\log d_i}.
\]
Taking $d_0$ sufficiently large absorbs $C_0D_0$.

For $3\le N_i$ and $d_i<d_0$, the least significant input bit of
each such register must touch a two-qubit gate. Indeed, varying its
label from $0$ to $1$ changes at least two one-qubit output marginals.
At ordinary bit position $t$ the off-diagonal entry for label $0$
is nonzero because $2^t<N_i$. For label $1$ it gains a phase
$\zeta_{N_i}^{\pm 2^t}\ne1$. An isolated input wire could affect at
most one output. A gate is the first encounter for at most two such
inputs, which supplies the missing bounded-width terms up to a
constant factor.

For the adaptive version allow finite circuits with one- or two-qubit
instruments having finitely many outcomes, classical feedforward,
free one-qubit operations,
resets and discards. An instrument acts on its indicated wires,
returning at most that many quantum wires as well as a classical
outcome. Count each two-qubit operation. On the valid subspace the successful
map is a positive multiple of the target isometric channel.
A record whose operation vanishes on this subspace cannot occur
on any promised input and is excluded from the branch claim. Refine all outcomes to individual Kraus operators
and resolve discarded qubits in a product basis. A product mixed
ancilla can likewise be refined into pure products. The Choi matrix
of the successful map has rank one. Its decomposition as a sum of
positive rank-one matrices forces every nonzero refined operator
on that subspace to be proportional to the target. Fixing such a
branch leaves unary and binary quantum operations with fixed
classical choices. The preceding tensor and isolated-wire arguments
apply to it. In particular the circuit descriptions never need to be
generated by the counting algorithm of Proposition~\ref{prop:count}.
\end{proof}

\begin{proof}[Lower bound in Theorem~\ref{thm:band}]
In each register keep the intervals
$[2kL_i,(2k+1)L_i)$ fully contained in $[0,n_i)$ on both the input
and the reversed output side. Pin all other bits to zero. Distinct
retained intervals have no common phase in~\eqref{eq:band}.
Each interval is a full $L_i$-qubit transform, and there are
$b_i=\lfloor(n_i+L_i)/(2L_i)\rfloor$ of them, with
$b_iL_i\ge n_i/3$. For large $L_i$ apply Lemma~\ref{lem:joint}
directly to the restricted tensor as above. This is a restriction
of tables, so no physical implementation of a projection is required.
For bounded $L_i\ge2$, changing a single input bit $x_j$ with
$j<n_i-1$ in an otherwise zero string changes both output marginals
$Y_j,Y_{j+1}$ by~\eqref{eq:band}. The isolated-wire argument
therefore gives the linear bound for these registers. The term
for $L_i=1$ vanishes.
\end{proof}

\begin{remark}[Phase conventions]\label{rem:phases}
For large widths the reduction also tolerates arbitrary joint
diagonal unitary factors before and after the transform. If the
valid entries are $T(y,x)=c\,r_y K(y,x)t_x$, with $K$ the product
of unnormalized kernels and $|r_y|=|t_x|=1$, then
\[
 T(y,x)\overline{T(y,0)T(0,x)}T(0,0)=|c|^4 K(y,x).
\]
Four network copies and equality tensors give this identity at
linear overhead. Thus the large-width lower bound still holds.
The closure argument concerns limits at a fixed tensor format.
It supplies no error threshold uniform in the input width.
\end{remark}

\section{Upper bounds by exact arithmetic}\label{sec:upper}

We use two algorithmic inputs from~\cite[Proposition~3 and
Corollary~5]{zhou}. For each fixed $\delta>0$, a uniform bounded
fan-in Boolean multiplier on two $m$-bit words and a uniform clean
circuit for $F_{2^m}$ have size $O_\delta(m(1+\log m)^{1/2+\delta})$.
The latter bound uses the rotation convention of Section~\ref{sec:intro}.
The reductions in this section and Appendix~\ref{sec:mod-upper}
also apply with other multiplication bounds as specified there.
\subsection{Exact synthesis of the truncated transform}\label{sec:band-upper}

The arithmetic of a sharp rotation cutoff differs from rounding
an integer product. The cutoff removes individual terms of a binary product
\emph{before} carries are propagated. Keeping the high bits of the
ordinary product can therefore give the wrong phase. We first show how
to correct the carries within the same asymptotic gate bound.

For $m$-bit integers $u=\sum_i 2^i u_i$ and $v=\sum_j 2^j v_j$, define
\begin{equation}\label{eq:band-product}
 C_m(u,v)=\sum_{\substack{0\le i,j<m\\i+j\ge m}}
       2^{i+j-m} u_i v_j.
\end{equation}
For example, $C_2(3,3)=1$, whereas $\lfloor 9/4\rfloor=2$.

\begin{lemma}\label{lem:band-product}
Suppose two $m$-bit integers can be multiplied by bounded fan-in Boolean
circuits of size $O(m(1+\log m)^\alpha)$ for a fixed $\alpha>0$.
Then $C_m$ has circuits of the same asymptotic size. The construction
preserves polynomial-time uniformity.
\end{lemma}

\begin{proof}
Use a fixed circuit for $m\le 3$. For $m\ge4$, let
$\ell=\lceil\log(2m)\rceil$, $M=\lceil m/\ell\rceil$ and $w=M\ell$.
Pad $u$ at the high end and $v$ at the low end. The resulting
$w$-bit numbers $U=u$ and $V=2^{w-m}v$ satisfy
$C_w(U,V)=C_m(u,v)$, since every exponent in the product increases
by $w-m$.

Write $U=\sum_{a=0}^{M-1}2^{a\ell}U_a$ and
$V=\sum_{b=0}^{M-1}2^{b\ell}V_b$ in $\ell$-bit blocks.
Let $B=UV/2^w-C_w(U,V)$ be the sum of the discarded terms.
All terms from blocks with $a+b\ge M$ survive. When $a+b=M-1$,
the same cutoff applies within the block product at bit $\ell$.
When $a+b\le M-2$, every term is discarded. The contribution to $B$ from
the two highest block diagonals that contain discarded terms is
\begin{equation}\label{eq:band-correction}
 B'=\sum_{a+b=M-1}
 \left(\frac{U_aV_b}{2^\ell}-C_\ell(U_a,V_b)\right)
 +\sum_{a+b=M-2}\frac{U_aV_b}{2^{2\ell}}.
\end{equation}
Each remaining diagonal contains at most $M$ products, each less
than $2^{2\ell}$ before scaling. Consequently
\[
 0\le B-B'\le M\sum_{k\ge 1}2^{-k\ell}
   =\frac{M}{2^\ell-1}<1.
\]
Taking the floor now gives the exact result
\begin{equation}\label{eq:band-floor}
 C_m(u,v)=\left\lfloor UV/2^w-B'\right\rfloor .
\end{equation}

Compute $UV$ once. Equation~\eqref{eq:band-correction} uses at most
$2M$ multiplications of $\ell$-bit integers and $M$ recursive calls.
With $2\ell$ fractional bits and $O(\ell+\log M)$ integer bits,
all the additions cost $O(M\ell)=O(m)$ gates in total.
The final subtraction in~\eqref{eq:band-floor} aligns two binary
points and uses $O(m)$ gates. The resulting size satisfies
\[
 T(m)\le M T(\ell)+O\bigl(m(1+\log m)^\alpha\bigr).
\]
Since $M\ell<2m$ and $(1+\log\ell)/(1+\log m)\to0$,
induction gives the claimed bound. All block indices and shifts
are determined by $m$.
\end{proof}

\begin{proposition}\label{prop:band-upper}
Under the exact rotation convention of
\cite[Proposition~3 and Corollary~5]{zhou}, for each fixed
$\delta>0$ and $1\le L\le n$, the transform $U_{n,L}$ has a
polynomial-time uniform exact circuit using
\[
 O_\delta\bigl(n(1+\log L)^{1/2+\delta}\bigr)
\]
one- and two-qubit gates. All ancillary qubits return to zero.
\end{proposition}

\begin{proof}
Split positions $0,\ldots,n-1$ into consecutive blocks of length $L$,
allowing a shorter final block. Visit them in decreasing order of
position. Apply an exact Fourier transform within each block, with
the output digits in reversed order. Before moving to the next lower
block, apply the diagonal interaction between its input digits and the
output digits of the block just transformed. No phase joins
nonadjacent blocks, since its index difference would be at least $L$.

For two adjacent blocks starting at $a$ and $a+L$, respectively, set
\[
 u=\sum_{i=0}^{L-1}2^i x_{a+i},\qquad
 v=\sum_{j=0}^{L-1}2^{L-1-j}y_{a+L+j},
\]
with missing output digits in a short block set to zero.
A cross term survives precisely when $L+j-i<L$, or $i>j$.
When both digits are one, this term contributes an angle of
$2\pi 2^{i-j-L-1}$ radians. The entire interaction is therefore
\[
 \exp\!\left(2\pi i\sum_{i>j}
     \frac{x_{a+i}y_{a+L+j}}{2^{L+j-i+1}}\right)
 =\exp\!\left(2\pi i\,\frac{C_L(u,v)}{2^L}\right).
\]
For a fixed input and output, each block changes basis once.
The diagonal operations supply exactly the cross terms, and the
block transforms supply all internal terms and the overall
normalization $2^{-n/2}$.

Take $\alpha=1/2+\delta$. The multiplication circuits and the exact
binary Fourier circuits in~\cite[Proposition~3 and Corollary~5]{zhou}
give size $O_\delta(L(1+\log L)^\alpha)$ per block or boundary.
Indeed, by Lemma~\ref{lem:band-product} we can compute $C_L$
reversibly into fresh qubits, apply one phase per result bit, and
reverse the computation. Each Boolean gate with bounded fan-in
requires only a constant number of elementary gates when its inputs
are retained. There are $\lceil n/L\rceil$ blocks, and any required
final output permutation costs $O(n)$ swaps.
\end{proof}

\subsection{Orders that are not powers of two}

For $d=\lceil\log N\rceil$, the next construction uses at most three calls
to $F_{2^d}$ or its inverse and $O(M(d)+d)$ further gates, where
$M(d)$ is the size of a Boolean multiplier. The key step is to
decode the Fourier label with an amplitude independent of that label.
A uniform shift and a projection onto zero workspace produce this
amplitude coherently. A single amplification step then clears the
workspace. Theorem~\ref{thm:mod-upper} gives the construction and
the classical algorithm for specifying its rotation angle.

\subsection{The cost of omitting rotations}\label{sec:omission}

The usual telescoping argument bounds the error by a constant times
the sum of the omitted angles~\cite[Sec.~II]{meb-unitary}. We give
two-sided bounds in terms of the same sum. In particular, deleting
rotations whose angles sum to at least $2\pi$ makes the two channels
perfectly distinguishable in one use. The deleted gates need not
form a band.

\begin{proposition}[Omitted rotations]\label{prop:omitted}
Delete any set $D$ of controlled rotations from the usual QFT circuit,
keeping the Hadamard gates and all remaining angles unchanged.
Write $V_D$ for the resulting unitary and $\mathcal V_D$ for its
channel. With indices $0\le i<j<n$ as in~\eqref{eq:band}, put
\[
 w_{ij}=2^{-(j-i+1)},\qquad W_D=\sum_{(i,j)\in D}w_{ij}.
\]
Then
\begin{equation}\label{eq:omit}
 2\sin\!\left(\frac{\pi}{2}\min\{W_D,1\}\right)
 \le \|\mathcal F_n-\mathcal V_D\|_\diamond
 \le 2\sin\!\left(\pi\min\{W_D,1/2\}\right).
\end{equation}
In particular, the distance is two whenever $W_D\ge1$.

For the cutoff $1\le L\le n$, the deleted set $D_L$ consists of
the pairs with $j-i\ge L$. Its weight is
\[
 W_{D_L}=(n-L-1)2^{-L}+2^{-n}.
\]
Thus the distance is two if $n-L\ge2^L+1$. With $s=(n-L)2^{-L}$
we also have
\begin{equation}\label{eq:cuterr}
 \min\{s,2\}\le
 \|\mathcal F_n-\mathcal U_{n,L}\|_\diamond\le\min\{2\pi s,2\}.
\end{equation}
\end{proposition}

\begin{proof}
\proofstep{The upper bound}
It suffices to consider pure inputs with an arbitrary reference.
Indeed, for the difference of two channels one can replace a general
input operator $X$ by the Hermitian block matrix with off-diagonal
blocks $X,X^\dagger$ and zero diagonal blocks. This doubles both
the input and output trace norms. Splitting a Hermitian input into
its positive and negative parts then reduces the bound to states,
which can be purified by enlarging the reference.

For unit vectors $v,w$ write $\theta(v,w)=\arccos|\langle v,w\rangle|$.
Their pure states have trace-norm distance $2\sin\theta(v,w)$.
The angle satisfies the triangle inequality. Indeed, resolving
both vectors along a third unit vector and its orthogonal complement
bounds the absolute inner product from below by the cosine of the
sum of the two intervening angles, by Cauchy--Schwarz.

Compare two successive circuits in a sequence that deletes one
rotation at a time. At the changed gate the two states differ by
a phase $e^{2\pi i w_{ij}}$ on a subspace of probability $p$.
The common subsequent gates preserve the overlap, whose modulus is
\[
 |1-p+p e^{2\pi i w_{ij}}|
 =\sqrt{1-4p(1-p)\sin^2(\pi w_{ij})}
 \ge\cos(\pi w_{ij}).
\]
The angle between the final outputs is therefore at most
$\min\{\pi W_D,\pi/2\}$, proving the upper bound.

\proofstep{Phases on computational basis inputs}
Put $w_i=\sum_{j:(i,j)\in D}w_{ij}<1/2$. For a set $I$ of input
positions, write
\[
 x_I=\sum_{i\in I}2^i,\qquad u_I=\sum_{i\in I}w_i,\qquad
 a_j=\sum_{\substack{i\in I\\(i,j)\in D}}w_{ij}.
\]
The phase formula for $V_D$ is~\eqref{eq:band} with exactly the
terms of $D$ removed from the full sum. Averaging over the independent
output bits yields
\[
 z_I=\langle x_I|V_D^\dagger F_{2^n}|x_I\rangle
 =\prod_j\frac{1+e^{2\pi i a_j}}{2}
 =q_I e^{\pi i u_I},\qquad q_I=\prod_j\cos(\pi a_j).
\]
Every $a_j$ is strictly below $1/2$ by the geometric sum over $i<j$.
Hence $0<q_I\le1$, and $z_{\varnothing}=1$. Any convex combination
$\sum_I p_I z_I$ occurs as an output overlap. Use the pure input
$\sum_I\sqrt{p_I}\ket{x_I}\ket I$ with orthogonal reference labels.

\proofstep{The lower bound and perfect distinguishability}
If $W_D\le1$, take $I$ to be all input positions. The overlap
obtained by combining $1$ and $z_I$ with weights $q_I/(1+q_I)$
and $1/(1+q_I)$ has modulus
\[
 \frac{2q_I}{1+q_I}\cos(\pi W_D/2)\le\cos(\pi W_D/2).
\]
The pure-state distance formula gives the lower bound
in~\eqref{eq:omit}.

If $W_D\ge1$, add positions to $I$ until $u_I$ first reaches or
exceeds one. Equality gives a negative real overlap. In case of
strict overshoot, the values just before and after this step lie
in $(1/2,1)$ and $(1,3/2)$, respectively, since each increment is
less than $1/2$. Both overlaps have negative real parts and their
imaginary parts have opposite signs. A convex combination is
therefore negative real. Combining it with $1$ gives zero overlap,
so the two output states are orthogonal.

\proofstep{The standard cutoff}
Summing by the difference $k=j-i$ gives
\[
 W_{D_L}=\sum_{k=L}^{n-1}(n-k)2^{-k-1}
        =(n-L-1)2^{-L}+2^{-n}.
\]
For $n-L\ge2^L+1$ this is at least one. Exactly $n-L$ input
positions have an omitted term, each contributing between
$2^{-L-1}$ and $2^{-L}$. Thus $s/2\le W_{D_L}\le s$.
Using $2x/\pi\le\sin x\le x$ on $[0,\pi/2]$ in~\eqref{eq:omit}
gives~\eqref{eq:cuterr}.
\end{proof}

By~\eqref{eq:cuterr}, the least cutoff attaining error $n^{-\alpha}$
for fixed $\alpha>0$ is $(1+\alpha)\log n+O(1)$. Indeed, $n-L\ge n/2$
when $L\le n/2$, and $L=\lceil(1+\alpha)\log n+\log(2\pi)\rceil$
suffices for large $n$.

To achieve error at most $n^{-\alpha}$, even arbitrary deletions
must retain at least
$(1+\alpha)n\log n-O_\alpha(n)$ controlled rotations. For large $n$,
\eqref{eq:omit} requires $W_D\le n^{-\alpha}/2$. Among sets with
the same number of retained gates, retaining the largest angles
minimizes $W_D$. Completing the last partly retained diagonal adds
at most $n$ rotations and gives a cutoff with
$W_{D_L}\le n^{-\alpha}/2$. Since $s/2\le W_{D_L}$, this forces
$L\ge(1+\alpha)\log n-O(1)$. The count $(L-1)(n-L/2)$ increases
with $L$, proving the claim. This counts rotations retained in the
textbook circuit. Theorem~\ref{thm:band} allows arbitrary synthesis.

\section{Exact cut ranks}\label{sec:cuts}

Group some input and output bits together as a row index and use the
remaining bits as a column index. What is the rank of this matrix?
For the Fourier phases in~\eqref{eq:band}, it suffices to draw the
interactions between the two groups and find a maximum matching.
We prove this for digits in any prime base, without a counting
assumption.

\subsection{The interaction graph}

Let $p$ be prime, $1\le L\le n$, and use $p$-ary digits
$x=\sum_i p^i x_i$, $y=\sum_j p^{n-1-j}y_j$. Let $H_{n,L}$ have
vertices $X_i,Y_j$ and edges $X_iY_j$ for $0\le j-i<L$.
Assign an integer $b_{ij}$ prime to $p$ to each edge. Consider the
unnormalized tensor
\begin{equation}\label{eq:tri}
 K(x,y)=\prod_{\substack{0\le i,j<n\\0\le j-i<L}}
 \exp\!\left(2\pi i\, b_{ij} x_i y_j/p^{j-i+1}\right)
 .
\end{equation}
The indices in the product range over the edges. Setting every
$b_{ij}=1$ gives the truncated transform, and $L=n$ then gives the
kernel of $F_{p^n}$. In general $p^{-n/2}K$ remains unitary. The
one-digit operation at $j$ is $F_p$ followed by multiplication of
the output label by $b_{jj}^{-1}$ modulo $p$. All other operations
are diagonal phases. This implements~\eqref{eq:tri} in decreasing
order of $j$.

For a set $S$ of legs, let $R_L(S)$ be the rank of the matrix with
the indices in $S$ as rows and the remaining indices as columns.
Write $\nu_L(S)$ for the maximum number of disjoint edges of
$H_{n,L}$ crossing this cut. For the full band put $\nu=\nu_n$ and
define
\begin{equation}\label{eq:walk}
 f_S(t)=\sum_{i=0}^{t-1}([X_i\in S]+[Y_i\in S]-1),
 \qquad 0\le t\le n,\qquad
 \osc f_S=\max_t f_S(t)-\min_t f_S(t).
\end{equation}

\begin{theorem}[Every cut]\label{thm:rank}
For all choices of the unit coefficients in~\eqref{eq:tri},
\begin{equation}\label{eq:rank}
 \log_p R_L(S)=\nu_L(S),\qquad \nu(S)=n-\osc f_S .
\end{equation}
In particular
\begin{equation}\label{eq:clip}
 \min\{\nu(S),L-1\}\le \nu_L(S)\le \nu(S).
\end{equation}
\end{theorem}

Tyson~\cite{tyson} computed operator Schmidt decompositions for
standard bipartite factorizations. Chen, Stoudenmire and White~\cite{csw}
studied the decay of Schmidt coefficients across the usual cuts after
bit reversal. Chen and Lindsey~\cite{cl} constructed approximate
matrix product operators by interpolation. Here the input and output
legs can be partitioned independently. Small singular values count
whenever they are nonzero.

\subsection{A determinant for free digits}

A matching alone does not guarantee full rank for arbitrary phases.
For example, let two binary input digits interact with two output
digits through the four phases $(-1)^{x_i y_j}$. The graph admits a
matching of size two, but their product is
$(-1)^{(x_1+x_2)(y_1+y_2)}$. Only the parity of each pair matters,
so the matrix has rank two rather than four. This example lies
outside the family in~\eqref{eq:tri}. The next theorem explains
why its loss of rank cannot occur for our Fourier phases.

For this calculation, number \emph{both} sets of digits from the
least significant end. The output index $j$ in~\eqref{eq:tri}
becomes $k=n-1-j$, so $0\le j-i<L$ becomes $n-L\le i+k<n$.
Write $\zeta=\zeta_{p^n}$. For index sets
$I,J\subseteq\{0,\ldots,n-1\}$ define
\begin{equation}\label{eq:digit}
 A(I,J)_{x,y}=\zeta^{\sum_{i\in I,j\in J}p^{i+j} a_{ij}x_i y_j},
 \qquad x\in\{0,\ldots,p-1\}^{I},\quad y\in\{0,\ldots,p-1\}^{J}.
\end{equation}
Here $a_{ij}$ is prime to $p$ if $n-L\le i+j<n$, and zero otherwise.
Let $\mu(I,J)$ be the matching number of the bipartite graph on
$I,J$ given by these inequalities. For $L=n$ and unit coefficients
equal to one this is a submatrix of the Fourier matrix. Fixing any
other digits at nonzero values introduces only invertible diagonal
scalings and a common phase.

\begin{theorem}[Digit minors]\label{thm:minor}
We have $\rank A(I,J)=p^{\mu(I,J)}$. If
$I=\{i_1<\cdots<i_m\}$ and $J=\{j_1<\cdots<j_m\}$, $m\ge1$,
the determinant is nonzero exactly when
\begin{equation}\label{eq:match}
 n-L\le i_r+j_{m+1-r}<n \qquad(1\le r\le m).
\end{equation}
In that case, for the valuation normalized by $v(1-\zeta)=1$,
\begin{equation}\label{eq:det}
 v(\det A(I,J))=p^{m-1}\binom p2
       \sum_{r=1}^m p^{i_r+j_{m+1-r}} .
\end{equation}
\end{theorem}

The proof in Appendix~\ref{sec:minor} removes the least row digit
and the greatest column digit together. A change of polynomial basis
reduces the resulting blocks to Vandermonde matrices over $\F_p$.
A simultaneous valuation estimate on diagonal perturbations controls
the off-diagonal blocks.

For example, take $p=2$, $L=n=4$, and $I=J=\{0,2\}$ with all
retained coefficients one. The selected indices $\{0,1,4,5\}$
occupy only two classes modulo four. They are not a universal
sampling set~\cite{osw,acm}, yet the specified minor has rank four
and determinant valuation $16$. See Delvaux and Van Barel~\cite{dv}
for related rank deficiencies of Fourier submatrices.

\subsection{Proof of the cut formula}

Let $X_S=\{i:X_i\in S\}$ and $Y_S=\{j:Y_j\in S\}$. Write $\bar S$
for the complementary legs and $\rho(J)=\{n-1-j:j\in J\}$.

\begin{proof}[Proof of Theorem~\ref{thm:rank}]
Factors internal to either side of the cut scale rows or columns
by nonzero numbers. After removing them and permuting coordinates,
the matrix is the Kronecker product
\[
 A(X_S,\rho(Y_{\bar S}))\otimes A(X_{\bar S},\rho(Y_S))^\top
\]
with $a_{i,n-1-j}=b_{ij}$ on the band. These two graphs have
disjoint vertex sets. Theorem~\ref{thm:minor} and multiplicativity
of matrix rank prove the first identity.

For $L=n$, a threshold $t$ covers all crossing edges from $X_S$
to $Y_{\bar S}$ by taking the inputs below $t$ and outputs at or
above $t$ in those sets. Every cover contains such a cover. Take
the first uncovered input in $X_S$, or $n$ if there is none.
The minimum cover size is therefore
\begin{equation}\label{eq:thresh}
 \min_t\bigl(|X_S\cap[0,t)|+|Y_{\bar S}\cap[t,n)|\bigr)
 =|Y_{\bar S}|+\min_t f_S(t).
\end{equation}
The reverse orientation contributes $|Y_S|-\max_t f_S(t)$ since
$f_{\bar S}=-f_S$. Adding and using K\H{o}nig's theorem gives
the second identity.

For~\eqref{eq:clip}, the upper bound follows by edge deletion.
Suppose a minimum crossing cover of the band has size at most $L-2$.
Delete its vertices. Every surviving band edge has both endpoints
on the same side. For a missing long edge $X_iY_j$ with both endpoints
surviving, take the intermediate indices $k$ with $i<k<j$ at which
both $X_k,Y_k$ survive. At most $L-2$ indices are lost. Consecutive
indices in this list, including the endpoints $i,j$, differ by at
most $L-1$. Traverse a forward band edge to each next output and
at each intermediate index traverse its diagonal edge back to the
corresponding input. This path puts $X_i,Y_j$ on the same side.
Hence the cover already covers every full-band crossing, giving
$\nu_L(S)=\nu(S)$ in this case.
\end{proof}

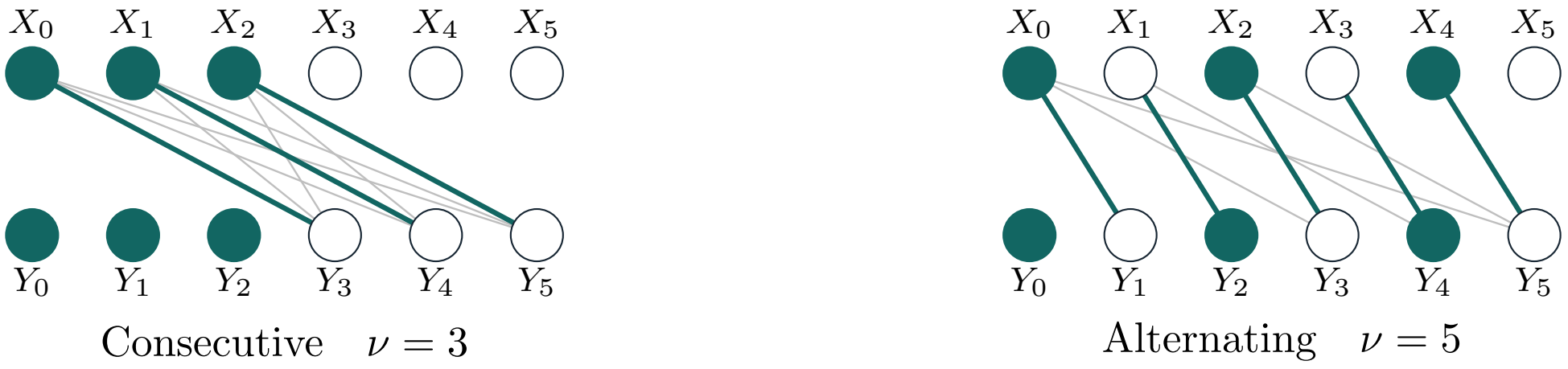
\begin{figure}[ht]
\centering
\begin{tikzpicture}[x=.83cm,y=.74cm,ts/.style={circle,draw=ink,fill=white,minimum size=4.3mm,inner sep=0pt},inset/.style={ts,fill=teal,draw=teal}]
\foreach \offset/\what in {0/{Consecutive},8.2/{Alternating}}{
\begin{scope}[xshift=\offset cm]
\foreach \i in {0,...,5}{
\node[font=\scriptsize] at (\i,2.35) {$X_{\i}$};
\node[font=\scriptsize] at (\i,-.52) {$Y_{\i}$};}
\ifdim\offset pt=0pt
\foreach \i in {0,1,2}{\foreach \j in {3,4,5}{\draw[black!25,line width=.45pt] (\i,1.8)--(\j,0);}}
\foreach \i/\j in {0/3,1/4,2/5}{\draw[teal,line width=1.2pt] (\i,1.8)--(\j,0);}
\foreach \i in {0,1,2}{\node[inset] at (\i,1.8){}; \node[inset] at (\i,0){};}
\foreach \i in {3,4,5}{\node[ts] at (\i,1.8){}; \node[ts] at (\i,0){};}
\node at (2.5,-1.18) {\small \what\quad $\nu=3$};
\else
\foreach \i/\j in {0/3,0/5,1/4,2/5}{\draw[black!25,line width=.45pt] (\i,1.8)--(\j,0);}
\foreach \i/\j in {0/1,1/2,2/3,3/4,4/5}{\draw[teal,line width=1.2pt] (\i,1.8)--(\j,0);}
\foreach \i in {0,2,4}{\node[inset] at (\i,1.8){}; \node[inset] at (\i,0){};}
\foreach \i in {1,3,5}{\node[ts] at (\i,1.8){}; \node[ts] at (\i,0){};}
\node at (2.5,-1.18) {\small \what\quad $\nu=5$};
\fi
\end{scope}}
\end{tikzpicture}
\caption{Two cuts for $n=6$. Filled and open vertices lie on opposite sides. Only crossing interactions are drawn. Thick edges form a maximum matching. Paired positions use the reversed output labels of~\eqref{eq:tri}.}\label{fig:cut}
\end{figure}

The increments of $f_S$ are $1,0,-1$ according as a position has
two, one or zero legs in $S$. The range is at most the larger of
the numbers of positive and negative steps. If $a=|X_S|$, there
are at most $a$ positive and at most $n-a$ negative steps. Thus
\begin{equation}\label{eq:input}
 \nu(S)\ge\min(a,n-a),\qquad
 \nu_L(S)\ge\min(a,n-a,L-1),
\end{equation}
independently of output placement. In Figure~\ref{fig:cut} the two
walks are $(0,1,2,3,2,1,0)$ and $(0,1,0,1,0,1,0)$.

\subsection{Full-rank restrictions}
For the following consequence take $L=n$ and return to ordinary
least-significant-digit numbering on both sides.
\begin{corollary}[Restrictions with full rank across all cuts]\label{cor:pinned}
Keep the input and output digits at ordinary positions $I$ and $J$, respectively, and fix all remaining digits to arbitrary computational basis values. Assume $I,J$ are nonempty. Every flattening has the maximum rank allowed by its two dimensions if and only if
\[
 \big||I|-|J|\big|\le 1\quad\text{and}\quad \max I+\max J<n .
\]
In particular, the largest number of retained legs with this property is $n+1$.
\end{corollary}
\begin{proof}
Write $a=|I|$, $b=|J|$ and assume $a\ge b$ by symmetry. If $a\ge b+2$, putting any $b+1$ input digits alone on one side gives rank at most $p^b$. If the two highest retained digits do not interact, put the highest input and all outputs except the highest on one side. This side has $b$ legs, one of which has no crossing edge, so the rank is at most $p^{b-1}$.

Conversely, under the second condition the retained graph is complete bipartite. With $r$ inputs and $s$ outputs on one side the matching size is
\[
 \min(r,b-s)+\min(s,a-r)=\min(r+s,a+b-r-s,a,b).
\]
Under the balance condition this is the size of the smaller side. Theorem~\ref{thm:minor} gives the claimed rank. Since $a+b-2\le\max I+\max J$, we have $a+b\le n+1$. Equality is attained by the lowest $\lfloor(n+1)/2\rfloor$ input digits and the lowest $\lceil(n+1)/2\rceil$ output digits.
\end{proof}

\section{Planar circuits and surfaces}\label{sec:graphs}

The rank formula lets us count gates when a small set of vertices
separates many inputs. Each wire cut by the separator contributes
at most one digit to the base-$p$ logarithm of the rank. A large
matching across the cut therefore requires a large separator.

The circuit graph $G$ has one vertex per two-qudit gate and one
degree-one terminal for each input and output. Its edges are wire
segments. We absorb single-qudit operations into adjacent tables,
pin ancillary endpoints and drop isolated scalar factors. This
time-unfolded graph has maximum degree four. Its genus refers to an
orientable surface on which the graph embeds. A planar hardware
coupling graph alone does not imply that $G$ is planar. We allow
free terminal locations in the embedding.

\begin{theorem}[Size and topology]\label{thm:graph}
Let $G$ implement $b\ge1$ copies of the normalized tensor
\eqref{eq:tri} jointly, with $2\le L\le n$. Let $g$ and $\crs(G)$
be its genus and ordinary crossing number. Then
\begin{equation}\label{eq:gen}
 (g+b n/L) S_2=\Omega(b^2 n^2),\qquad
 S_2+\crs(G)=\Omega(bnL).
\end{equation}
For planar $G$ the optimal size is $\Theta(bnL)$.
For $b$ copies of the binary-encoded transform $F_N$ with arbitrary
sufficiently large $N$, the two lower bounds hold with
$n=L=d=\lceil\log N\rceil$, and the planar optimum is $\Theta(bd^2)$.
\end{theorem}

We first prove a graph estimate that accounts for all copies at once.
Every edge of a tensor network below carries one $p$-ary index.

\begin{lemma}\label{lem:separator}
Suppose a graph of maximum degree four has $P$ vertices and $T$
distinct marked terminals. If every vertex subset containing $a\le r$
marked terminals has at least $a$ boundary edges, where $1\le r<T$,
then
\[
 T=O\big(\sqrt{gP}+\sqrt{PT/r}\big).
\]
\end{lemma}
\begin{proof}
By the planarizing set theorem of Hutchinson and Miller~\cite{hm},
removing $O(\sqrt{gP})$ vertices leaves a planar graph. Keep removed
vertices as singleton parts. For $g=0$ no removal is needed.
Recursively split the remaining graph until every part contains at
most $r$ marked terminals. In a piece with $P'$ vertices and $t>r$
terminals, a planar separator with unit weight on each terminal
removes $O(\sqrt{P'})$ vertices so that each remaining component
contains at most $2t/3$ terminals~\cite{lt}. Keep these separator
vertices as singletons too. The separators can be found in the
underlying simple graphs. Parallel edges affect only the boundary
count.

For each $j\ge0$, the pieces split with
$r(3/2)^j<t\le r(3/2)^{j+1}$ are disjoint, since any child is
below the interval. There are at most $T/(r(3/2)^j)$ of them.
By Cauchy--Schwarz their separator sizes sum to
$O(\sqrt{PT/r}\,(2/3)^{j/2})$. Summing this geometric series bounds
the total number removed. Every edge between final parts touches a
removed vertex. The sum of all final boundary sizes is therefore at
most eight times the number removed. By the assumption it is at
least $T$, proving the estimate.
\end{proof}

\begin{proof}[Proof of Theorem~\ref{thm:graph}]
A cut with $k$ crossing edges has flattening rank at most $p^k$,
by summing over the crossing indices. For a tensor product the ranks
of the induced cuts multiply. Mark every input, so $T=bn$, and put
$r=\min(\lfloor n/2\rfloor,L-1)$. For any set with at most $r$ marked
inputs,~\eqref{eq:input} gives the required boundary bound separately
on each copy. Since $H_{n,L}$ is connected, no graph component can
split the terminals of any one copy, by~\eqref{eq:rank}. A component
with $t$ terminals has at least $(t-2)/2$ nonterminal vertices by
degree counting. Thus $S_2\ge b(n-1)$ and $P=S_2+2bn=O(S_2)$.
Lemma~\ref{lem:separator} and $r=\Theta(L)$ give the first bound.
Replace each crossing in an optimal drawing by a degree-four tensor
that passes both labels straight through. The resulting planar
network has the same terminal tensor and $P+\crs(G)$ vertices.
The lemma with $g=0$ proves the second bound.

For the planar construction arrange the digits on a line and use
blocks of length $L$ as in Section~\ref{sec:band-upper}. Within a
block apply the one-digit transforms in decreasing order, moving
each processed digit past the unprocessed ones with adjacent swaps
and applying the required phases at their encounters. Restore the
order of positions by adjacent swaps. Between consecutive blocks,
exchange the two blocks by adjacent swaps, applying the required
diagonal phase at each crossing of an input and a processed output,
then restore the blocks. Each block or boundary costs $O(L^2)$
gates and the diagram is planar. The output names are the reversed
labels of~\eqref{eq:tri}. 

For arbitrary $N$, put $m=\lfloor\log N\rfloor$,
$a=\lfloor m/2\rfloor$, $c=m-a$. Keep the lowest $a$ input bits
and $c$ output bits in each copy and fix all higher bits to zero.
All these labels are valid. Every square submatrix of the resulting
$2^a$ by $2^c$ Fourier rectangle is nonsingular. In fact, a dependence
among $k$ rows evaluated at $k$ columns would give a nonzero polynomial
of at most $k$ terms and degree $D\le2^a-1$ vanishing at $k$ distinct
points $\zeta_N^y$, $0\le y<2^c$. Divide out the smallest monomial.
For $D>0$ the points lie in a sector of angular width strictly below
$2\pi/D$, since $(2^a-1)(2^c-1)<N$. Hayman's sector bound
\cite[Theorem~1.3]{hr} gives fewer than $k$ zeros in such a sector.
A constant polynomial is immediate.

The two cross matrices for any cut of the retained legs are
submatrices of this rectangle, up to diagonal scalings. If one side
contains $u$ input and $v$ output legs, the binary rank exponent is
$\min(u,c-v)+\min(v,a-u)=\min(u+v,m-u-v)$, since $|a-c|\le1$.
Mark all $bm$ retained terminals, and use $r=\lfloor m/2\rfloor$.
The same component count gives $S_2=\Omega(bm)$ from the retained
terminals alone. Applying Lemma~\ref{lem:separator} to the original
and planarized graphs proves the claimed lower bounds.

For the matching upper bound, use the reduction of
Theorem~\ref{thm:mod-upper} on a line. Each of its three binary
transforms costs $O(d^2)$ by the full-band construction. All remaining
operations fit in $O(d)$ adjacent sites with $O(d^2)$ gates, as
follows. A constant number of registers can be interleaved by
adjacent swaps at cost $O(d^2)$ per rearrangement. On interleaved
registers, addition and comparison take $O(d)$ gates by computing
the carries locally in order, writing the result and reversing the
carry calculation. In-place reversible updates can use a fresh
register and clear the old value by the inverse update.
To form a product, accumulate $d$ shifted partial products. For
each partial product distribute its controlling bit by a chain of
controlled additions into zeros, form the selected word locally,
add it to the accumulator, and reverse the word preparation and
distribution. The multiplicand can be shifted one site per digit
between consecutive additions with $O(d)$ adjacent swaps, by
reserving a track of $2d$ slots with zeros at the high end.
The accumulator stays in place. All tracks have constant spacing.
Thus the entire multiplication and its inverse each cost $O(d^2)$.
Comparisons, reflections and single-bit phases require no larger
bound. Running the $b$ circuits on disjoint lines proves attainment.
\end{proof}

The full transform with $b=1$ consequently needs $\Omega(n^2)$
gates on every fixed surface. A linear-size circuit for it would
require genus $\Omega(n)$ and crossing number $\Omega(n^2)$.

\section{Approximate QFTs on surfaces}\label{sec:approx}

We return to binary digits and the angles in~\eqref{eq:band}.
A matrix of large rank may be close to one of small rank.
We select many cuts, each of which forces a loss of squared
overlap. To combine these losses we expand the phases between
different parts into products of one-bit unitaries.

\subsection{A bound on normalized overlap}

Consider $b$ copies of $U_{n,L}$, where $2\le L\le n$. Put
$T=bn$ and $U=U_{n,L}^{\otimes b}$. Positions are numbered within
each copy. For any nonzero matrix $A$ of the same size as $U$, put
\[
 \gamma(A,U)=\frac{|\operatorname{Tr}(A^\dagger U)|}
                   {\|A\|_{\rm F}\|U\|_{\rm F}},\qquad
 \|U\|_{\rm F}=2^{T/2}.
\]
Here $\|\cdot\|_{\rm F}$ denotes the Frobenius norm.
For an integer $1\le r\le\min\{L-1,\lfloor n/2\rfloor\}$ define
\begin{equation}\label{eq:rchoice}
 \delta_r=2^{-r\,2^{3r}},\qquad
 R_r=\left\lceil\log(16\pi r/\delta_r^2)\right\rceil,\qquad
 B_r(T)=\delta_r^2\max\left\{1,\frac{T}{r^2R_r}\right\}.
\end{equation}

\begin{theorem}[Overlap and topology]\label{thm:overlap}
Let a tensor network $G$ of maximum degree four with binary edges
represent $A$. It has $S$ internal vertices and $2T$ distinct
terminals, each carrying one free bit and incident with at most one
network edge. Write $g$ for its orientable genus. There exist
absolute $c,c_1>0$ such that, for every admissible $r$, either
condition
\begin{equation}\label{eq:smallsurface}
 (g+T/r)S\le cT^2
 \qquad\text{or}\qquad S+\crs(G)\le cTr
\end{equation}
implies $\gamma(A,U)\le\exp(-c_1 B_r(T))$.
\end{theorem}

For fixed $r$ the exponent is linear in $T$. Allowing $r$ to grow
increases the size threshold at the cost of a smaller exponent.
The theorem applies to arbitrary complex tensors, in particular
to the Kraus operators of individual branches. It also controls
relative Frobenius error through the identity
\[
 \min_{\lambda\in\C}
 \frac{\|\lambda A-U\|_{\rm F}^2}{\|U\|_{\rm F}^2}
 =1-\gamma(A,U)^2 .
\]

\subsection{A quantitative estimate for one cut}

Let $\partial C$ be the set of edges with exactly one endpoint in
a vertex set $C$. Write $a(C)$ for its number of input terminals
and $e(C)=|\partial C|$. Fix
$1\le r\le\min\{L-1,\lfloor n/2\rfloor\}$.
Call $C$ good if $1\le a(C)\le r$ and $e(C)<a(C)/4$.

\begin{lemma}[Selected digits]\label{lem:localdigits}
For each good $C$ one can select $m$ disjoint pairs $X_i,Y_j$
within copies, one terminal of each pair in $C$ and the other
outside, with
\[
 e(C)<a(C)/4\le m\le a(C),\qquad 0\le j-i\le r.
\]
The terminals in $C$ selected this way are either all inputs or all
outputs. Set all other digits to zero in $U$ and form a matrix
$M_C$ with the selected inside digits as rows and the selected outside
digits as columns. Normalize it to Frobenius norm one. Then
\begin{equation}\label{eq:least}
 \sigma_{\min}(M_C)\ \ge\ \delta_r.
\end{equation}
\end{lemma}

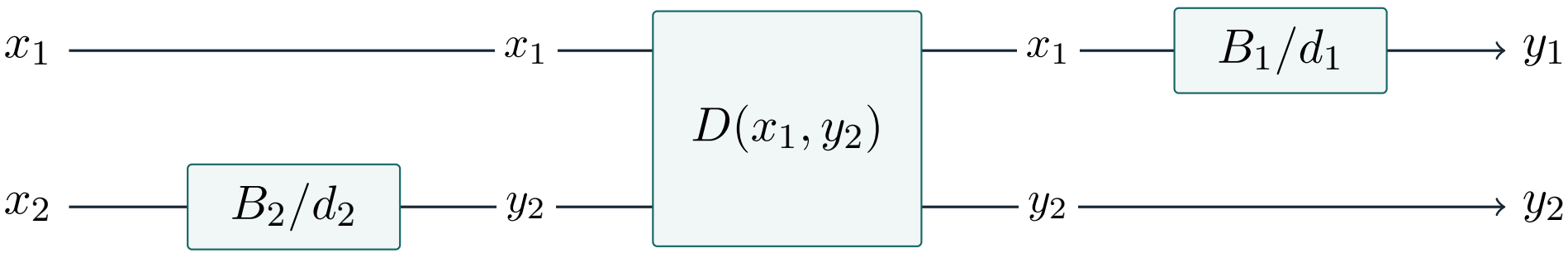
\begin{figure}[ht]
\centering
\begin{tikzpicture}[x=1cm,y=1cm,
  box/.style={draw=teal,fill=teal!6,rounded corners=1pt,
  minimum width=1.7cm,minimum height=.68cm,inner sep=2pt},
  leg/.style={font=\small,fill=white,inner sep=2pt}]
\draw[ink,semithick,->] (0,1.25)--(11.5,1.25);
\draw[ink,semithick,->] (0,0)--(11.5,0);
\node[left] at (0,1.25) {$x_1$};
\node[left] at (0,0) {$x_2$};
\node[right] at (11.5,1.25) {$y_1$};
\node[right] at (11.5,0) {$y_2$};
\node[box] at (1.8,0) {$B_2/d_2$};
\node[box,minimum height=1.88cm,minimum width=2.15cm] at (5.75,.625)
  {$D(x_1,y_2)$};
\node[box] at (9.7,1.25) {$B_1/d_1$};
\node[leg] at (3.66,1.25) {$x_1$};
\node[leg] at (3.66,0) {$y_2$};
\node[leg] at (7.84,1.25) {$x_1$};
\node[leg] at (7.84,0) {$y_2$};
\end{tikzpicture}
\caption{The matrix product for two windows, read from left to right.
Window 1 precedes window 2 in digit order. After processing window 2,
the diagonal matrix $D$ inserts all phases from $x_1$ to $y_2$.
The window matrices have Frobenius norm one and need not be unitary.}
\label{fig:windows}
\end{figure}

\begin{proof}
\emph{Choosing short pairs.}\enspace
In a copy with $a'$ inputs in $C$ apply~\eqref{eq:input} to the
auxiliary band of width $r+1$. As $a'\le r\le n/2$, we can take
$a'$ crossing pairs from a matching. Pool these pairs over the
copies. Keep the more frequent of the two orientations, according
to whether the input is inside or outside. Next keep the more
frequent parity of $\lfloor i/r\rfloor$. At least $a(C)/4$ pairs
remain. A pair with $k=\lfloor i/r\rfloor$ lies in the window
$[kr,(k+2)r)$ of its copy. Distinct retained windows in one copy
are disjoint. We use the narrower band only for the matching.
The matrix $M_C$ retains every interaction of the target among the
selected digits.

\proofstep{One window}
In a window containing $t$ pairs, let $B$ be the $d$ by $d$ matrix
of their phases, with $d=2^t$, outputs indexing rows and inputs
indexing columns. The selected pairs give a perfect matching.
Theorem~\ref{thm:minor}, with output positions $n-1-j$, gives
$\det B\ne0$. All entries are $2^{2r}$-th roots of unity because
$j-i+1\le2r$ within the window. Thus $\det B$ is a nonzero
algebraic integer in the cyclotomic field $\Q(\zeta_{2^{2r}})$,
which has degree $D=2^{2r-1}$ over $\Q$. Its field norm has absolute value at least one.
Under each of the $D$ embeddings every entry still has modulus one,
so Hadamard's inequality bounds the absolute determinant by
$d^{d/2}$. Taking the product over all embeddings gives
\[
 |\det B|\ge d^{-d(D-1)/2},\qquad
 \sigma_{\min}(B/d)\ge|\det(B/d)|
      \ge d^{-d(D+1)/2}\ge 2^{-t\,2^{3r}}.
\]
The first singular-value inequality uses $\|B/d\|_{\rm F}=1$.
The last estimate uses $t\le r$.

\proofstep{Combining the windows}
Within each copy process windows in decreasing order of position.
Apply $B/d$ to replace a window's input digits by its output digits.
Then apply the diagonal unitary of all retained phases between these
outputs and the still unprocessed inputs in earlier windows.
There are no terms between a later input and an earlier output
because $i\le j$. For example, the two-window product in
Figure~\ref{fig:windows} is
\[
 (B_1/d_1\otimes I)\,D\,(I\otimes B_2/d_2),
\]
where $D$ is diagonal in the basis of the earlier inputs and later
outputs. In general every interaction occurs exactly once.
The factors $1/d$ multiply to $2^{-m}$, precisely the normalization
of the matrix of phases. Up to permutations and possibly a transpose,
the resulting matrix is $M_C$. Taking the product of the least
singular values gives $2^{-m\,2^{3r}}\ge\delta_r$ as a lower bound.
\end{proof}

\subsection{Many cuts with separated digits}

Fix any admissible $r$ and put $R=R_r$ as in~\eqref{eq:rchoice}.
In particular $R\ge r$.

\begin{lemma}[Separated parts]\label{lem:parts}
Suppose either $S\le T/8$ or $(g+T/r)S\le cT^2$ for a
sufficiently small absolute $c$.
Either $\gamma(A,U)^2\le 2^{-T/4}$ or there are
\begin{equation}\label{eq:packing}
 K=\Omega\!\left(\max\left\{1,\frac{T}{r^2 R}\right\}\right)
\end{equation}
disjoint good parts with selections as in Lemma~\ref{lem:localdigits}.
Each selected outside terminal lies outside the union of the chosen
parts. Within any copy, the positions of selected terminals belonging
to selections for different parts differ by more than $R$.
\end{lemma}

\begin{proof}
First suppose $S>T/8$. There are $P=S+2T\le17S$ vertices.
Mark the $T$ inputs. The partition in the proof of
Lemma~\ref{lem:separator} does not use its boundary hypothesis.
It gives parts with $a(C)\le r$ and
\[
 \sum_C e(C)=O\!\left(\sqrt{gP}+\sqrt{PT/r}\right)\le T/8
\]
by the size hypothesis, upon decreasing $c$. Parts that are not
good account for at most $4\sum_C e(C)\le T/2$ inputs. Thus there
are at least $T/(2r)$ good parts.

If $S\le T/8$, at most $4S$ inputs touch internal vertices.
All other inputs are isolated or belong to a component consisting
of two terminals. Suppose that $q\ge T/4$ inputs belong to components
consisting of two inputs. The normalized vector of $A$ factors across
these $q$ terminals and their complement. The normalized vector of
$U$ has reduced density matrix $2^{-q}I$ on these inputs, by unitarity.
Projecting onto the pure factor of $A$ therefore gives
$\gamma(A,U)^2\le 2^{-q}$. Otherwise at least $T/4$ inputs belong
to components with a single input and no internal vertex. These
components are good.

In either case with $\Omega(T/r)$ good parts, choose pairs for
each by Lemma~\ref{lem:localdigits}. Form a conflict graph on these
parts. Join two parts if a selected outside terminal of one lies in
the other. Each part generates at most $r$ such edges, so these
edges contribute at most $2r$ to the average degree. Also join two
parts if any of their selected \emph{inside} positions in a common
copy differ by at most $R+2r$. There are only two terminals per
position in each copy. Since inside terminals are distinct, this
second rule contributes degree $O(rR)$.

A graph of average degree $\bar d$ has an independent set of size
at least its order divided by $1+\bar d$. Indeed, in a random
ordering keep every vertex preceding all its neighbors and use
convexity of $1/(1+x)$. Since there is at least one good part,
this gives~\eqref{eq:packing}. Each outside
position lies within $r$ of its inside partner in the same copy.
Consequently the selected positions from distinct chosen parts
are more than $R$ apart within each copy. In particular no outside
terminal is selected twice.
\end{proof}

\subsection{Simultaneous projections}

\begin{proof}[Proof of Theorem~\ref{thm:overlap}]
Assume the first inequality of~\eqref{eq:smallsurface}. We may
take the $K$ parts given by Lemma~\ref{lem:parts}, since its
other conclusion suffices. Write $R=R_r$. Let $m_C$ be the number of pairs for
part $C$ and put $M=\sum_C m_C$. Fix all unselected digits to an
arbitrary assignment $z$, obtaining slices $A_z,U_z$ on the $2M$
remaining bits. We regard a slice as a vector with the Frobenius
inner product.

\proofstep{The target slice}
Each of the $2^{2M}$ entries of $U_z$ has modulus $2^{-T/2}$.
A phase with exactly one selected endpoint acts on just one of
these bits. A phase with neither endpoint selected is a scalar.
Thus, after ordering the coordinates by part, we have
\begin{equation}\label{eq:pinprod}
 \|U_z\|_{\rm F}=2^{M-T/2},\qquad
 \frac{\operatorname{vec}(U_z)}{\|U_z\|_{\rm F}}
 = e^{i\theta_z}D_{\rm cross}
     \bigotimes_C D_{C,z}\operatorname{vec}(M_C).
\end{equation}
Here $D_{C,z}$ is a tensor product of one-bit diagonal unitaries.
The diagonal unitary $D_{\rm cross}$ contains precisely the phases
between selections for distinct parts. Only digits in the same copy
interact. For each selected input, the sum of the angles to
outputs in other selections is bounded by the tail
$2\pi\sum_{d>R}2^{-(d+1)}\le 2\pi 2^{-R}$. There are at most
$Kr$ selected inputs. Thus the sum $\Theta_{\rm cross}$ of all
these angles satisfies
\[
 \Theta_{\rm cross}\le 2\pi Kr\,2^{-R}\le K\delta_r^2/8.
\]

\proofstep{The approximating slice}
Flatten $A_z$ at $C$, taking its remaining terminals in $C$ as rows.
These are exactly the $m_C$ inside bits, since every selected
outside terminal lies outside all chosen parts. Summing over the
boundary bits expresses this matrix as a sum of at most $2^{e(C)}$
rank-one terms, even after fixing $z$. Let $Q_{C,z}$ be the orthogonal projector onto
its column space, extended by the identity on all other bits.
For a zero slice take the zero projector. The projectors act on
disjoint sets of bits, so their product $Q_z$ fixes
$\operatorname{vec}(A_z)$.

For any product $W$ of one-bit unitaries on the $2M$ selected bits,
each local reduced state on the $m_C$ inside bits of
$W\bigotimes_C D_{C,z}\operatorname{vec}(M_C)$ has least eigenvalue
at least $\delta_r^2$ by~\eqref{eq:least}. Indeed the one-bit
unitaries preserve the singular values across each local cut.
Since $\rank Q_{C,z}\le2^{e(C)}<2^{m_C}$, the complementary
projection removes squared norm at least $\delta_r^2$ in that
factor. By the product structure,
\[
 \left\|Q_z W\bigotimes_C D_{C,z}\operatorname{vec}(M_C)\right\|
 \le (1-\delta_r^2)^{K/2}.
\]

\proofstep{Restoring the phases between parts}
A norm estimate on $D_{\rm cross}-I$ would give an additive error.
We need a multiplicative estimate to retain exponential decay.
Let $Z_1,Z_2$ denote Pauli $Z$ on the endpoints of an interaction.
The controlled phase with entries $e^{i\theta xy}$ is
\[
 e^{i\theta/4}e^{-i\theta Z_1/4}e^{-i\theta Z_2/4}
 \bigl(\cos(\theta/4)I+i\sin(\theta/4)Z_1Z_2\bigr).
\]
This is a linear combination of two products of one-bit unitaries.
The sum of the absolute coefficients is at most $1+|\theta|/4$.
Multiplying the expansions, even for interactions sharing a bit,
gives $D_{\rm cross}=\sum_\ell c_\ell W_\ell$ with each $W_\ell$
a product of one-bit unitaries and
$\sum_\ell|c_\ell|\le\exp(\Theta_{\rm cross}/4)$. Applying the
preceding projection estimate termwise to~\eqref{eq:pinprod} gives
\[
 \frac{\|Q_z\operatorname{vec}(U_z)\|}{\|U_z\|_{\rm F}}
 \le e^{\Theta_{\rm cross}/4}(1-\delta_r^2)^{K/2}
 \le e^{-K\delta_r^2/4}.
\]
Although $Q_z$ may depend on $z$, the estimate is uniform.
Since $Q_z$ fixes the approximating slice, Cauchy--Schwarz gives
\begin{equation}\label{eq:overlapbound}
 \gamma(A,U)
 \le e^{-K\delta_r^2/4}
    \frac{\sum_z\|A_z\|_{\rm F}\|U_z\|_{\rm F}}
         {\|A\|_{\rm F}\|U\|_{\rm F}}
 \le e^{-K\delta_r^2/4}.
\end{equation}
By~\eqref{eq:packing} this proves the stated bound. The alternative
$\gamma(A,U)^2\le2^{-T/4}$ in Lemma~\ref{lem:parts} also suffices,
since $B_r(T)\le T$.

For the second inequality of~\eqref{eq:smallsurface}, replace
each crossing in a minimum-crossing drawing by a tensor passing
the two bits straight through. The planar network represents the
same $A$ and has $S+\crs(G)$ internal vertices. The planar case
of the first inequality applies.
\end{proof}

\subsection{Channel error and circuit size}\label{sec:channel}

We use the finite adaptive model of Section~\ref{sec:gatebranch},
with product ancillas. Let $\mathcal E$ be a trace-preserving
channel and $\mathcal U(\rho)=U\rho U^\dagger$. Fixing the full
classical record makes every controlled choice definite.
Refine the outcomes to individual Kraus operators $A_j$, using
pure product decompositions for mixed product ancillas and a
product basis on discarded outputs. Each two-qubit operation
gives a tensor incident with at most four quantum wires.
Absorb one-qubit operations into the wires and contract fixed
ancillary endpoints. An isolated discarded input or an isolated
prepared output gives a terminal of degree zero. Before deleting
components with no terminals, absorb their scalar factors into a
retained terminal tensor. This preserves $A_j$ including its norm.
The remaining graph has at most one internal vertex per two-qubit
operation. Deletions and suppression of degree-two vertices do
not increase genus or crossing number.

With $d=2^T$, the probabilities on $I/d$ are
$p_j=\|A_j\|_{\rm F}^2/d$. Omit zero operators. Apply each channel
to half of a normalized maximally entangled state of local dimension
$d$ and test for the ideal pure output. If
$\|\mathcal E-\mathcal U\|_\diamond\le\varepsilon$, the acceptance
probability satisfies
\begin{equation}\label{eq:choi}
 1-\varepsilon/2
 \ \le\ F_{\rm e}:=\sum_j\frac{|\operatorname{Tr}(U^\dagger A_j)|^2}{d^2}
 \ =\ \sum_j p_j\,\gamma(A_j,U)^2 .
\end{equation}
Indeed the trace norm of the difference of the output states is at
most $\varepsilon$. Here $F_{\rm e}$ is the entanglement fidelity
relative to $U$ at $I/d$.

\begin{corollary}[Strong converse]\label{cor:strong}
Fix $A_0>0$. Suppose $L=n$ and every branch is planar and uses
at most $A_0 T$ two-qubit operations. There is a constant
$\kappa=\kappa(A_0)>0$ such that for all sufficiently large
$n$, uniformly in $b$,
\[
 F_{\rm e}\le e^{-\kappa T},\qquad
 \|\mathcal E-\mathcal U\|_\diamond\ge 2(1-e^{-\kappa T}).
\]
\end{corollary}
\begin{proof}
Take a fixed integer $r\ge\max\{1,A_0/c\}$. For $n\ge2r$ it
is admissible, and every branch satisfies~\eqref{eq:smallsurface}.
Since $B_r(T)\ge T\delta_r^2/(r^2R_r)$,
Theorem~\ref{thm:overlap} gives
$\gamma(A_j,U)^2\le e^{-\kappa T}$ on every nonzero refined branch,
where $\kappa=2c_1\delta_r^2/(r^2R_r)>0$. The weights in
\eqref{eq:choi} sum to one by trace preservation. Thus
$F_{\rm e}\le e^{-\kappa T}$, and testing the ideal Choi projector
gives $\|\mathcal E-\mathcal U\|_\diamond\ge 2(1-F_{\rm e})$.
\end{proof}

The branch budget cannot be replaced by an expected budget.
For $b=1$, run the exact planar QFT with probability $1/n$ and
the identity otherwise. The expected cost is $O(n)$, but the
diamond error is at most $2(1-1/n)$. We next bound the probability
of a cheap branch at a prescribed accuracy.

\begin{corollary}[Dependence on accuracy]\label{cor:apxchannel}
Fix $\varepsilon_0<2$ and let $0<\varepsilon\le\varepsilon_0$.
Put $h_\varepsilon=\min\{L,\log\log(T/\varepsilon)\}$.
For $\|\mathcal E-\mathcal U\|_\diamond\le\varepsilon$, with
probability at least $1-\varepsilon/2-o(1)$ on $I/d$ the branch
graph satisfies both
\begin{equation}\label{eq:precise}
 (g+T/h_\varepsilon)S_2>c_2T^2,\qquad
 S_2+\crs(G)>c_2Th_\varepsilon
\end{equation}
for an absolute $c_2>0$. In particular, if all branches are planar
the expected and worst-case costs are $\Omega(Th_\varepsilon)$.
\end{corollary}
\begin{proof}
Take
\[
 r=\min\{L-1,\lfloor n/2\rfloor,
              \lfloor(\log\log(T/\varepsilon))/8\rfloor\}.
\]
For sufficiently large $T$, this is admissible and
$h_\varepsilon/16\le r\le h_\varepsilon$ uniformly. Indeed
$L-1\ge L/2$, $\lfloor n/2\rfloor\ge L/3$, and the last floor
reduces its argument by at most a factor of two once it exceeds one. Let $p$ be the probability of branches satisfying at
least one small-size condition in~\eqref{eq:smallsurface}, with
$S$ replaced by $S_2$. Theorem~\ref{thm:overlap} and~\eqref{eq:choi}
give
\[
 p\left(1-e^{-2c_1 B_r(T)}\right)\le 1-F_{\rm e}\le\varepsilon/2.
\]
If $\varepsilon\ge1/T$, then
$2r2^{3r}=o(\log T)$ and $\log(r^2 R_r)=o(\log T)$, so
$B_r(T)\ge T^{1-o(1)}$. Hence $p\le\varepsilon/2+o(1)$.
If $\varepsilon<1/T$, set $s=\log(1/\varepsilon)>\log T$.
Now $r\le(\log(2s))/8$, so $2r2^{3r}=o(s)$ and
$B_r(T)\ge\delta_r^2\ge\sqrt{\varepsilon}$ for large $T$.
By concavity, $1-e^{-2c_1 x}\ge(1-e^{-2c_1})\min\{1,x\}$ for $x\ge0$,
so $p=O(\sqrt\varepsilon)=o(1)$.
On the remaining branches, $g+T/r\le16(g+T/h_\varepsilon)$
and $Tr\ge Th_\varepsilon/16$. Thus $c_2=c/16$ suffices in
\eqref{eq:precise}.
\end{proof}

For $b=1$ this proves Theorem~\ref{thm:apx}. In particular, for
the full QFT at error $2^{-n}$ every planar implementation needs
$\Omega(n\log n)$ two-qubit operations in expectation.
For comparison, \cite[Theorem~I.1]{meb-unitary} reports an
unrestricted $O(n)$-gate circuit at that accuracy with discarded
ancillas. Its authors state that they have not checked the proof.
Neither our lower bound nor Corollary~\ref{cor:toposep} relies on
that claim. At error $2^{-2^n}$ the planar lower bound reaches
$\Omega(n^2)$, matching exact synthesis.

\begin{proof}[Proof of Corollary~\ref{cor:toposep}]
For the unrestricted upper bound we use the cost estimate in
Mele, Eisert and Bittel~\cite[Secs.~II, V--VI]{meb-adaptive}.
Their Theorem~I.1 states the inverse-polynomial case, but the
analysis following their Eqs.~(23)--(24) applies to every
$0<\varepsilon<1$. Starting with product ancillas, their circuit
achieves diamond error at most $\varepsilon$ using
$O(n+\ell^3)$ elementary quantum operations on every branch,
where $\ell=\lceil\log(16\pi n/\varepsilon)\rceil$.
This count includes state preparation and bounds the number of
two-qubit operations in our model, which allows arbitrary one-qubit
gates and classical feedforward. For $\varepsilon\ge\varepsilon_n$,
$\ell\le n^{1/3}+\log(16\pi n)+1=O(n^{1/3})$, so the cost is $O(n)$.

The unrestricted lower bound does not assume planarity. Take $T=n$
and $r=1$ in the $S\le T/8$ case of Lemma~\ref{lem:parts}.
The projection argument in~\eqref{eq:overlapbound} gives
$\gamma(A_j,U)^2\le\exp(-\Omega(n))$ on every nonzero refined
branch using at most $n/8$ two-qubit operations. Hence by
\eqref{eq:choi} the probability of exceeding $n/8$ on the maximally
mixed input is at least $1-\varepsilon_0/2-o(1)$. This proves
the unrestricted $\Omega(n)$ bound even in expectation.

For planar circuits take $T=L=n$ in Corollary~\ref{cor:apxchannel}.
Throughout the stated range,
\[
 \log\log(n/\varepsilon)\le\log\log(n/\varepsilon_n)
 =\log(\log n+n^{1/3})=\tfrac13\log n+o(1).
\]
Thus the minimum defining $h_\varepsilon$ equals
$\log\log(n/\varepsilon)$ for all sufficiently large $n$.
At $\varepsilon_n$ the planar lower bound is $\Omega(n\log n)$.
Dividing by the unrestricted $O(n)$ upper bound gives the claimed
ratio. Both lower bounds hold for expected and worst-case costs.

For fixed $\alpha>0$, $n^{-\alpha}\ge\varepsilon_n$ for all
sufficiently large $n$ since $\alpha\log n=o(n^{1/3})$.
For $n^{-\alpha}\le\varepsilon\le\varepsilon_0$ we therefore have
$C_{\rm pl}(n,\varepsilon)=\Omega(n\log\log n)$. For the upper
bound in this range put $k=\lceil\alpha\rceil$.
For large $n$, the cutoff $L=(k+1)\lceil\log n\rceil+4$ is at most
$n$ and gives error at most $2\pi n2^{-L}\le n^{-k}\le\varepsilon$
by~\eqref{eq:cuterr}. Theorem~\ref{thm:graph} gives a planar circuit
of size $O_\alpha(n\log n)$.
\end{proof}

\subsection{Postselection and average fidelity}

The same overlap estimate applies even if the success probability
depends on the input. We state the error condition explicitly
because normalizing a successful output need not give a linear map.

\begin{corollary}[Conditioning on success]\label{cor:post}
Let $\mathcal S$ be the trace-nonincreasing operation consisting of
the successful records of a circuit as above, with
$p_s=\operatorname{Tr}\mathcal S(I/d)>0$. For every pure input
$\psi=\ket\psi\langle\psi|$ with $p(\psi)=\operatorname{Tr}\mathcal S(\psi)>0$,
suppose
\[
 \left\|\mathcal S(\psi)/p(\psi)-U\psi U^\dagger\right\|_1
 \le\varepsilon .
\]
Then the probability bound of Corollary~\ref{cor:apxchannel} holds
on $I/d$ conditional on success, for the same error range.
In particular, if every successful branch is planar, then
$\E_{I/d}[S_2\mid\mathrm{success}]=\Omega(Th_\varepsilon)$.
The implied constant is independent of $p_s$.
\end{corollary}
\begin{proof}
Let $F_s=\sum_{j\ {\rm successful}}(p_j/p_s)\gamma(A_j,U)^2$.
For each pure input the acceptance probability of the ideal
projector, before normalization, is at least
$(1-\varepsilon/2)p(\psi)$, including when $p(\psi)=0$.
Average over Haar-random $\psi$. By the second-moment identity
$\int\psi^{\otimes 2}\,d\psi=(I+\mathrm{SWAP})/(d(d+1))$,
\[
 (1-\varepsilon/2)p_s
 \le \sum_{j\ {\rm successful}}\int
      |\langle\psi|U^\dagger A_j|\psi\rangle|^2\,d\psi
 = p_s\,\frac{1+d F_s}{d+1}.
\]
This is the usual average-fidelity calculation~\cite{nielsenavg}
applied to the unnormalized successful operation. Thus
$1-F_s\le(1+1/d)\varepsilon/2$. The proof of
Corollary~\ref{cor:apxchannel} now applies with the conditional
weights $p_j/p_s$. The factor $1+1/d$ contributes only $o(1)$
to the probability estimate.
\end{proof}

Under the same assumption that every successful branch is planar,
successful records contribute $\Omega(p_s Th_\varepsilon)$ to the
unconditional expected cost on $I/d$. For a trace-preserving
circuit the same identity gives average pure-state fidelity
$(1+d F_{\rm e})/(d+1)$, which is exponentially small under the
hypotheses of Corollary~\ref{cor:strong}.

\subsection{A strong converse for product inputs}

The Haar average above can be replaced by a test in which each input
qubit is prepared independently in one of four states. We state the
result for one copy of $U=F_{2^n}$.

\begin{proposition}[Four-state test]\label{prop:bb}
Fix $A_0>0$. Suppose the ancillas are in a product state and every
successful branch is planar and uses at most $A_0n$ two-qubit
operations. Choose each input qubit independently and uniformly from
$\{\ket0,\ket1,\ket+,\ket-\}$. Write $p(\psi)$ for the success
probability on the resulting input $\ket\psi$ and $F(\psi)$ for the
probability that the normalized successful output passes the
projection onto $U\ket\psi$. Set $p(\psi)F(\psi)=0$ when
$p(\psi)=0$. If $\E_\psi p(\psi)>0$, then for some $c=c(A_0)>0$
and all sufficiently large $n$,
\[
 \frac{\E_\psi[p(\psi)F(\psi)]}{\E_\psi p(\psi)}\le e^{-cn}.
\]
In particular, for a trace-preserving circuit without postselection,
all but an $e^{-cn/2}$ fraction of these inputs have trace-norm
error at least $2(1-e^{-cn/2})$.
\end{proposition}
\begin{proof}
For each nonzero refined successful operator $A_j$ write
\[
 U^\dagger A_j=\sum_{P\in\{I,X,Y,Z\}^{\otimes n}} a_{jP}P,
 \qquad
 \sum_P |a_{jP}|^2=2^{-n}\|A_j\|_{\mathrm F}^2=p_j .
\]
Right multiplication by $P$ changes only the one-qubit input maps.
Thus the branch estimate in the proof of Corollary~\ref{cor:strong}
gives, uniformly in $j$ and $P$,
\[
 |a_{jP}|^2=2^{-2n}|\operatorname{Tr}(U^\dagger A_jP)|^2
 =p_j\gamma(A_jP,U)^2\le p_j e^{-\kappa n}.
\]
On a single random input qubit the expectation values of $I,X,Y,Z$
have pairwise zero cross moments and second moments $1,1/2,0,1/2$,
respectively. By independence,
\[
 \E_\psi|\langle\psi|U^\dagger A_j|\psi\rangle|^2
 \le\sum_P 2^{-\mathrm{wt}(P)}|a_{jP}|^2 ,
\]
where $\mathrm{wt}(P)$ counts nonidentity factors.

Choose $0<\alpha<1/2$ so that
$-\alpha\ln\alpha-(1-\alpha)\ln(1-\alpha)+\alpha\ln 3<\kappa/2$.
By the binomial bound there are at most $e^{\kappa n/2}$ strings
of weight at most $\alpha n$. These contribute at most
$p_je^{-\kappa n/2}$, and the remaining strings contribute at most
$p_j2^{-\alpha n}$. Summing over successful $j$ gives the numerator
of the stated ratio on the left. The mean input is $I/2^n$, so the
denominator is $\sum_j p_j$. This proves the bound for some $c>0$.
Without postselection, Markov's inequality bounds the fraction with
$F(\psi)>e^{-cn/2}$ by $e^{-cn/2}$. Testing the ideal projector
gives trace-norm error at least $2(1-F(\psi))$.
\end{proof}

\subsection{Entangled resource qubits}\label{sec:resources}

We prove Theorem~\ref{thm:resource}. In this subsection the target
is $U=F_{2^n}$ and the initial ancillary state is
$\rho_a\otimes\bigotimes_i\sigma_i$, independent of the input.
Here $\rho_a$ is arbitrary on $a$ qubits, each $\sigma_i$ is a
one-qubit state and no further purification is accessible. The
circuit may consume $\rho_a$. Fix a classical record and refine
it as in Section~\ref{sec:channel}, using a pure-state decomposition
of $\rho_a$ on all its qubits jointly. Before contracting this
pure state, keep each of its qubits as a separate terminal in
the time-unfolded graph. It is this graph that must be planar.
The resource state itself will enter only through its indices
at these terminals.

A direct comparison with maximally mixed ancillas incurs a factor
of $2^a$ in a probability bound, since $\rho_a\preceq 2^a(I/2^a)$.
We can avoid this loss by charging each resource terminal locally
to the part containing it. The relevant quantity is the deficit
of resource terminals relative to all $2n$ data terminals.

\begin{lemma}[Overlap with resource inputs]\label{lem:portbound}
Let $U=F_{2^n}$ and let $A$ be a nonzero refined Kraus operator
of a branch with $S$ two-qubit operations. Suppose its diagram $G$
is planar before the $a$ resource terminals are contracted with
an arbitrary pure state on $a$ qubits. There are absolute constants
$c,c'>0$ such that if $0<\delta\le1$, $a\le(2-\delta)n$ and
$1\le r\le\delta n/8$ is an integer, then
\[
 S+4n\le c\delta^2 nr
 \quad\Longrightarrow\quad
 \gamma(A,U)^2\le
 \exp\!\left(-c'\delta_r^2
       \max\left\{1,\frac{\delta n}{r^2R_r}\right\}\right),
\]
where $\delta_r,R_r$ are as in~\eqref{eq:rchoice}.
\end{lemma}
\begin{proof}
\proofstep{Counting both inputs and outputs}
Keep a separate terminal for each resource qubit. After absorbing
one-qubit operations and contracting fixed product ancillas, the
graph has $P\le S+2n+a\le S+4n$ vertices and maximum degree four.
Mark all $2n$ data terminals. The planar partition in the proof of
Lemma~\ref{lem:separator} gives parts $C$ with at most $r$ marked
terminals each. For sufficiently small $c$ the total boundary satisfies
\[
 \sum_C e(C)=O(\sqrt{Pn/r})\le\delta n/4.
\]
Write $a_C$ for the number of resource terminals in $C$.

Call $X_i$ usable if $i\le n-r$ and $Y_j$ usable if $j\ge r-1$.
Let $m_C$ count the usable terminals in $C$. We have
\[
 \sum_C\bigl(m_C-e(C)-a_C\bigr)
 \ge 2n-2(r-1)-\delta n/4-a\ge\delta n/2.
\]
Each summand is at most $r$. Hence at least $\delta n/(2r)$ parts
satisfy $m_C>e(C)+a_C$.

\proofstep{Pairing every usable terminal}
Fix such a part $C$. Let $u,v$ count all its data inputs and
outputs, respectively, including those that are unusable.
Thus $u+v\le r$. Initially mark as occupied the positions of all
outputs in $C$. Visit the usable inputs $X_i$ in $C$ in increasing
order of $i$. Pair $X_i$ with the first unoccupied $Y_j$ at or
after $i$ and mark $j$ occupied. Before each choice at most
$v+u-1\le r-1$ positions are occupied, so $i\le j<i+r$.
After the choice every position from $i$ to $j$ is occupied.
The final set of occupied positions has size at most $u+v\le r$.
Its maximal consecutive intervals therefore give disjoint windows
of length at most $r$, each pair lying within a single window.

Independently, start with the positions of all inputs in $C$
occupied. Visit the usable outputs $Y_j$ in $C$ in decreasing
order and pair each with the last unoccupied $X_i$ at or before
$j$, marking $i$ occupied. Again $0\le j-i<r$ and the pairs lie
in disjoint windows of length at most $r$ for this orientation.
The two procedures use disjoint terminals since each pairs an
inside terminal with an outside terminal of the opposite type.

\proofstep{The local phase matrix}
Retain these $m_C$ pairs in $U$ and fix the other digits to zero.
Let $M_C$ be the matrix with the inside digits as rows and the
outside digits as columns, normalized to Frobenius norm one.
Phases joining two inside digits or two outside digits give
diagonal unitaries on the rows or columns. Removing these phases
leaves, up to permutations, a tensor product of the two matrices
for the two orientations, one transposed. Thus the windows for
different orientations may overlap.

Within one orientation consider a window containing $t>0$ pairs.
Its phase matrix $B$ of order $d=2^t$ has nonzero determinant by
Theorem~\ref{thm:minor}, since the selected pairs form a perfect
matching. Its entries are $2^r$-th roots of unity. As in the proof
of Lemma~\ref{lem:localdigits}, the field norm of $\det B$ and
Hadamard's inequality for its conjugates give
\[
 \sigma_{\min}(B/d)\ge|\det(B/d)|
 \ge d^{-d(2^{r-1}+1)/2}\ge 2^{-t\,2^{3r}}.
\]
Process the windows of this orientation in decreasing order,
replacing their inputs by outputs with the matrices $B/d$.
After each replacement insert the diagonal phases between the new
outputs and the unprocessed inputs. No later input interacts with
an earlier output. This accounts for every phase of the orientation.
The normalizing factors over both orientations multiply to
$2^{-m_C}$. Multiplying the singular-value bounds gives
$\sigma_{\min}(M_C)\ge2^{-m_C 2^{3r}}\ge\delta_r$.

\proofstep{Separating the parts}
Put $R=R_r$. As in Lemma~\ref{lem:parts}, join two of the parts
with $m_C>e(C)+a_C$ if a selected outside terminal of one lies in
the other. Each part generates at most $r$ edges, so the average
degree contributed is at most $2r$. Also join parts if two of
their selected inside terminals lie within $R+2r$ positions of
one another. Each part has at most $r$ such terminals and each
position has at most two, so this adds degree $O(rR)$. Keeping
vertices preceding all their neighbors in a random ordering and
using convexity gives an independent set of size
\[
 K=\Omega\!\left(\max\left\{1,\frac{\delta n}{r^2R}\right\}\right).
\]
All selected outside terminals of the chosen parts lie outside
their union. Since each pair spans fewer than $r$ positions,
selections of distinct chosen parts are more than $R$ positions
apart.

\proofstep{Cut ranks with the resource state}
Fix all unselected data digits to an assignment $z$. For the cut
at a chosen part $C$, place the entire resource tensor outside $C$.
Sum over the $e(C)$ boundary indices of $G$ and the $a_C$ indices
linking the resource tensor to terminals in $C$. Each assignment
gives a rank-one term or zero in the flattening of $A_z$ with
the selected inside digits of $C$ as rows. Thus its column space
has dimension at most $2^{e(C)+a_C}<2^{m_C}$. This argument
allows arbitrary entanglement among the resource inputs.

The orthogonal projections onto these column spaces act on
disjoint sets of data digits. Their product $Q_z$ fixes the
vector of $A_z$. In the normalized target slice, omitting phases
between different selections leaves the product of the local
vectors of $M_C$ up to one-bit phases and a common phase.
Even after any product of one-bit unitaries, each projection
removes squared norm at least $\delta_r^2$ in its own factor.
The omitted phases have total angle at most
$2\pi Kr2^{-R}\le K\delta_r^2/8$. Expanding them into products
of one-bit unitaries as in the proof of Theorem~\ref{thm:overlap}
gives
\[
 \frac{\|Q_z\operatorname{vec}(U_z)\|}{\|U_z\|_{\rm F}}
 \le \exp(K\delta_r^2/32)(1-\delta_r^2)^{K/2}
 \le \exp(-K\delta_r^2/4).
\]
The bound is uniform in $z$. Cauchy--Schwarz over the slices as
in~\eqref{eq:overlapbound} gives the same upper bound on
$\gamma(A,U)$. Squaring and using the lower bound on $K$ proves
the claim.
\end{proof}

\begin{proposition}[Gate cost as a function of the resource deficit]
\label{prop:res}
Set
\[
 q=\min\{1,\max\{0,2-a/n\}\},\quad
 H=\min\{n,\log\log(n/\varepsilon)\},\quad
 J=\min\{H,qn\}.
\]
For either accuracy criterion of Theorem~\ref{thm:resource}, let
$\overline S$ denote the expected two-qubit count on $I/2^n$,
conditional on success when applicable. For all sufficiently large
$n$, uniformly in $a$ and $0<\varepsilon\le\varepsilon_0<2$,
\begin{equation}\label{eq:resourcecurve}
 \overline S=\Omega_{\varepsilon_0}\!\left(n(1+q^2 J)\right).
\end{equation}
\end{proposition}
\begin{proof}
Let $A_j$ be the nonzero refined successful operators, including
all records in the trace-preserving case. Write $\gamma_j=\gamma(A_j,U)$
and weight the records in proportion to $\|A_j\|_{\rm F}^2$.
These are the conditional probabilities on $I/2^n$. By~\eqref{eq:choi}
and the proof of Corollary~\ref{cor:post}, in both cases
\begin{equation}\label{eq:resourceinfid}
 \E[1-\gamma_j^2]\le(1+2^{-n})\varepsilon/2 .
\end{equation}
The second-moment calculation uses only the operators of the
successful map, so it applies to the refinement of $\rho_a$ as well.

\proofstep{A linear bound for arbitrary resources}
On a branch with $S\le n/4$ two-qubit operations, at least $n-2S$
data inputs encounter no two-qubit operation. Once the record is
fixed, each such input is isolated or connected just to a single
data output. None of these components contains a resource input.
For each $X_i$ with $i<n-1$ in such a component, at least one of
$Y_i,Y_{i+1}$ lies outside it. Choose one of these outside partners.
This gives at least $n/2-1$ components. The conflict graph argument
of Lemma~\ref{lem:parts} at $r=1$ gives $\Omega(n)$ separated pairs,
since $R_1$ is an absolute constant. Each selected inside input
has cut rank at most one. The one-pair phase matrix is nonsingular,
with phase angle $\pi$ or $\pi/2$. The simultaneous projections
in Lemma~\ref{lem:portbound} give $\gamma_j^2\le\exp(-\Omega(n))$.
Consequently~\eqref{eq:resourceinfid} puts probability at least
$1-\varepsilon_0/2-o(1)$ on $S>n/4$, proving
$\overline S=\Omega_{\varepsilon_0}(n)$.

\proofstep{The contribution of the deficit}
If $q^2J$ is bounded by a sufficiently large absolute constant,
the linear estimate suffices. Otherwise take $r=\lfloor J/8\rfloor$,
so $J/16\le r\le qn/8$. With $c$ from Lemma~\ref{lem:portbound},
the constant can be chosen so that $4n\le cq^2nr/2$. Every branch
with $S\le cq^2nr/2$ satisfies that lemma with $\delta=q$.

If $\varepsilon\ge1/n$, then $H\le\log\log n+1$ and
$q\ge 1/\sqrt H$. Since $r\le H/8$, we have
$2r2^{3r}=o(\log n)$ and $\log(r^2R_r)=o(\log n)$. The exponent
in the lemma is therefore at least $n^{1-o(1)}$ in magnitude.
The probability of these branches is at most $\varepsilon/2+o(1)$
by~\eqref{eq:resourceinfid}. If $\varepsilon<1/n$, put
$s=\log(1/\varepsilon)$. Now $r\le\log(2s)/8$ gives
$2r2^{3r}=o(s)$ and $\delta_r^2\ge\sqrt{\varepsilon}$ for large
$n$. Even one separated part yields
$1-\gamma_j^2\ge1-\exp(-c'\sqrt{\varepsilon})
\ge(1-e^{-c'})\sqrt{\varepsilon}$. These branches thus have
probability $O(\sqrt{\varepsilon})=o(1)$. In either case,
the probability of exceeding $cq^2nr/2$ is bounded away from zero.
Since $r\ge J/16$, this proves~\eqref{eq:resourcecurve}.
\end{proof}

\begin{proof}[Proof of Theorem~\ref{thm:resource}]
For $a\le(2-\delta)n$, we have $q\ge\delta$ and $J\ge\delta H$.
Proposition~\ref{prop:res} gives the expected size bounds.
For fixed error and $\overline S=O(n)$ it gives $q^2J=O(1)$.
If $qn\ge H$ this implies $q=O(1/\sqrt H)$, and if $qn<H$ then
$q<H/n=o(1/\sqrt H)$. Thus $a\ge2n-O(n/\sqrt{\log\log n})$.

For exact success, the Choi matrix has rank one, so every nonzero
refined successful operator is proportional to $U$. Taking
$r=\lfloor\delta n/8\rfloor$ in Lemma~\ref{lem:portbound} would give
$\gamma_j^2<1$ if $S+4n\le c\delta^2nr$. This proves the quadratic
bound on each such branch, and hence on each nonzero successful
record before refinement.

For a linear budget choose a fixed positive integer
$r\ge(A_0+4)/(c\delta^2)$. For large $n$ it satisfies $r\le\delta n/8$.
Lemma~\ref{lem:portbound} gives $\gamma_j^2\le e^{-\kappa n}$ on
every nonzero branch for some $\kappa=\kappa(A_0,\delta)>0$.
Averaging gives $F_{\rm e}\le e^{-\kappa n}$. The ideal Choi
projection then gives the asserted diamond-norm bound. The same
branch estimate applies after right multiplication by any product
of Pauli operators, so the four-state conclusion of
Proposition~\ref{prop:bb} also holds under this resource bound.

\proofstep{Exact implementation with a supplied Choi state}
We use Fourier-state injection, as in the block constructions
of Mele, Eisert and Bittel~\cite[Sec.~III]{meb-adaptive}.
Here we give the full-register protocol and its planar layout.
Let $d=2^n$, $\omega=e^{2\pi i/d}$ and define the cyclic operators
$X\ket y=\ket{y+1\bmod d}$ and $Z\ket y=\omega^y\ket y$.
Supply the state
\[
 \ket{\Phi_U}_{RB}=d^{-1/2}\sum_{z=0}^{d-1}\ket z_R U\ket z_B .
\]
For input register $Q$, subtract $Q$ from $R$ modulo $d$, measure
$R$ in the computational basis with result $u$, and measure $Q$
in the basis $\{U\ket v:0\le v<d\}$ with result $v$. For an input
basis vector $\ket x$, the unnormalized state on $B$ is
\[
 d^{-1}\omega^{-vx}U\ket{x+u\bmod d}
   =d^{-1}Z^u X^v U\ket x .
\]
Apply $Z^{-u}$ and then $X^{-v}$. The corrected Kraus operator
is $U/d$ for each of the $d^2$ records. All records are accepted,
so the channel is exactly the desired one, including on inputs
entangled with a reference.

The Fourier measurement uses the semiclassical procedure
of Griffiths and Niu~\cite{gn}. In $U\ket v$, output bit $j$
counted from the most significant end has relative phase
$\exp(2\pi i v/2^{j+1})$. For $j=0,\ldots,n-1$, cancel the phase
of the already measured low $j$ bits of $v$ and measure in the
Pauli $X$ basis. This implements the required basis measurement
using only one-qubit operations and classical feedforward.

Place the bits of $Q,R$ in interleaved order on one segment of
a line and those of $B$ on another. Include a constant number of
clean work bits per position. A ripple of carries or borrows
computes a modular sum or difference into a fresh register in
$O(n)$ nearest-neighbor operations. Each step acts on two adjacent
groups of constant size. After writing the result, reverse the
carry computation. For in-place subtraction, compute $R'=R-Q$,
then XOR the computed value of $R'+Q$ into the old $R$ to clear it
and exchange the two registers locally. The known shift $X^{-v}$
is implemented in the same way, and $Z^{-u}$ factors into single-qubit
phases. The quantum diagram of every branch is planar. Preparation
of $\ket{\Phi_U}$ is outside the cost model.
\end{proof}

\section{Causal depth of a truncated transform}\label{sec:cones}

The preceding gate bounds allow instantaneous classical feedforward.
Here we count all paths of influence, including classical ones.
Cleve and Watrous~\cite{cw} proved a logarithmic depth lower
bound for approximating the full QFT with bounded fan-in.
Guo et al.~\cite{guo} obtained time lower bounds for the full QFT
under geometric restrictions on propagation. We ask how much
dependence survives when the \emph{target itself} has cutoff $L$.

Consider a fixed causal circuit of local trace-preserving operations,
with ancillas independent of the input and no postselection.
Classical control is represented by explicit wires. Let $k$ be the
largest number of data inputs in the backward light cone of any
one output. For any set of outputs their joint state depends only
on the input marginal on the union of their cones. Indeed, in the
adjoint circuit an observable on those outputs propagates backwards
within that union, and the adjoint of a trace-preserving operation
preserves the identity.

\begin{theorem}[Input dependence]\label{thm:cones}
Let $T=bn$ and $2\le L\le n$. A circuit of the above form
approximating $U_{n,L}^{\otimes b}$ to diamond-norm error at most
$0<\varepsilon\le1/4$ has
\begin{equation}\label{eq:cones}
 k=\Omega\!\left(\min\left\{n,\,
 4^L\log\!\left(1+\frac{T}{4^L\varepsilon}\right)\right\}\right).
\end{equation}
For the full QFT, the backward cone of each copy's output $Y_0$
contains all inputs of that copy whenever $\varepsilon<2/\pi$.
\end{theorem}

\begin{proof}
\proofstep{One carry}
Fix all other copies at $\ket0$. For $1\le t\le n$ let $x=2^{t-1}-1$ and $x'=2^{t-1}$.
These consecutive labels differ in exactly the lowest $t$ bits.
Let $Z_0$ be Pauli $Z$ at $Y_0$. We claim
\begin{equation}\label{eq:carry}
 \begin{aligned}
 \beta_{n,L,t}
 &:=|\langle x|U_{n,L}^\dagger Z_0 U_{n,L}|x'\rangle|\\
 &=\left(\prod_{u=2}^{L}\cos(\pi/2^u)\right)
    \cos(\pi/2^L)^{\min\{n-L,t-1\}}
 \ \ge\ \frac{2}{\pi}\exp(-\pi^2 t/4^L).
 \end{aligned}
\end{equation}
To see this, subtract the two phases in~\eqref{eq:band} in
units of $2\pi$. At output $j$ the difference in the coefficient
of $y_j$, modulo one, is $2^{-\min\{j+1,L\}}$ if $j\le t+L-2$
and zero thereafter. Indeed the retained input substring ending
at $j$ increases by one modulo its range for $j<t-1$. From
$j=t-1$ until the changed digits leave the substring, the new
leading one of the carry cancels the preceding string of ones
up to one unit in the last retained place. At $j=0$ the sign from
$Z_0$ cancels the difference. Averaging over the remaining output
bits gives the product. The finite product is at least $2/\pi$
by the double-angle formula. For $0\le u\le\pi/4$,
$\ln\cos u\ge-u^2$ since $\tan u\le2u$ on this interval.

If any of these $t$ inputs is missing from the cone of $Y_0$,
the corresponding matrix element for the implemented adjoint
vanishes. Diamond error at most $\varepsilon$ bounds the
operator-norm error of the pulled-back observable by
$\varepsilon$, by testing its expectation on arbitrary input
states. Thus $\varepsilon\ge\beta_{n,L,t}$. For $L=t=n$
the last cosine in~\eqref{eq:carry} has exponent zero. Its factor is
one, proving the assertion for the full QFT.

\proofstep{Many independent carries}
If $k\ge n/2$ there is nothing further to prove. Otherwise take
$t=2k+1\le n$. The preceding test gives
$\varepsilon\ge(2/\pi)\exp(-\pi^2 t/4^L)$, so $t=\Omega(4^L)$.
Also $k\ge1$, by~\eqref{eq:carry} at $t=1$.
In each copy lay out consecutive blocks of $t$ inputs separated
by $L-1$ zero inputs, starting at position zero. There is room
for a total of
\[
 B=b\left\lfloor\frac{n+L-1}{t+L-1}\right\rfloor
   =\Omega\!\left(\frac{T}{t+L}\right)
\]
blocks. Choose output $Y_a$ for each block starting at $a$. The union
of their cones contains at most $Bk$ data inputs, so fewer than
$B/2$ blocks can be fully covered. Retain the other $K\ge B/2$
blocks and set all unused digits to zero.

Independently in each retained block choose a uniform sign $s_i$
and prepare $(\ket{x}+s_i e^{i\phi_i}\ket{x'})/\sqrt2$. Tracing
out a missing bit kills its off-diagonal terms, so the circuit's
joint output on the selected positions is independent of the
entire sign vector. For the ideal transform a block starting at
position $a$ affects only output positions in
$[a,a+t+L-1)$ within its copy. These intervals are disjoint.
Formula~\eqref{eq:band} therefore factors the output into a product
over blocks, with the unaffected outputs in $\ket{+}$.
At a register boundary, shortening the output interval removes
factors of modulus at most one from the off-diagonal matrix element.
This can change its phase as well as its modulus.

Measure $Z$ on each retained first output, with results
$z_i\in\{-1,1\}$. The diagonal entries of the pulled-back $Z$ vanish
because each basis input has uniform output probabilities. Let $c_i$ denote the actual off-diagonal matrix element
$\langle x|U_i^\dagger Z_{a_i}U_i|x'\rangle$ for the block starting
at $a_i$, where $U_i$ is the induced isometry into its output interval,
including any shortening at the register boundary. Set
$\phi_i=-\arg c_i$ and $\beta_i=|c_i|$. The ideal conditional
means are then $s_i\beta_i$, with
$\beta_i\ge\beta=(2/\pi)\exp(-\pi^2 t/4^L)$.
Let $P$ and $Q$ denote the ideal and actual joint laws of signs
and results. For some distribution $q$ on the results,
\[
 P(s,z)=2^{-K}\prod_i\frac{1+s_i z_i\beta_i}{2},
 \qquad Q(s,z)=2^{-K}q(z).
\]
Their total variation distance is at most $\varepsilon/2$.
Summing first over signs and using $\sum_z\sqrt{q(z)}\le 2^{K/2}$
gives
\[
 1-\varepsilon/2
 \le\sum_{s,z}\sqrt{P(s,z)Q(s,z)}
 \le\prod_i\frac{\sqrt{1+\beta_i}+\sqrt{1-\beta_i}}{2}
 \le e^{-K\beta^2/8}.
\]
The first inequality uses $\min(P,Q)\le\sqrt{PQ}$. Consequently
$K\beta^2=O(\varepsilon)$. Since $t+L=O(k)$, this yields
$T/(4^L\varepsilon)\le C(k/4^L)\exp(C'k/4^L)$ for absolute
constants $C,C'$. Taking the logarithm after adding one proves
\eqref{eq:cones}.
\end{proof}

For a circuit of depth $D$ with fan-in two, $k\le2^D$. On a line
with at most one data input per site and propagation by at most
one site per layer, $k\le2D+1$, regardless of output placement.
Thus on the line the right-hand side of~\eqref{eq:cones} is also
a depth lower bound up to constants as it grows. For instance,
at fixed error at most $1/4$ a single copy with fixed $L\ge2$
already requires $\Omega(\log n)$ depth. At
$L\ge\lceil(\log n)/2\rceil$ the bound becomes $\Omega(n)$.

More generally, allow $m$ fixed spacetime locations to broadcast
classical results without delay, with all other propagation still
local. Every path to a given output either travels locally or
passes through a first broadcast. The initial sites that can reach
that output lie in the union of its ordinary backward cone and
the ordinary cones of the $m$ broadcast sources. Thus for the
full QFT at error below $2/\pi$,
\[
 (m+1)(2D+1)\ge n.
\]
This tradeoff assumes the broadcast locations are fixed in advance.

\section{Planar approximation with postselection}\label{sec:gaussian}

Let $U=F_{2^n}$, with $n\ge2$, and take $0<\varepsilon\le
\varepsilon_0<1$. We use $W$ and $h$ from~\eqref{eq:postscale}.
Corollary~\ref{cor:post} gives the lower bound in
Theorem~\ref{thm:posttight} by taking $L=n$ and one copy.
We construct a circuit on a line with a single successful record.
Its Kraus operator is a positive scalar times a matrix $A$ satisfying
$\norm{A-U}_{\op}\le\varepsilon/2$. We first construct $A$ and
then account for the scalar in the success probability.

\subsection{A finite Gaussian sum}\label{grid}

An entrywise error bound can lose a factor exponential in $n$ on
passing to the operator norm. To control the error on arbitrary
superpositions, we separate the dependence on the row and column
indices. For a function $r(x,y)$ put
\[
 \norm{r}_\pi=\inf\left\{
 \sum_j\norm{f_j}_\infty\norm{g_j}_\infty
 \ \middle|\ r(x,y)=\sum_j f_j(x)g_j(y)\right\}.
\]
Expanding products shows that this norm is submultiplicative.
Since each summand gives the matrix $\diag(g_j)U\diag(f_j)$, we have
\begin{equation}\label{schur}
 \norm{U\circ r}_{\op}\le\norm{r}_\pi,\qquad
 (U\circ r)_{y,x}=U_{y,x}r(x,y).
\end{equation}
In finite dimension the same estimate applies to absolutely
convergent sums and integrals.

Divide the $n$ bits into $s$ blocks of widths $m_t\ge1$ and radices
$B_t=2^{m_t}$. Number the input blocks from the low end and the
output blocks from the high end. Thus for $0\le x_t,y_t<B_t$,
\[
 x=\sum_{t=1}^s x_t\prod_{j<t} B_j,\qquad
 y=\sum_{t=1}^s y_t\prod_{j>t} B_j,\qquad
 \mu_0=0,\quad \mu_t=\frac{x_t+\mu_{t-1}}{B_t}.
\]
The fractional part of $x/\prod_{j\le t}B_j$ is $\mu_t$. Hence
\[
 \frac{xy}{2^n}\equiv \sum_{t=1}^s \mu_t y_t
 =\sum_{t=1}^s\frac{(x_t+\mu_{t-1})y_t}{B_t}\pmod1 .
\]

Put $p=s-1$. To pass information between consecutive blocks, replace
each $\mu_t$ for $1\le t\le p$ by a variable on the complex grid
\[
 \mathcal G_q=\{(k+\ii l)/q\mid -4q\le k,l<4q,\ k,l\in\Z\},
\]
where $q$ is a power of two. With $z_0=0$, define
\begin{equation}\label{ansatz}
\begin{aligned}
 A_{y,x}=\frac{2^{-n/2}}{q^p}
 \sum_{z_1,\ldots,z_p\in\mathcal G_q}
 &\exp\!\left(-\pi q\sum_{t=1}^p
  \left|z_t-\frac{x_t+z_{t-1}}{B_t}\right|^2\right)\\
 {}\cdot{}&\exp\!\left(2\pi\ii\sum_{t=1}^s
              \frac{(x_t+z_{t-1})y_t}{B_t}\right).
\end{aligned}
\end{equation}
The last block uses $z_p$ and produces no new grid variable.
When $p=0$ this is the exact Fourier matrix. The imaginary
coordinates cancel a factor that a real Gaussian average would
introduce in the Fourier entries.

\subsection{Discretization and truncation}

\begin{lemma}[Gaussian approximation]\label{gauss}
For $q\ge64$, write $A=U\circ r$. Then
\[
 \norm{r-1}_\pi\le
 (1+3\ee^{-q}+2\ee^{-2q})^{2p}-1
 \le \exp(8p\ee^{-q})-1 .
\]
In particular, taking $q$ to be the least power of two at least
$\max\{64,\ln(32n/\varepsilon)\}$ gives
$\norm{A-U}_{\op}\le\varepsilon/2$.
\end{lemma}

\begin{proof}
Suppose $p\ge1$. Let $L$ be the $p$ by $p$ unit lower bidiagonal
matrix with $L_{t,t-1}=-1/B_t$ for $t\ge2$. Write $Q=L^\top L$,
$P=\diag(Q,Q)$ and $M=P^{-1}$. For $z=u+\ii v$ set
\[
 w=(u,v),\quad a=(\mu,0),\quad \mu=(\mu_1,\ldots,\mu_p),\qquad
 b_t=y_{t+1}/B_{t+1},\quad b_*=(b,\ii b).
\]
We use transposes without complex conjugation in the quadratic
forms below. The Gaussian in~\eqref{ansatz} is centered at $a$.
Dividing the second exponential by $\exp(2\pi\ii xy/2^n)$ gives
$\exp(2\pi\ii b^\top(u-\mu)-2\pi b^\top v)$. Thus $r$ is the sum
over $w\in q^{-1}\Z^{2p}\cap[-4,4)^{2p}$ of
\[
 q^{-p}\exp\!\left(-\pi q(w-a)^\top P(w-a)
                         +2\pi\ii b_*^\top(w-a)\right).
\]
We have $\det P=1$ and $b_*^\top M b_*=0$. The latter identity
expresses the cancellation between the two Gaussian integrals.
The induced $1,2,\infty$ norms of $L-I$ are at most $1/2$.
Bounding the inverse by its geometric series gives
\[
 \tfrac49 I\preceq M\preceq4I,\qquad
 \norm{M}_\infty\le4,\qquad \norm{Mb_*}_\infty\le4 .
\]

\proofstep{Poisson summation}
Mark $j$ coordinates. Let the real vectors $\alpha,\tau$ vanish
off the marked set, with $\alpha_i=\pm1$ and
$|\tau_i|\le1/2$ on it. Multiply the summand above by
$\exp(q\alpha^\top w+2\pi\ii q\tau^\top w)$ and sum over the
unrestricted grid $q^{-1}\Z^{2p}$. Denote the result by
$S(\alpha,\tau)$. With Fourier kernel $\exp(-2\pi\ii \xi^\top w)$,
Poisson summation gives, for $d=k-\tau+\ii\alpha/(2\pi)$,
\begin{equation}\label{four}
 S(\alpha,\tau)=\sum_{k\in\Z^{2p}}
   \exp(-2\pi\ii q\,d^\top a)
   \exp(-\pi q\,d^\top M d+2\pi d^\top M b_*).
\end{equation}
Indeed the lattice contributes $q^{2p}$ and the Gaussian integral
contributes $q^{-p}$, canceling the original prefactor $q^{-p}$.
After translating by $a$, the exponent from the integral is
$-\pi(b_*-qd)^\top M(b_*-qd)/q$. The term in $b_*^\top M b_*$
vanishes. The Gaussian integral with complex linear term follows
from the real formula by analytic continuation.

\proofstep{The frequency sum}
In~\eqref{four}, $a$ depends only on $x$ and $b_*$ only on $y$.
For $\xi=k-\tau$ the $\pi$-norm of a summand is therefore at most
\[
 \exp\!\left((1+1/\pi)qj+4j
       -\tfrac{4\pi}{9}q\norm{\xi}_2^2+8\pi\norm{\xi}_1\right).
\]
Here $q\alpha^\top a\le qj$, the quadratic term in $\alpha$ is
at most $qj/\pi$, and its mixed term with $b_*$ has absolute
value at most $4j$.

For an unmarked coordinate the resulting one-dimensional sum is
at most $1+3\ee^{-q}$. Indeed each nonzero integer $k$ contributes
at most $\ee^{-qk^2}$ since $4\pi/9-8\pi/64>1$.
For a marked coordinate, split the negative quadratic in half
and complete the square in one half. Uniformly for $|\tau_i|\le1/2$,
\[
 \sum_{k\in\Z}\exp\!\left(-\tfrac{4\pi}{9}q|k-\tau_i|^2
                                      +8\pi|k-\tau_i|\right)
 \le \ee^{72\pi/q}
       \left(1+2\sum_{k\ge1}\ee^{-\pi q k^2/18}\right)<\ee^5 .
\]
We used $|k-\tau_i|\ge |k|/2$ for $k\ne0$ and the bound of two
on the parenthesis. In particular the zero frequency in $S(0,0)$
is one, and $\norm{S(0,0)-1}_\pi\le(1+3\ee^{-q})^{2p}-1$.

\proofstep{Removing the tails}
For each coordinate expand the indicator of $[-4,4)$ as one minus
the two tail indicators. On writing $l=qw_i\in\Z$, let $E$ be
$\{l\ge4q\}$ for $\sigma=1$ or $\{l<-4q\}$ for $\sigma=-1$.
Fourier inversion on the integers gives
\[
 \mathbf 1_E(l)=\ee^{\sigma l}\int_{-1/2}^{1/2}
 H_\sigma(t)\ee^{2\pi\ii tl}\,dt,\qquad
 H_\sigma(t)=\sum_{k\in E}\ee^{-\sigma k-2\pi\ii tk}.
\]
Thus $\norm{H_\sigma}_1\le\ee^{-4q}/(1-\ee^{-1})$. Each term
with $j>0$ tails is an integral of $S(\alpha,\tau)$ with
$\alpha_i=\sigma_i$ on the marked set. The Gaussian bounds justify
interchanging the sums and integrals. For each marked coordinate
and each sign the resulting factor is at most
\[
 \frac{\exp(-4q+(1+1/\pi)q+4+5)}{1-\ee^{-1}}\le \ee^{-2q}.
\]
Summing over the $\binom{2p}{j}2^j$ choices and adding the
unrestricted error proves the first inequality of the lemma.
The second follows from $1+u\le\ee^u$ and $2\ee^{-q}\le1$.
For the stated choice of $q$, we have $8p\ee^{-q}\le\varepsilon/4$.
Apply~\eqref{schur} and $\exp(\varepsilon/4)-1\le\varepsilon/2$.
\end{proof}

\subsection{A successful branch on a line}\label{implementation}

\begin{proof}[Proof of Theorem~\ref{thm:posttight}]
It remains to prove the upper bound. Take $q$ as in
Lemma~\ref{gauss} and set $m=\log_2 q$. Then
$\min\{n,m\}=\Theta(h)$. If $m\ge n$, use the exact QFT on a
nearest-neighbor line in $O(n^2)$ gates and depth $O(n)$~\cite{maslov}.
Otherwise use $s=\lceil n/m\rceil$ blocks of $m$ bits each, with
a possibly shorter last block.

\proofstep{Register order}
Place the registers along the line in the order
\[
 x_1,y_1,z_1,\quad x_2,y_2,z_2,\quad\ldots,\quad
 x_p,y_p,z_p,\quad x_s,y_s .
\]
The $x$ registers carry the input. Prepare each bit of $y,z$ in
$\ket{+}$ and at the end project each bit of $x,z$ onto $\ket{+}$,
leaving $y$ as the output. Each real coordinate of $z_t$ uses
$m+3$ bits encoding an unsigned integer divided by $q$ and shifted
by $-4$. Include $O(m)$ clean work bits per block.
The factors indexed by $t$ in~\eqref{ansatz} are diagonal on
$(z_{t-1},x_t,y_t,z_t)$, omitting absent registers. Each interval
has $O(m)$ qubits including its workspace. Intervals of the same
parity are disjoint, so two rounds suffice.

\proofstep{Local contractions}
For a diagonal contraction $K$ on one or two bits, use the
instrument with Kraus operators $K$ and $(I-K^\dagger K)^{1/2}$,
requiring the first outcome. Pure phases need no conditioning.
The exponential of a quadratic polynomial in bits factors into
one- and two-bit terms and a scalar, since each bit squares to
itself. If all real parts of the coefficients are nonpositive,
each factor is a contraction. Alternating odd and even layers of
adjacent swaps reverses a line of $O(m)$ qubits in $O(m)$ layers
and brings each pair together once. Apply its factor at that
meeting and undo the swaps at the end. This takes $O(m^2)$
operations and depth $O(m)$.

\proofstep{Gaussian weights}
To avoid a large rescaling, first compute the magnitudes of the
two integer differences in each Gaussian. Write
$qz_t=k_t+\ii l_t$ with signed integers and $k_0=l_0=0$. Compute
\[
 a_t=|B_t k_t-k_{t-1}-q x_t|,\qquad
 c_t=|B_t l_t-l_{t-1}|\qquad(1\le t\le p).
\]
Both fit in $2m+5$ bits since $B_t\le q$ and $|k_t|,|l_t|\le4q$.
The Gaussian factor is
$\exp[-\pi(a_t^2+c_t^2)/(qB_t^2)]$. In the unsigned binary
expansions of $a_t,c_t$, all coefficients of its exponent are
nonpositive. Apply the contractions and uncompute the magnitudes.

Since $B_t,q$ are powers of two, the computation uses a constant
number of shifts and additions on $O(m)$ bits and a sign-controlled
complement and increment. Retain the original sign in a separate
bit until the magnitudes have been uncomputed. Interleave the constant number of
registers by adjacent swaps in $O(m)$ layers, placing bits of the
same significance next to one another. Store successive carries on
fresh neighboring bits, write the sum and reverse the carry
computation. To control the complement, copy the sign bit along a
line of zeros by CNOT gates and undo the copies after use. Each
local Boolean operation has a constant-size reversible circuit
on adjacent qubits. Thus the arithmetic and its reversal also
use $O(m^2)$ operations in $O(m)$ layers.

\proofstep{The complex phase}
For $t>1$, the real part of the exponent in the second factor
of~\eqref{ansatz} is $-2\pi(l_{t-1}/q)y_t/B_t$. Writing
$l_{t-1}/q=L_{t-1}/q-4$ with $L_{t-1}$ unsigned leaves just one
positive term, $8\pi y_t/B_t$. If $y_{t,j}$ denotes bit $j$ of
$y_t$ from the low end, implement
\[
 \exp[-8\pi(1-y_t/B_t)]
 =\ee^{-8\pi/B_t}\prod_{j=0}^{m_t-1}
     \exp[-8\pi 2^j(1-y_{t,j})/B_t].
\]
Each factor is a contraction, including the scalar times the
identity. This introduces one scale factor $\ee^{-8\pi}$ per
block after the first. The imaginary part of the exponent is
quadratic in the original bits and requires only unitary phases.

\proofstep{Normalization and error}
The $y$ preparations and $x$ projections contribute $2^{-n}$.
Preparing and projecting the grid registers contributes
$(8q)^{-2p}$. Comparing with~\eqref{ansatz}, the successful Kraus
operator is $\lambda A$, where
\[
 \lambda=2^{-n/2}(64q)^{-p}\ee^{-8\pi p}.
\]
The schedule is fixed. We accept precisely when all prescribed
local outcomes occur. This test needs no communication during the
circuit. The nearest-neighbor drawing is planar and the two rounds
use $O(sm^2)=O(nm)$ operations in depth $O(m)$.

Put $\delta=\varepsilon/2$. For any unit vector $\psi$ on the
input and a reference, write $\phi=(U\otimes I)\psi$ and
$v=(A\otimes I)\psi$. By Lemma~\ref{gauss},
$\norm{v-\phi}\le\delta$. Since $p\ln q=O(n)$, the probability of
success is at least $\lambda^2(1-\delta)^2=\exp(-O(n))$.
The distance from $\phi$ to the span of $v$ is at most $\delta$.
The trace norm of the difference of the pure states defined by
$\phi$ and $v/\norm v$ is twice this distance, hence at most
$\varepsilon$. Purifying the input and tracing out the purifying
system proves the same bound for mixed inputs. The unique
successful record gives the claimed worst-case and conditional
expected costs.
\end{proof}

The construction also gives the depth upper bound in
Theorem~\ref{thm:linetight}. The gate count excludes failed
trials. On failure the original input may no longer be available.

\subsection{Joint circuits and the role of normalization}

For $b\ge1$ copies of the $n$-qubit transform, take the
single-register operator error at most $\varepsilon/(4b)$ and
run the circuits on disjoint lines. Expanding the tensor power
gives an operator error before the scalar rescaling of at most
$(1+\varepsilon/(4b))^b-1\le\varepsilon/2$. The same argument with
a reference applies to entangled inputs across the registers.
With $T=bn$, the optimal number of two-qubit operations is therefore
\[
 \Theta\!\left(T\min\{n,\ln(2+\ln(2T/\varepsilon))\}\right).
\]
The lower bound follows from Corollary~\ref{cor:post} even if gates
couple different registers. Here $n\ge2$ is necessary. For $n=1$
each register requires only a Hadamard gate.

Finally, removing the scalar $\lambda$ gives a planar binary
tensor network of maximum degree four with $O(nh)$ internal
vertices and operator error at most $\varepsilon/2$. This size is
optimal even for relative Frobenius error $\varepsilon$.
Indeed, if a network represents $A$ with
$\norm{A-U}_{\mathrm F}\le\varepsilon\norm U_{\mathrm F}$, then
$\gamma(A,U)^2\ge1-\varepsilon^2$ by minimizing over scalar
multiples of $A$. Use Theorem~\ref{thm:overlap} with $r$ chosen
as in Corollary~\ref{cor:apxchannel} for accuracy $\varepsilon^2$.
For $\varepsilon^2\ge1/n$ we have $B_r(n)\to\infty$, so the
small-size hypothesis would force $\gamma(A,U)^2=o(1)$, whereas
$1-\varepsilon_0^2>0$. For $\varepsilon^2<1/n$ we have
$B_r(n)\ge\varepsilon$, and the same hypothesis would give
\[
 1-\gamma(A,U)^2\ge1-\exp(-2c_1 B_r(n))
 \ge (1-\ee^{-2c_1})\varepsilon>\varepsilon^2
\]
for sufficiently large $n$. In both cases $r=\Theta(h)$, giving
the lower bound $\Omega(nh)$. Thus a stronger lower bound for
trace-preserving planar approximation would require information
beyond the normalized overlap of a single arbitrary planar tensor
network.

\section{Approximate tensor layouts and depth on a line}\label{sec:aptree}

Write $U=F_{2^n}$ and use $W,h$ from~\eqref{eq:postscale}.
Section~\ref{sec:gaussian} gives local tensors that admit small
planar circuits. To minimize the bond dimension, we instead propagate
Taylor coefficients. For the lower bound we allow the input and output
legs to occur in any order, even on a branching tree. The key is to
find many short intervals of digit positions on which the tree
imposes separate rank constraints.

\subsection{A Taylor construction in operator norm}\label{tay}

We use the paired ordering studied in work on MPO compression and
interpolation~\cite{csw,cl}. Chen, Stoudenmire and White
report a worst-case error bound in this ordering
\cite{csw}. We give a direct operator-norm
construction by controlling the ratio of the approximate and exact
entries in the norm of~\eqref{schur}. The lower bound will allow
all trees of bounded degree.

Take one-bit blocks in Section~\ref{grid}. With the centered variable
$u=2\mu_{t-1}-1$, the update and phase at site $t$ are
\[
 c_t(u)=\frac{2x_t-1+u}{2},\qquad
 g_t(u)=\exp\!\left(\pi\ii y_t\bigl(x_t+(1+u)/2\bigr)\right).
\]
Set $H_{n+1}=1$ and $H_t(u)=g_t(u)H_{t+1}(c_t(u))$. Then
$U_{y,x}=2^{-n/2}H_1(-1)$. Let $T_D$ retain the Taylor coefficients
of degrees $0,\ldots,D-1$ at zero. Define
\[
 \widetilde H_{n+1}=1,\qquad
 \widetilde H_t(u)=g_t(u)(T_D\widetilde H_{t+1})(c_t(u)).
\]
At each interior site, the first $D$ coefficients of $\widetilde H_t$
depend linearly on those of $\widetilde H_{t+1}$ through a matrix
depending only on $(x_t,y_t)$. At the first site evaluate
$\widetilde H_1(-1)$ without a further truncation. Thus the matrix
with entries $2^{-n/2}\widetilde H_1(-1)$ has a paired MPO
representation of bond dimension at most $D$.

\proofstep{Controlling the ratio}
Write $H_t(u)=C_t\exp(\pi\ii \xi_t u)$, where $C_t$ is independent
of $u$, $\xi_{n+1}=0$ and $\xi_t=(y_t+\xi_{t+1})/2\in[0,1)$.
Then $f_t=\widetilde H_t/H_t$ satisfies $f_t=M_tf_{t+1}$ with
\[
 (M_tf)(u)=\ee^{-\pi\ii \xi_{t+1}c_t(u)}
   \left[T_D\bigl(\ee^{\pi\ii \xi_{t+1}v}f(v)\bigr)\right]_{v=c_t(u)} .
\]
For $f(v)=\sum_{j\ge0}f_j(x,y)v^j$ use the submultiplicative norm
$\norm{f}_4=\sum_{j\ge0}4^j\norm{f_j}_\pi$. We have
$\norm{c_t}_4\le B=5/2$ and $\norm{\xi_{t+1}}_\pi\le1$, since
$2x_t-1$ depends only on $x$ and $\xi_{t+1}$ only on $y$.
Put $P_tf=f\circ c_t$. For every series $g$ of finite norm,
\[
 \norm{[(I-T_D)g](c_t)}_4
 \le \sum_{j\ge D} B^j\norm{g_j}_\pi
 \le (B/4)^D\norm{g}_4 .
\]
Consequently, in the induced norm on this space,
\[
 \norm{M_t-P_t}\le \ee^{\pi(B+4)}(B/4)^D,\qquad
 \norm{M_t1-1}_4\le \tau_D
 :=\ee^{2\pi B}\frac{(\pi B)^D}{D!}.
\]
For the second estimate, apply the exponential tail bound directly
to the constant input. On series with zero constant term, $P_t$
contracts the norm by a factor at most $B/4$. The first estimate
therefore gives $\norm{M_tf}_4\le\norm{f}_4$ on these series for all
sufficiently large $D$. Since $M_t$ commutes with multiplication by
functions of $(x,y)$ alone, splitting off the constant coefficient
gives $\norm{M_t}\le1+\tau_D$. Iterating from $f_{n+1}=1$ yields
\[
 \norm{f_1-1}_4\le (1+\tau_D)^n-1 .
\]
Evaluation at $-1$ has norm at most one into the coefficient space.
By~\eqref{schur} and Stirling's estimate, the operator error is at
most $\varepsilon$ for $D=\lceil C W/\ln W\rceil$ with a sufficiently
large absolute $C$. Factoring each paired tensor as a matrix with one
physical bit on either side gives a train of individual bits with
bond dimension at most $2D$. Attaching each physical leg to a separate
leaf gives a subcubic tree.

\subsection{A singular-value bound inside one window}\label{windows}

Regard $U/2^{n/2}$ as a unit vector on $2n$ binary legs. Return to
the indexing of~\eqref{eq:band}, with $X_i,Y_i$ counted from the low
input and high output ends, respectively, for $0\le i<n$.
The interaction of $X_i$ with $Y_j$ has angle $2\pi/2^{j-i+1}$ for
$i\le j$. Fixing some digits contributes only one-bit phases and a
common scalar to the tensor on the remaining digits.

\begin{lemma}[A balanced split]\label{window}
Let $\Delta\ge3$ and $D\ge1$ be integers. Put
\[
 m=\lceil\log_2(D+1)\rceil,\qquad d=2^m,\qquad w=20\Delta m .
\]
Suppose a cut places at least $40m$ of the $2w$ legs of a window
of $w$ consecutive positions on each side. One can retain $m$ inputs
on one side and $m$ outputs on the other so that, after fixing all
other digits, the resulting $d$ by $d$ matrix normalized to
Frobenius norm one has least singular value at least
$\delta=\exp(-C_\Delta dm)$.
\end{lemma}

\begin{proof}
If at least $2m$ positions have their two legs separated, take $m$
with the same orientation. The matrix of phases divided by $\sqrt d$
is unitary. Indeed, for two distinct input strings choose the least
position at which they differ. Summing over the output bit at that
position cancels the inner product of the corresponding columns.
After Frobenius normalization every singular value is $1/\sqrt d$.

Otherwise each side contains at least $19m$ complete pairs.
Scan the positions in increasing order until one side has $m$
complete pairs. Retain their inputs, skip the next $2m+8$ positions
and retain $m$ outputs from later complete pairs on the other side.
There are enough such pairs since at most $m-1$ of them occurred
before the stopping point. Let $i_*$ be the last retained input
position and $j_*$ the first retained output position. Index the
input and output strings by $u$ and $v$, respectively. Up to
individual phases and possibly a transpose, the matrix of phases is
\[
 E_{uv}=\exp(\ii t a_u b_v),\qquad t=2\pi\,2^{1+i_*-j_*},
 \qquad
 a_u=\sum_i2^{i-i_*-1}x_i,\quad
 b_v=\sum_j2^{j_*-j-1}y_j ,
\]
where the sums use the retained digits. Both sets of nodes lie in
$[0,1]$ and have spacing at least $2^{-w}$. Also $t\ge2^{-w}$ and
$j_*-i_*\ge2m+9$, so $4d^2t\le\pi/32<1/8$.

\proofstep{An elementary matrix estimate}
Let $V_a=(a_u^j)_{u,0\le j<d}$ and define $V_b$ similarly.
Let $S$ be diagonal with $S_{jj}=(t^j/j!)^{1/2}$. For $k\ge d$,
let $r_{a,k}$ be the coefficient vector of the remainder of $z^k$
modulo $\prod_u(z-a_u)$. We have
\[
 |(r_{a,k})_j|\le (2d)^{k-j}\qquad(0\le j<d).
\]
Indeed a reduction that lowers the degree by $h$ has coefficient
of magnitude at most $\binom dh\le d^h$. The sequences of reductions
that reach degree $j$ form a subset of the compositions of $k-j$.
The same estimate holds for $r_{b,k}$.

Expanding the exponential gives
\[
 E=V_a S\bigl(\diag(\ii^j)_{0\le j<d}+R\bigr)S V_b^\top .
\]
The term of $R$ indexed by $k\ge d$ is $\ii^k$ times the outer
product of $(t^k/k!)^{1/2}S^{-1}r_{a,k}$ and the corresponding
vector for $b$. Entry $j$ of each vector has magnitude at most
$(2d\sqrt t)^{k-j}\sqrt{j!/k!}$. With $z=4d^2t$ this gives
\[
 \norm{R}_{\op}
 \le \sum_{k\ge d}\sum_{0\le j<d} z^{k-j}
 \le \sum_{\ell\ge1}\ell z^\ell
 =\frac{z}{(1-z)^2}\le\frac{8}{49}.
\]
The columns of $V_a^{-1}$ are the coefficients of the Lagrange
polynomials. Each numerator has coefficient sum in absolute value
at most $2^{d-1}$, and each denominator has magnitude at least
$2^{-w(d-1)}$. Thus
$\norm{V_a^{-1}}_{\op},\norm{V_b^{-1}}_{\op}\le d(2^{w+1})^{d-1}$.
Since $\sigma_{\min}(S)^2=t^{d-1}/(d-1)!$, we obtain
\[
 \sigma_{\min}(E/d)
 \ge \frac{(1-8/49)t^{d-1}}
          {d^3(d-1)!\,2^{2(w+1)(d-1)}}
 \ge \exp(-C_\Delta dm) .
\]
\end{proof}

\subsection{Accumulating losses over an arbitrary tree}\label{pack}

\begin{proof}[Proof of Theorem~\ref{thm:apptree}]
The Taylor construction gives the upper bound. For the lower bound,
let $A\ne0$ and put
\[
 \gamma=\frac{|\Tr(A^\dagger U)|}
                  {\norm{A}_{\mathrm F}\norm{U}_{\mathrm F}},
 \qquad
 \eta^2=1-\gamma^2
     =\min_{\lambda\in\C}
       \frac{\norm{\lambda A-U}_{\mathrm F}^2}{\norm{U}_{\mathrm F}^2}.
\]
Suppose $\eta\le\varepsilon_0$, so
$\gamma\ge g_0=\sqrt{1-\varepsilon_0^2}>0$. It suffices to assume
that the $2n$ legs label distinct leaves of a tree of maximum
degree $\Delta$ and every tree edge cuts a flattening of $A$ of
rank at most $D$. Use $m,d,w,\delta$ from Lemma~\ref{window}.
We will show that if $w\le n$, then $\eta>0$ and
\begin{equation}\label{key}
 \ln(n/\eta^2)\le C_{\Delta,\varepsilon_0}D\ln(D+1).
\end{equation}

\proofstep{Separating the windows}
Starting at position zero, take windows of $w$ positions with
$R=\lceil C'_\Delta dm\rceil$ unused positions between neighbors.
There are at least $c_\Delta n/(dm)$ windows. We will retain digits
in some of them and pin all other digits. As in
Section~\ref{sec:approx}, a phase between windows expands into
products of one-bit unitaries. In diagonal notation,
\[
 \ee^{\ii\theta xy}=\ee^{\ii\theta/4}
 \ee^{-\ii\theta Z_1/4}\ee^{-\ii\theta Z_2/4}
 \bigl(\cos(\theta/4)I+\ii\sin(\theta/4)Z_1Z_2\bigr).
\]
The absolute coefficients sum to at most $\ee^{|\theta|/4}$.
For any $K$ of the windows, with at most $m$ retained inputs per
window, the total angle between windows is at most
$2\pi Km\,2^{-R}$ by a geometric sum. Put $\rho=\cos(\pi/8)$.
Choose $C'_\Delta$ large enough that the sum of absolute coefficients
in the product expansion is at most both $\exp(K\delta^2/8)$ and
$\rho^{-K/2}$.

These bounds hold for every assignment $z$ to the pinned digits.
Pinning cannot increase the rank at a cut. Moreover, a normalized
overlap bound $\beta$ on all nonzero slices passes to the original
tensors, since
\[
 |\Tr(A^\dagger U)|
 \le\beta\sum_z\norm{A_z}_{\mathrm F}\norm{U_z}_{\mathrm F}
 \le\beta\norm{A}_{\mathrm F}\norm{U}_{\mathrm F}.
\]

\proofstep{Windows sharing an edge}
For each window take the minimal subtree spanning its leaves.
If an edge belongs to $k$ such subtrees it splits all $k$ windows.
In each, the path through the digits in the order
$Y_i,X_i,Y_{i+1},X_{i+1},\ldots$ has two consecutive digits on
opposite sides. Retain such a pair in each window and pin all
other digits. The pair has phase angle $\pi$ or $\pi/2$, so its
normalized two-bit matrix has largest singular value at most $\rho$.
Each product of one-bit unitaries preserves these singular values.
Thus each unit vector in the expansion of the normalized target
slice has largest Schmidt coefficient at most $\rho^k$ across the
edge. Its overlap with a unit vector of Schmidt rank at most $D$
is at most $\sqrt D\,\rho^k$. Restoring the coefficients and
summing over slices gives
\[
 g_0\le\gamma\le\sqrt D\,\rho^{k/2}.
\]
Hence $k=O_{g_0}(\ln(D+1))$.

\proofstep{Choosing disjoint subtrees}
By counting incident edges, each vertex belongs to
$O_{\Delta,g_0}(m)$ of the subtrees. Root the tree and order the
subtrees by nondecreasing depth of their vertices nearest the root.
If an earlier subtree meets the current one, it contains the
current subtree's nearest vertex, by uniqueness of tree paths.
Greedy coloring therefore uses $O_{\Delta,g_0}(m)$ colors. A
largest color class supplies
\[
 K\ge c_{\Delta,g_0}n/(dm^2)
\]
vertex-disjoint subtrees.

In each chosen subtree take a centroid with unit weight on the
$2w$ leaves of its window. Designate the edge to the heaviest
branch of the centroid. That branch contains at most $w$ and at
least $2w/\Delta=40m$ of the leaves. Apply Lemma~\ref{window} at
each designated edge and pin all unselected digits. No other
chosen window straddles that edge.

\proofstep{Successive contractions}
In each term of the expansion, the normalized target contributes
a tensor product of unit vectors on the chosen windows, with their
local Schmidt coefficients unchanged. We contract these vectors
against the approximating slice one at a time. The order matters
because a side of a designated cut can contain other windows.

Delete the remaining designated edges from the tree and contract
each resulting component to a vertex. A leaf of this quotient tree
gives a designated edge with no other designated edge on one side.
On that side the only remaining legs belong to the corresponding
window. Indeed every other remaining window lies wholly on one
side of this cut and has leaves on both sides of its own designated
edge.

Let $V$ be the current slice and $v$ the unit target vector for
this window. On the side just identified, the Schmidt support of
$V$ has an orthogonal projector $P$ of rank at most $D$. In $Pv$ we extend $P$
by the identity on the other side of the window, and in $PV$ by
the identity on all remaining legs outside its support.
The vector $v$ has $d>D$
Schmidt coefficients, each at least $\delta$, so
$\norm{Pv}\le\sqrt{1-\delta^2}$. Since $PV=V$,
\[
 \norm{(\langle v|\otimes I)V}
 \le \norm{Pv}\,\norm{V}
 \le \sqrt{1-\delta^2}\,\norm{V}.
\]
Contracting this window does not increase the ranks at the other
designated edges, since it acts wholly on one side of each such
cut. Repeat with the remaining windows. Restoring the phases
between windows and summing the slices gives
\[
 \gamma\le\exp(K\delta^2/8)(1-\delta^2)^{K/2}
 \le\exp(-3K\delta^2/8).
\]
In particular $\eta>0$ and
\[
 K\delta^2\le\tfrac43[-\ln(1-\eta^2)]
 \le C_{\varepsilon_0}\eta^2 .
\]
The bound on $K$, together with $d\le2D$ and
$\delta=\exp(-C_\Delta dm)$, gives~\eqref{key}.

If $w>n$, then $\ln(D+1)=\Omega_\Delta(n)$ already. When
$\ln W=o(n)$ and $\eta\le\varepsilon$, either case gives
$D=\Omega_\Delta(W/\ln W)$. Absolute operator error at most
$\varepsilon$ implies relative Frobenius error at most
$\varepsilon$ since $\norm{U}_{\mathrm F}=2^{n/2}$. A train of
individual bits gives a subcubic tree with extra leaf bonds of
dimension two. For a paired MPO one can attach a two-leaf tensor
at each site by a bond of dimension four. The lower bound therefore
holds for both types of train as well.
\end{proof}

\subsection{The leading term in the usual paired ordering}\label{leading}

Let $D_{\rm pair}$ be the least possible maximum dimension of a
bond between sites of an MPO with site $i$ carrying $(X_i,Y_i)$,
ordered by increasing $i$. Here we require relative Frobenius error
at most $\varepsilon$.

\begin{proposition}\label{prop:leading}
For $M=\ln(n/\varepsilon^2)$ with $\ln M=o(n)$,
\[
 D_{\rm pair}=(1+o(1))\frac{M}{2\ln M}.
\]
\end{proposition}
\begin{proof}
Across the cut after $k$ pairs, the phase between the two sides is
$\exp(2\pi\ii ab)$, where
\[
 a=\sum_{i<k}2^{i-k}x_i,\qquad
 b=\sum_{j\ge k}2^{k-j-1}y_j .
\]
Both numbers lie in $[0,1)$. All other phases multiply entire
rows or columns of the flattening. Centering $a,b$ at $1/2$
again changes only such phases. The first $D$ Taylor terms of the
centered exponential give $D$ separated functions. The integral
remainder along a real interval has modulus at most
$(\pi/2)^D/D!$. The tensor-train singular value decomposition
bound~\cite{tt} therefore gives squared relative error at most
\[
 (n-1)\left(\frac{(\pi/2)^D}{D!}\right)^2 .
\]
Indeed each successive decomposition acts on a contraction of
the original unfolding, and the discarded terms are orthogonal.
For large $M$ take
$D=\lceil M/[2(\ln M-2\ln\ln M)]\rceil$.
Then $2D\ln D-M$ dominates any fixed multiple of $D$, so Stirling's
formula gives the upper bound.

For the reverse inequality, consider a paired MPO of bond dimension
$D$ and put $m=\lceil\log_2(D+1)\rceil$, $d=2^m$. If $2m>n$,
the result follows from $\ln M=o(n)$. Otherwise take windows of
$2m$ consecutive sites. Retain the $m$ inputs of the first half
and the $m$ outputs of the second half. Across the middle bond the
normalized phase matrix is, up to one-bit phases,
\[
 B_{uv}=d^{-1}\exp(2\pi\ii uv/d^2),\qquad 0\le u,v<d .
\]
The first $D+1$ rows and columns give a scaled Vandermonde matrix
on the nodes $z_u=\exp(2\pi\ii u/d^2)$. For distinct $u,v\le D$,
$|z_u-z_v|\ge4|u-v|/d^2$. The sum of absolute coefficients of the
Lagrange polynomial at $u$ is at most
\[
 \frac{2^D(d^2/4)^D}{u!(D-u)!}\le\frac{d^{2D}}{D!}.
\]
Thus the smallest singular value of this square submatrix is at
least $\delta_D=D!/[d(D+1)d^{2D}]$. Restricting a rank-$D$
approximation of $B$ to the same submatrix leaves its rank at most
$D$, so its squared Frobenius error is at least $\delta_D^2$.

Leave gaps of $\lceil C D\ln(D+1)\rceil$ sites between windows.
This gives at least $cn/(D\ln(D+1))$ windows. Their middle cuts
are ordered, so the successive contractions of Section~\ref{pack}
apply from left to right with squared projection loss at least
$\delta_D^2$ at each step. Since $-\ln\delta_D=D\ln D+O(D)$,
a sufficiently large absolute $C$ absorbs the coefficient cost
of the phases between windows as before. The argument
for~\eqref{key} now yields
\[
 M=\ln(n/\varepsilon^2)\le 2D\ln D+O_{\varepsilon_0}(D).
\]
Inverting this inequality proves the lower bound.
\end{proof}

The leading constant concerns the paired order and relative
Frobenius error. The upper bound on the spectral tail at a paired
prefix also limits arguments based on a uniform lower bound for
that tail. The loss can be doubly exponential in $\log_2 D$.
A stronger lower bound for trace-preserving planar circuits may
require additional circuit constraints.

\subsection{From tensor cuts to depth and treewidth}\label{depth}

\begin{proof}[Proof of Theorem~\ref{thm:linetight}]
The two cases in Section~\ref{pack} give, at all accuracies,
\[
 \ln(D+1)=\Omega_\Delta\!\left(
 \min\{n,\ln(2+\ln(n/\eta^2))\}\right)
\]
whenever the normalized overlap is bounded below by a fixed
positive constant. The implicit constant may depend on that lower
bound. For $\eta=0$ the minimum is interpreted as $n$.

\proofstep{Two layouts of a branch}
Fix a refined record and let $G$ be its binary tensor network.
If $\tw(G)=k$, a subcubic leaf layout exists with ranks at most
$2^{4(k+1)}$. As in Appendix~\ref{sec:trees}, attach terminal
leaves to bags containing the terminals in a tree decomposition,
split high-degree bags into identical copies and suppress redundant
parts. At a decomposition edge the intersection of the two bags
separates the graph. Assign the vertices of the intersection to
either side respecting the prescribed terminals. Every crossing
wire meets the intersection, so there are at most $4(k+1)$ such
wires by the degree bound.

For a nearest-neighbor branch of depth $\ell$, order the terminals
by physical site, keeping both terminals at one site consecutive
when both are present. At most $\ell$ two-qubit operations cross
any spatial cut. Each has operator Schmidt rank at most four, so
the rank across the cut is at most $4^\ell$. Separating two
terminals at a single site costs at most another factor two.
Thus $D\le2\cdot4^\ell$ independently of the number of idle sites.

\proofstep{Selecting successful records}
Write $N=2^n$. For each nonzero successful refined Kraus operator
$A_j$, let $p_j=\norm{A_j}_{\mathrm F}^2/N$,
$\gamma_j=\gamma(A_j,U)$ and $\eta_j^2=1-\gamma_j^2$. Put
$p_s=\sum_jp_j$. The second-moment argument in
Corollary~\ref{cor:post} gives
\[
 \sum_j(p_j/p_s)\eta_j^2\le (1+1/N)\varepsilon/2 .
\]
Indeed, the trace error bounds the probability of missing the
ideal projector by $\varepsilon/2$. Multiply the conditional
fidelity by the success probability before averaging and use
\[
 \int |\langle\psi|B|\psi\rangle|^2\,d\psi
 =\frac{\Tr(B^\dagger B)+|\Tr B|^2}{N(N+1)} .
\]
By Markov's inequality the conditional probability of
$\eta_j^2\le\varepsilon$ is at least $(1-1/N)/2$. For these
records $\eta_j\le\sqrt{\varepsilon_0}<1$. The two layouts and
\eqref{eq:postscale} now give $\tw(G_j)=\Omega(h)$ and, on a
line, $\ell_j=\Omega(h)$. Since this event has probability
bounded away from zero, both estimates hold in conditional
expectation on the maximally mixed input and in the worst case
over successful records.

The construction of Section~\ref{implementation} has depth $O(h)$
on a line. A depth-$\ell$ line circuit also has treewidth
$O(\ell+1)$, using bags covering consecutive spatial columns of
the time-unfolded diagram. Thus the construction attains both
bounds at once.
\end{proof}

Here the decision to accept a record can be global. The causal
depth in Section~\ref{sec:cones} counts classical propagation as
well. The product-ancilla assumption is essential for the depth
bound. Given the normalized Choi state of $U$ for free, one could
postselect Bell projections between the inputs and the adjacent
reference halves of that state in constant depth.

\section{Discussion}\label{sec:discussion}

Why do the rank bounds suffice for planar circuits but leave the
general case open? Planarity guarantees a small separator, so a
large cut rank forces a large graph. With unrestricted connectivity,
even a linear-size circuit can have maximal rank across every cut
after fixing any subset of its input and output bits
(Theorem~\ref{thm:barrier}). The shift argument uses the fact that
one graph must support many different wire permutations.

Can one remove Weak \#ETH from Theorem~\ref{thm:cond}?
The Fourier identities hold over $\C$ unconditionally. The use of
Weak \#ETH enters only through Proposition~\ref{prop:count} to
exclude ports. A proof specific to the Fourier kernel might exploit
relations among its phases beyond the resulting wire permutations.

At fixed error the planar size bounds for trace-preserving circuits
with product ancillas are still $\Omega(n\log\log n)$ and $O(n\log n)$. Theorem~\ref{thm:posttight}
closes this gap when success may be arbitrarily rare. In particular,
a lower bound based only on the normalized overlap of each individual
planar branch cannot give a larger order of growth. The same branch
that attains the size bound can have exponentially small probability.
Can a planar circuit attain $O(n\log\log n)$ operations with success
probability at least inverse polynomial on every input? For a
trace-preserving implementation a further question is how the
normalization constraint on the entire collection of Kraus operators
affects the size.

Theorem~\ref{thm:resource} determines the leading resource
requirement for linear size. How large a deficit below $2n$
can a planar circuit tolerate while keeping both linear size and
fixed error? Equation~\eqref{eq:resourcecurve} gives a necessary
condition. The construction at $2n$ uses the whole Choi state.

\appendix

\section{An exact reduction to three binary Fourier transforms}\label{sec:mod-upper}

Mosca and Zalka~\cite[Sections~2 and~4]{mz} recover a Fourier label by
averaging the success probability of phase estimation over a random
shift. They copy the recovered label and reverse the computation to
clear the workspace. We average the \emph{amplitude} of a particular
output with clean workspace. This gives a scalar multiple of the
desired transform before amplification and saves the separate
uncomputation of the amplified decoder. In the call count of
\cite[Section~2.2]{mz}, the copy and reversal use six applications
of the estimation procedure or its inverse in total. Our construction uses three binary Fourier calls in total.

\begin{theorem}\label{thm:mod-upper}
Let $N\ge2$, $d=\lceil\log N\rceil$ and $Q=2^d$. Let $M(d)$ be the
size of a bounded fan-in Boolean multiplier for two $d$-bit integers.
An exact circuit for $F_N$ on the valid subspace uses at most three
calls to $F_Q$ or $F_Q^\dagger$ in total and $O(M(d)+d)$ additional
one- and two-qubit gates. For every input supported on the valid
subspace, all ancillas return to zero. The action on the invalid
subspace is unspecified.
The reduction is polynomial-time uniform in the binary description of
$N$ when the two subroutines are uniform and exact one-qubit rotations
with polynomial-time computable angles have unit cost.
\end{theorem}

\begin{proof}
It suffices to implement $F_N^\dagger$. We may assume $N<Q$.
Write $\omega=e^{2\pi i/N}$ and
$\ket{\psi_x}=N^{-1/2}\sum_{a=0}^{N-1}\omega^{xa}\ket a$.
The goal is to map $\ket{\psi_x}$ to $\ket x$ for every $0\le x<N$.

\paragraph{A circuit with one binary transform.}
Start with $\ket{\psi_x}$ in register $A$. Prepare $R$ uniformly on
$0\le r<N$ and a clock $C$ uniformly on $0\le c<Q$. For $b=c-Q/2$,
subtract $b$ modulo $N$ from $A$ and apply the phase $\omega^{rb}$.
The subtraction contributes $\omega^{xb}$ and preserves the Fourier
state. Apply $F_Q^\dagger$ to $C$, followed by the phase $(-1)^y$ on
clock value $y$. Conditional on $r$, the amplitude at $y$ is
\begin{equation}\label{eq:mod-sum}
 a_Q(Qj/N-y),\qquad
 a_Q(z)=\frac1Q\sum_{c=0}^{Q-1}
       e^{2\pi i(c-Q/2)z/Q},\qquad j=(x+r)\bmod N .
\end{equation}

Compute $t=\lfloor Ny/Q+1/2\rfloor$ and write a rejection bit,
equal to zero exactly when
\begin{equation}\label{eq:mod-test}
 t<N \qquad\text{and}\qquad 2|Ny-Qt|\le N .
\end{equation}
Replace $r$ in $R$ by $u=(t-r)\bmod N$. This is a permutation
for each $t$, even on a rejected branch. Uncompute $t$ using $y$,
retaining the rejection bit. Multiply the component $\ket a$ of $A$
by $\omega^{-ua}$ and invert the preparation of $\ket{\psi_0}$ on $A$.
Lastly apply $H^{\otimes d}$ to $C$. Denote this circuit by $V$.

\paragraph{The clean output amplitude.}
Consider the component with $A$, $C$ and all auxiliary bits zero.
Fourier orthogonality gives amplitude $[u=x]$ for the zero outcome on
$A$, so $t=j$ on this component. By~\eqref{eq:mod-test}, $y$ must be
the nearest integer to $Qj/N$. This integer lies in $[0,Q-1]$ and is
unique since $m=N/\gcd(N,Q)$ is odd. Conversely, for this $y$ we have
$|Ny/Q-j|\le N/(2Q)<1/2$, so the decoder accepts and gives $t=j$.
Thus each shift contributes exactly one term to the clean output.
As $r$ varies, $Qj/N-y$ runs uniformly over $k/m$ for the integers
$-(m-1)/2\le k\le(m-1)/2$. The final Hadamards contribute
$1/\sqrt Q$. The clean output is therefore $\alpha\ket x$, where
\begin{equation}\label{eq:mod-alpha}
 \alpha=\frac{1}{\sqrt{NQ}}\sum_{j=0}^{N-1}
 a_Q\left(\frac{Qj}{N}-\left\lfloor\frac{Qj}{N}+\frac12\right\rfloor\right)
 =\sqrt{\frac NQ}\,\mathbb E_{c,k}
 \cos\left(2\pi\frac{c-Q/2}{Q}\frac{k}{m}\right).
\end{equation}
Here $c,k$ are independent and uniform on the indicated ranges.
For example, $N=6$, $Q=8$ gives accepted clock values
$0,1,3,4,5,7$ in increasing order of $j$. The corresponding
residuals are $0,1/3,-1/3,0,1/3,-1/3$.
In general the imaginary parts cancel by symmetry in $k$. The second moments of
$(c-Q/2)/Q$ and $k/m$ are $1/12+1/(6Q^2)\le1/8$ and
$(1-1/m^2)/12\le1/12$, respectively. Hence $\cos z\ge1-z^2/2$ gives
\[
 \alpha\ge\sqrt{N/Q}\,(1-\pi^2/48)>1/2 .
\]

\paragraph{One amplification step.}
Append to $V$ an independent rotation whose zero-to-zero
amplitude is $1/(2\alpha)$, obtaining $W$. Let $P$ project onto the
valid input in $A$ with every other qubit zero and $S$ onto the valid
output in $R$ with every other qubit zero. Under these two register
identifications, $SWP=F_N^\dagger/2$ on the input subspace.
For any input vector $v$ in that subspace put $g=2SWv$. Then
$PW^\dagger g=v/2$ and
\[
 W(2P-I)W^\dagger(I-2S)Wv
   = W(2P-I)W^\dagger(Wv-g)=g .
\]
This is the desired clean transformation, using two calls to $V$ and
one to $V^\dagger$. The projections describe reflections in a unitary
circuit. There are no measurements. A register swap and reversal of the
circuit give $F_N$.

\paragraph{Gate count and uniformity.}
Uniform preparation on $[0,N)$ costs $O(d)$ gates. Start with a uniform
$d$-bit word and a flag whose $\ket1$ amplitude is $\sqrt{Q/(4N)}$. The subspace
where the word is below $N$ and the flag is one has probability $1/4$.
One reflection step as above prepares its normalized projection,
after which a bit flip clears the flag. Each comparison, zero test,
modular addition or subtraction takes $O(d)$ gates by reversible
binary arithmetic. A modular permutation on $[0,N)$ can fix all
invalid labels. The product $Ny$ gives $t$ and the test
in~\eqref{eq:mod-test} by a binary shift and comparisons.
For a phase $\omega^{uv}$, compute the full product, apply one phase
per product bit, and uncompute. The offset $-Q/2$ in $b$ adds only
one phase per bit of $r$. Reversible multiplication costs
$O(M(d)+d)$ gates by retaining the Boolean gate outputs and reversing
their computation after use.

To evaluate~\eqref{eq:mod-alpha} to $p$ bits, truncate the cosine series
at degree $O(p+1)$. Its argument has absolute value at most $\pi/2$,
so the factorial remainder gives the required precision with a constant
number of guard bits. Each moment factors into two sums of powers of
consecutive integers after scaling. For $S_i(L)=\sum_{a=0}^{L-1}a^i$,
the recurrence
$L^{i+1}=\sum_{j=0}^{i}\binom{i+1}{j}S_j(L)$
computes these sums, using the binomial theorem for offsets.
Their bit lengths are polynomial in $d+p$. Computing the rational
moments exactly and evaluating the polynomial in $\pi$ to sufficient
precision takes polynomial time, as in~\cite[Section~4.1]{mz}.
The lower bound on $\alpha$ keeps $1/(2\alpha)$ uniformly below one,
so the rotation angle is also computable to $p$ bits in polynomial
time.
\end{proof}

Using the multiplier and the exact binary Fourier circuit of
\cite[Proposition~3 and Corollary~5]{zhou}, Theorem~\ref{thm:mod-upper}
gives $O_\delta(d(1+\log d)^{1/2+\delta})$ elementary gates for
every fixed $\delta>0$ and every $N$ under the stated rotation convention.

\section{Proof of the digit-minor theorem}\label{sec:minor}

We use ordinary digit positions on both sides throughout this appendix.
For fixed sets $I,J$ write $A$ for the matrix in
Theorem~\ref{thm:minor}. Its $(x,y)$ entry is
\[
  \zeta^{\sum_{i\in I,\,j\in J}p^{i+j}a_{ij}x_i y_j}.
\]
The coefficient $a_{ij}$ is prime to $p$ on the band
$n-L\le i+j<n$ and zero elsewhere.
The proof uses the band condition to select a matching.
Once the matching is fixed, the determinant calculation uses only the
units on its edges.

\subsection{From a matching to a square minor}
Fix the digits of a vertex cover of the interaction graph on $I,J$.
Every phase then depends on at most one unfixed digit. Including the
indicators for the fixed digits gives a rank-one summand for each
assignment to the cover. By K\H{o}nig's theorem the minimum cover size
is the matching number, say $k$, so $\rank A\le p^k$.
Conversely, keep only the endpoints of a maximum matching and fix
all other digits to zero. This gives a square submatrix of order $p^k$
with a perfect matching. For $k=0$ the submatrix is $[1]$.

Suppose $|I|=|J|=m$. If a matching pairs $i<i'$ with $j<j'$,
respectively, then $i+j'$ and $i'+j$ both lie between $i+j$ and
$i'+j'$. Exchanging the partners preserves membership in the band.
Sorting the partners in decreasing order shows that a perfect
matching exists exactly under~\eqref{eq:match}. If it fails, the
cover bound proves singularity. It remains to prove~\eqref{eq:det}
for the opposite-order matching.

\subsection{A valuation estimate for diagonal perturbations}
Embed $\Q(\zeta)$ into an algebraic closure of $\Q_p$ and normalize
the valuation by $v(1-\zeta)=1$. We set $v(0)=+\infty$ and write
$v_{\min}$ for the least valuation of a matrix entry. Matrices with
$v_{\min}\ge0$ are called integral. Reduction is modulo the maximal
ideal of the valuation ring. Every root of $p$-power order reduces to
$1$. For an integer $b$ with $p^n\nmid b$ we have
\begin{equation}\label{eq:val}
 v(1-\zeta^b)=p^{v_p(b)},\qquad v_p(p)=1 .
\end{equation}
Indeed, for a primitive $p^d$-th root $\xi$, the product of
$1-\xi^c$ over units $c$ modulo $p^d$ is $p$. All these factors
have the same valuation since $(1-\xi^c)/(1-\xi)$ reduces to
$c\bmod p$. Comparing the products for $\xi=\zeta$ and
$\xi=\zeta^b$ gives~\eqref{eq:val}.

For $h=(h_i)_{i\in I}\in\Z^I$ put
\[
 D_I(h)=\operatorname{diag}_{x}
      \left(\zeta^{\sum_{i\in I}p^i h_i x_i}\right),
 \qquad C_A(h)=A^{-1}D_I(h)A
\]
when $A$ is invertible. The independent coordinates of $h$ allow
zero interactions and different units in the same column.

\begin{lemma}\label{lem:aux}
Suppose~\eqref{eq:match} holds with $m\ge1$. Set
$u=p^{i_1}$ and $T=p^{j_m}$. Then $A$ is invertible and
satisfies~\eqref{eq:det}. Moreover, for any power $H$ of $p$ with
$H>T$, if $H\mid h_i$ for every $i\in I$, then
\begin{equation}\label{eq:inv}
 v_{\min}(C_A(h)-\mathbf 1)\ge u(H-T).
\end{equation}
\end{lemma}

\begin{proof}
We prove the valuation formula and the perturbation estimate together
by induction. For empty digit sets the matrix is $[1]$, its determinant
has valuation zero and every conjugated diagonal is $[1]$.

\paragraph{Removing a matched pair.}
Remove $i_1$ and $j_m$ to obtain $I',J'$ and let $V$ be the smaller
matrix on these sets. It inherits the opposite-order matching.
Write $r=x_{i_1}$ and $c=y_{j_m}$, and use $y,z$ for tuples of
digits on $J'$. Define
\[
 t=\zeta^{uT a_{i_1j_m}},\qquad
 e_y=\zeta^{u\sum_{j\in J'}p^j a_{i_1j}y_j},\qquad
 h^{(c)}=(cT a_{ij_m})_{i\in I'} .
\]
Ordering rows and columns first by $r$ and $c$, respectively, gives
\begin{equation}\label{eq:M}
 M=(\mathbf 1_p\otimes V^{-1})A,\qquad
 M_{(r,z),(c,y)}=C_V(h^{(c)})_{zy}(t^c e_y)^r .
\end{equation}
Indeed, the $(r,c)$ block of $A$ equals $D_{I'}(h^{(c)})V$
times the diagonal with entries $(t^c e_y)^r$.
If $V$ has at least one free row digit, its least row weight is at
least $pu$ and its largest column weight is at most $T/p$.
Each entry of $h^{(c)}$ is divisible by $T$, so the induction
hypothesis with common divisor $T$ gives
\begin{equation}\label{eq:csmall}
 v_{\min}(C_V(h^{(c)})-\mathbf 1)
       \ge pu(T-T/p)=(p-1)uT.
\end{equation}
The same bound holds for the empty pair of sets.

\paragraph{A Vandermonde matrix in the residue field.}
Since $i_1+j_m<n$ and $p\nmid a_{i_1j_m}$, we have $v(t-1)=uT$.
For each $z$ let $P_z$ denote the triangular matrix taking the
monomial column $(X^r)_{r=0}^{p-1}$ to
$(((X-e_z)/(t-1))^r)_{r=0}^{p-1}$. Apply these changes of basis
to the corresponding row groups of $M$, writing $P$ for the
combined operation. Then
\[
 B=PM,\qquad
 B_{(r,z),(c,y)}
  =C_V(h^{(c)})_{zy}
     \left(\frac{t^c e_y-e_z}{t-1}\right)^r .
\]
For $y\ne z$ the first factor has valuation at least $(p-1)uT$.
The denominator costs $ruT\le(p-1)uT$, and the numerator
has positive valuation when raised to a positive power. Thus every
off-block entry reduces to zero, including those with $r=0$.
For $y=z$ the first factor reduces to $1$ and the quotient reduces
to $c$ since it equals $e_z(t^c-1)/(t-1)$.
After reordering, the reduction of $B$ consists of $p^{m-1}$
Vandermonde blocks $(c^r)_{0\le r,c<p}$, with $0^0=1$.
Each block is invertible over $\F_p$, so $B$ and $B^{-1}$ are
integral and $v(\det B)=0$.

It follows that $A$ is invertible. The diagonal entries of $P_z$
are $(t-1)^{-r}$. Taking determinant valuations gives
\[
 v(\det A)=p\,v(\det V)+p^{m-1}\binom p2 uT,
\]
which proves~\eqref{eq:det} by induction.

\paragraph{Propagation of the perturbation bound.}
Write $s=\zeta^{u h_{i_1}}$ and $h'=(h_i)_{i\in I'}$.
Equation~\eqref{eq:M} gives
\[
 C_A(h)=B^{-1}P\operatorname{diag}_{r}
          \big(s^r C_V(h')\big)P^{-1}B .
\]
Replacing $C_V(h')$ by the identity changes the block diagonal by
a matrix of entry valuations at least $pu(H-T/p)$, by induction.
The inverse $P^{-1}$ is integral, as its substitution is
$X=(t-1)Z+e_z$. The entries of $P$ have valuations at least
$-(p-1)uT$. Hence the replacement changes the full expression by
entries of valuation at least
$pu(H-T/p)-(p-1)uT=pu(H-T)$.

After this replacement, on the group indexed by $z$ the matrix
$P_z\operatorname{diag}_r(s^r)P_z^{-1}$ acts on the monomial column
in $Z=(X-e_z)/(t-1)$ by the substitution
\[
 Z\longmapsto sZ+e_z\frac{s-1}{t-1}.
\]
Since $v(s-1)\ge uH$, the substitution differs from the identity
by coefficients of valuation at least $u(H-T)$. The same holds for
its action on every monomial, by the binomial theorem. Conjugation
by $B$ preserves this lower bound. Combining both estimates
proves~\eqref{eq:inv}.
\end{proof}

Applying Lemma~\ref{lem:aux} to the matched square submatrix
completes the proof of Theorem~\ref{thm:minor}.

\section{Optimal exact tensor layouts}\label{sec:trees}
A tensor train has one physical leg at each site. A tree representation has one physical leg per leaf, and internal vertices have no physical legs and degree at most $d$. We count leaf bonds in the maximum bond dimension. All local tensors may be arbitrary complex arrays. Write $D_{\rm train}$ and $D_d$ for the minimum possible maximum bond dimensions over the corresponding layouts of the tensor $K$ in~\eqref{eq:tri}. We first consider $L=n$.

\begin{theorem}[Optimal bond dimensions]\label{thm:width}
For $L=n$, every prime $p$, $n\ge1$ and integer $d\ge3$,
\begin{equation}\label{eq:width}
 D_{\rm train}=p^{\lceil n/2\rceil},\qquad
 D_d=p^{\lceil 2n/(d+2)\rceil}.
\end{equation}
\end{theorem}
\begin{proof}
For any fixed tree, the least feasible dimension on each edge equals the rank of its flattening, and these dimensions can be attained simultaneously. Indeed, cutting a bond gives the lower bound by summation over that bond. For attainment, root the tree and take the column space of each flattening with the descendant legs as rows. At a parent this space lies in the tensor product of the children's spaces, since projecting onto each child's space leaves the tensor unchanged. Expressing bases in these product bases gives the local tensors. The analogous construction for nested prefixes gives the train statement.

\proofstep{Trains}
Any ordering has a prefix containing exactly $n$ legs. For this prefix $f_S(0)=f_S(n)=0$. With increments of magnitude at most one, its range is at most $\lfloor n/2\rfloor$. This gives the lower bound. In the order $X_0,Y_0,X_1,Y_1,\ldots,X_{n-1},Y_{n-1}$, a cut after $k$ complete pairs has matching size $\min(k,n-k)$. The cut after the following $X_k$ has size $\min(k+1,n-k)$, which proves attainment.

\proofstep{Trees, lower bound}
For $n=1$ the assertion follows by the one-digit rank. Otherwise choose a centroid of the tree with unit weight on each leaf and zero weight elsewhere. One can reach such a vertex by moving toward any component containing more than $n$ leaves until there is none. Its branches partition the legs into $S_1,\ldots,S_b$, where $b\le d$ and $|S_j|\le n$. Let $m=\max_j\nu(S_j)$. If $m\ge n/2$, the lower bound follows. Suppose $m<n/2$.

Each walk $f_{S_j}$ has range at least $n-m$. A rise of this size is impossible, since there are at most $|S_j|/2\le n/2$ positive steps. Thus on some interval $I_j$ of pair positions there is a drop of at least $n-m$. Let $a_j(I)$ count the legs of $S_j$ at positions in $I$. With $L_j=|I_j|$ we have
\[
 L_j\ge n-m,\qquad a_j(I_j)\le L_j-n+m .
\]
The intersection $I_*=\bigcap_j I_j$ has size $k\ge n-2m$ because each interval omits at most $m$ positions at either end. Outside $I_*$ at least one interval misses each position, so $\sum_j L_j\le (b-1)n+k$. Counting the two legs at each position in $I_*$ now gives
\[
 2k\le\sum_j a_j(I_j)\le\sum_j L_j-bn+bm\le k-n+bm.
\]
It follows that $n-2m\le k\le bm-n$, giving $(d+2)m\ge2n$.

\proofstep{Trees, upper bound}
Set $m=\lceil 2n/(d+2)\rceil$. Use a central vertex with one branch for the first $\min(m,\lfloor n/2\rfloor)$ pairs and one for the last $\min(m,\lceil n/2\rceil)$ pairs. The two cuts have matching size at most $m$. Within each branch split its legs into two groups of size at most $m$, each supported on a binary subtree. This bounds all further cuts there by the size of the smaller side. The remaining $2\max(n-2m,0)$ legs fit into at most $d-2$ further groups of at most $m$ individual legs. Attach a binary subtree for each group. Omit empty branches and suppress degree-two vertices as needed. This achieves~\eqref{eq:width}.
\end{proof}

For example, $n=10$ and $d=3$ give a train optimum of $p^5$ and a tree optimum of $p^4$. The latter uses branches containing the first four pairs, the last four pairs and the middle two pairs. The comparison concerns the largest bond dimension. It does not by itself determine the number of gates in a unitary implementation.

\begin{corollary}[Widths with a cutoff]\label{cor:bandwidth}
For $2\le L\le n$ the optimal exponents are
\[
 \log_p D_{\rm train}=\min\{\lceil n/2\rceil,L-1\},\qquad
 \log_p D_d=\min\{\lceil 2n/(d+2)\rceil,L-1\}.
\]
Both exponents equal one for $L=1$.
\end{corollary}
\begin{proof}
The lower bounds follow by applying~\eqref{eq:clip} to a
full-band maximizing cut of each layout. The full-band constructions
also give the first term of each upper bound. To attain the second
term, use the ordering $Y_0,X_0,Y_1,X_1,\ldots,Y_{n-1},X_{n-1}$.
After $k$ complete pairs only the last $L-1$ inputs of the prefix
can meet a future output. After the next $Y_k$, the edge $X_kY_k$
may also cross, but at most $L-2$ earlier inputs can meet outputs
beyond $k$. The train gives a subcubic tree by attaching each leg
to its own path vertex and suppressing degree-two vertices. The
extra leaf cuts have exponent one. For $L=1$ the tensor is a product
of one-digit transforms, for which the same ordering has width $p$.
\end{proof}

\begin{corollary}[Treewidth of the circuit graph]\label{cor:tw}
For one copy and $2\le L\le n$ the graph of Section~\ref{sec:graphs}
satisfies
\[
 2(\tw(G)+1)\ge\min\{\lceil 2n/5\rceil,L-1\}.
\]
\end{corollary}
\begin{proof}
In a width-$w$ tree decomposition, attach a singleton leaf bag
for each terminal to a bag containing it. Split high-degree bags
into subcubic trees of identical copies. Prune leaves other than
the designated terminals and suppress degree-two vertices in the
resulting leaf layout. Each layout edge comes from a decomposition
edge whose endpoint bags intersect in a set $B$ of size at most
$w+1$. Outside $B$ the decomposition assigns vertices to sides
without crossing edges. Place the terminals in $B$ on their
prescribed sides and assign the remaining vertices of $B$ to
minimize the cut. Each of these free vertices meets at most two
crossing edges, since moving it would otherwise improve the cut.
Each terminal has degree one. At most $2|B|$ edges therefore cross.
The rank bound on every layout edge and Corollary~\ref{cor:bandwidth}
with $d=3$ give the result.
\end{proof}

\section{A limitation of flattening lower bounds}\label{sec:barrier}

One could try to improve the gate lower bound by imposing all of the rank constraints at once. We show that linear-size circuits can saturate all these lower
inequalities even after any subset of the legs has been fixed. Here the $2n$ physical legs consist of the $n$ inputs and $n$ outputs of a unitary, one digit per leg.

\begin{theorem}[Maximal ranks under every pinning]\label{thm:barrier}
For every fixed local dimension $p\ge2$, a polynomial-time uniform family of ancilla-free circuits using $O(n)$ two-qudit gates has the following property. Fix any subset of the $2n$ input
and output legs to arbitrary computational basis values. For any
partition of the remaining legs into sets of sizes $a,b$, the
resulting flattening has rank $p^{\min(a,b)}$. All these statements
hold for a single choice of algebraic unitary gates with polynomial
description length.
\end{theorem}

\begin{proof}
We first construct one list of $O(n)$ switches, each settable to the identity or a swap, on the $n$ data wires. Given disjoint sets $A,B$ of wire positions with $|A|=|B|$, the switches can exchange these sets by some bijection while fixing all other positions. The bijection need not be prescribed.

\proofstep{An exchange within a fixed pair of blocks}
An $m$-superconcentrator is a directed acyclic graph with $m$ sources and $m$ sinks in which any equally large subsets of sources and sinks are linked by vertex-disjoint directed paths. We use graphs with at most $Cm$ vertices and edges~\cite{pip,ac}, for an absolute $C$. For uniformity one can take the explicit construction of~\cite[Section~3]{ac} at the next available size in its doubling sequence and use only the needed ports. This changes $C$ by a constant factor.

Partition the wires into a constant number of blocks of size at most $m=\lfloor n/(2C+2)\rfloor$, for sufficiently large $n$. Handle bounded $n$ separately by a fixed list of all possible transpositions, enabling just a disjoint set. Fix an ordered pair of blocks, possibly equal, and disjoint subsets of equal size $k$ in these blocks. Outside the two blocks, assign one distinct data wire to each vertex of two disjoint superconcentrators. There are enough such wires since $2Cm\le n-2m$. Their current states may be arbitrary.

Include switches to move the chosen elements of the first block into distinct sources of the first graph, with one source reserved per position. Do the same for the second subset and the second graph. In each graph, route the selected states to the first $k$ sinks. To implement this with a fixed switch list, scan the edges in topological order of their tails, swapping endpoints exactly on the selected disjoint paths. Swap the first $k$ corresponding sink pairs across the graphs, then undo all routing and source switches in reverse order. This conjugates the sink swaps by a wire permutation, so all wires outside the chosen subsets are restored, even if entangled. The list includes all $m$ possible sink switches and has length $O(m)$.

For general disjoint sets $A,B$, choose any provisional pairing to determine how many elements of each block should go to each other block. Partition $A$ and $B$ accordingly and apply one exchange for each ordered block pair. These exchanges concern disjoint selected subsets. Temporary use of other blocks has no net effect on those blocks. The total length is $O(n)$.

\proofstep{Sorting a constant number of classes}
An exchange list can route one set $A$ to a prescribed set $A'$
of the same size by exchanging $A\setminus A'$ and $A'\setminus A$.
Repeating for a constant number of classes routes them to prescribed
slots, leaving earlier classes in place. The order inside each class
is immaterial. Use such lists before and after a middle layer of
disjoint two-qudit gates. The last list can be run in reverse.

\proofstep{The middle layer}
Let $J$ denote the all-ones $p$ by $p$ matrix. For $p\ge3$ put
$H=I-2J/p$ and $A=J-2I$. For $p=2$ put
\[
 H=\tfrac15\begin{pmatrix}3&4\\4&-3\end{pmatrix},
 \qquad A=\begin{pmatrix}1&1\\1&-1\end{pmatrix}.
\]
In either case $H$ is rational orthogonal with no zero entries
and $A$ is an invertible sign matrix. Let $E(z)$ be diagonal on
pairs $(i,j)$ with entry $1$ if $A_{ij}=1$ and $z$ otherwise.
On each pair use
\[
 B(z)=E(z)(H\otimes H)E(z).
\]
An unpaired slot carries $H$. At $z=1$ we have two independent
one-qudit gates. At $z=-1$, every row and every column reshaped
as a $p$ by $p$ matrix is a nonzero scalar times $A$ with invertible
row and column scalings. In particular, pinning the two outputs
or the two inputs leaves a full-rank two-leg tensor.

\proofstep{One witness for each restricted cut}
Color the input legs and output legs separately by left, right
or pinned. First match as many left inputs with right outputs
as possible, and as many right inputs with left outputs as possible.
Assign these matches to independent $H$ slots. If unmatched free
legs remain on both sides, they must all be inputs or all be
outputs. In the input case, for each additional left-right pair
use a distinct middle gate at $z=-1$ with both outputs pinned.
There are enough pinned outputs since the excess of free inputs
over free outputs equals the number of residual free inputs.
The output case is symmetric. Allocate these two-slot gates first
in the fixed pairing of slots, then place the independent slots.
The sorting lists realize both color assignments. Every leftover
factor has a nonzero entry under any pinning, since $H$ has full
support. The tensor product therefore has one rank-$p$ factor
for each match, giving rank $p^{\min(a,b)}$.

\proofstep{One specialization for all witnesses}
With $W$ denoting swap, use
$\tfrac12(I+W)+\tfrac12 z(I-W)$ for each switch. Its values at $1$
and $-1$ are identity and swap. Every switch and middle gate has
a separate variable, and is unitary when that variable has modulus
one. Each entry of the entire circuit has degree at most two in
each variable. Each witness gives a nonzero polynomial over $\Q$
for some maximal minor with individual degrees at most $2p^n$.

For the $\ell$th variable choose the $\ell$th prime $r_\ell$ and
let $m_\ell$ be its least positive power with
$\varphi(m_\ell)>2p^n$. Set $z_\ell=\exp(2\pi i/m_\ell)$.
The $m_\ell$ are pairwise coprime, so adjoining $z_\ell$ to the
field of the preceding roots has degree $\varphi(m_\ell)$ by
multiplicativity of the cyclotomic degrees. Induction on the
number of variables shows that no nonzero polynomial with the
stated individual degree bounds vanishes at this tuple.
There are $O(n)$ primes to generate and the moduli have $O(n)$
bits for fixed $p$. The circuit and the descriptions of its gates
can be generated in polynomial time.
\end{proof}

This construction satisfies every lower inequality on such ranks
that the Fourier transform satisfies. It leaves open arguments
using rank equalities, singular values or algebraic relations among
the phases.

\section{An elementary planar lower bound for the full binary transform}\label{app:elementary}

We give a second proof of the lower bound in
Theorem~\ref{thm:posttight}. For the full binary transform the
matrix estimate in Section~\ref{windows} lets us avoid the
digit-minor theorem. This argument also gives the branch estimate
used in Proposition~\ref{prop:bb}.

Let $n\ge2$, $b\ge1$, $T=bn$ and $U_b=F_{2^n}^{\otimes b}$.
Consider a planar network with binary edges representing a nonzero
matrix $A$ on $T$ qubits. It has $S$ internal vertices of degree
at most four and $2T$ distinct bit terminals of degree at most one.
Write $\gamma=\gamma(A,U_b)$ as in Section~\ref{sec:approx}.

\begin{lemma}\label{lem:elementary}
There are absolute constants $c,C>0$ such that for every integer
$1\le r\le\max\{1,\lfloor n/80\rfloor\}$,
\[
 S\le cTr\quad\Longrightarrow\quad
 \gamma^2\le\exp\!\left(-T\exp(-Cr^2 2^r)\right).
\]
\end{lemma}
\begin{proof}
\proofstep{Finding parts with few boundary edges}
Call a part good if its number $a$ of input terminals and its number
$e$ of boundary edges satisfy $1\le a\le r$ and $e<a/8$.
Suppose first that $S>T/8$, so the number of vertices is
$P=S+2T\le17S$. Apply the weighted planar separator
theorem~\cite[Theorem~4]{lt} recursively as in
Lemma~\ref{lem:separator}. In a piece with $t>r$ inputs assign
weight $1/t$ to each input and zero elsewhere. Use the underlying
simple graph for separation and keep each separator vertex as a
singleton. Every remaining component has at most $2t/3$ inputs.

At a given scale $r(3/2)^j<t\le r(3/2)^{j+1}$ the pieces being
split are disjoint, so there are at most $T/(r(3/2)^j)$ of them.
By Cauchy--Schwarz the sum of their separator sizes is
$O(\sqrt{PT/r}\,(2/3)^{j/2})$. Every edge between final parts
touches a separator vertex. Counting each such edge twice and
using the degree bound gives total boundary
$O(\sqrt{PT/r})\le T/16$ for sufficiently small $c$.
The parts that fail the test contain at most $T/2$ inputs
altogether. Thus there are at least $T/(2r)$ good parts.

If $S\le T/8$, at least $T-4S\ge T/2$ inputs do not touch an
internal vertex. If at least $T/4$ inputs lie in components
consisting of two inputs, the normalized vector of $A$ factors
across their union and its complement. By unitarity the normalized
vector of $U_b$ has maximally mixed marginal on these inputs.
Projecting onto the corresponding pure factor of $A$ gives
$\gamma^2\le2^{-T/4}$, which suffices after increasing $C$.
Otherwise at least $T/4$ components have one input and no internal
vertex. Each is good.

\proofstep{Choosing digits within a window}
For $n\ge80$ divide each copy into windows of $80r$ consecutive
positions, merging a shorter final window into its predecessor.
Every window has length at least $80r$ and less than $160r$.
Fix a good part. In each window containing $a'>0$ of its inputs
put $m=\lceil a'/4\rceil$ and $d=2^m$. We seek $m$ inputs on one
side of the cut and $m$ outputs on the other.

If at least $a'/2$ positions in the window have their two terminals
on opposite sides, take $m$ such positions with a common orientation.
As in Lemma~\ref{window}, the phase matrix divided by $\sqrt d$
is unitary. Its least singular value after Frobenius normalization
is $2^{-m/2}$.

Otherwise more than $a'/2$ positions have both terminals inside
the part, hence at least $2m-1$ do. Choose a median of these
positions. On the longer side of the median in the window there
are at least $40r$ positions. Skip the nearest $2m+8$ of them.
In the whole window at most $a'+a'/2$ positions have a terminal
inside the part. Since $m\le a'\le r$, at least $m$ positions
with both terminals outside remain on the longer side. Choose $m$
of these and $m$ complete inside positions from the other side,
allowing the median itself. Retain the inputs from the earlier
group and the outputs from the later group.

The gap from the last retained input $i_*$ to the first retained
output $j_*$ is at least $2m+9$. In the notation of the proof of
Lemma~\ref{window}, the phase parameter
$t=2\pi\,2^{1+i_*-j_*}$ satisfies
\[
 4d^2t\le\pi/32<1/8,\qquad t\ge2^{-160r}.
\]
Both node sets have spacing at least $2^{-160r}$.
The inverse Vandermonde estimate in that proof, with the window
length bounded by $160r$, gives least singular value at least
$\exp(-C_0r2^m)$ after Frobenius normalization. Indeed the two
inverse norms are at most $d(2^{160r+1})^{d-1}$ each, and the
diagonal scaling contributes $t^{d-1}/(d-1)!$ to the lower bound.
Increasing $C_0$ covers the first case as well.

\proofstep{Combining windows}
Within each good part keep the orientation with more selected pairs
over all windows and copies, breaking ties arbitrarily. The number
$M$ of pairs left satisfies $e<a/8\le M\le r$. In each copy
process the retained windows from high positions to low. Replace
the inputs in each window by its outputs using its normalized
square matrix. Then insert the phases between those outputs and
the earlier, unprocessed inputs as a diagonal unitary. No phase
joins a later input to an earlier output. The normalizations
multiply to $2^{-M}$, so the product, transposed if necessary,
is the normalized matrix with the inside digits as rows and
the outside digits as columns. Multiplying at most $r$ lower
bounds gives least singular value at least
\[
 \delta=\exp(-C_1 r^2 2^r).
\]

For $2\le n<80$ we have $r=1$, $a=1$ and $e=0$. In the copy
containing the input of the part, another input lies outside.
The chain $Y_0,X_0,Y_1,X_1,\ldots,Y_{n-1},X_{n-1}$ therefore
has an adjacent pair across the cut. Retain one such pair.
Its phase angle is $\pi$ or $\pi/2$, so the normalized two-bit
matrix has least singular value at least $\sin(\pi/8)$.
This gives the same bound after increasing $C_1$.

\proofstep{Separating the selections}
Put $R=\lceil C_2r^2 2^r\rceil$ for a sufficiently large absolute
constant $C_2$. Join two good parts in a conflict graph if a
selected outside terminal of one belongs to the other. This
contributes at most $2r$ to the average degree. Also join parts
if two selected inside terminals, one from each part, lie in the
same copy at distance at most $R+320r$. There are at most two
terminals per position and at most $r$ selected inside terminals
per part, so this adds degree $O(rR)$.

In a random ordering keep each vertex preceding all its neighbors.
The expected number kept is $\sum_v 1/(1+\deg v)$. By convexity
and the $\Omega(T/r)$ good parts, there is an independent set of
size $K\ge c_3T/(r^2R)$. Every selected outside terminal lies
outside the union of the chosen parts. It is within $160r$
positions of its inside partner, so selections of distinct chosen
parts in the same copy are more than $R$ positions apart.

\proofstep{Projecting the slices}
Fix all unselected digits. At each chosen part flatten the
approximating slice with the $M$ selected inside digits as rows.
Summing over the boundary indices gives rank at most $2^e<2^M$.
The orthogonal projections onto these column spaces act on disjoint
sets of digits and their product fixes the slice.

On omitting interactions between selections of different parts,
the normalized target slice is a product of the local vectors up
to one-bit phases and a common scalar of modulus one. After any
product of one-bit unitaries each projection removes squared norm
at least $\delta^2$ in its own factor. The total angle of the
omitted interactions is at most $2\pi Kr2^{-R}$. Expanding them
as in Section~\ref{pack} costs a sum of absolute coefficients at
most $\exp(K\delta^2/8)$ by the choice of $C_2$. Applying the
projections term by term and using Cauchy--Schwarz over the
slices gives
\[
 \gamma\le \exp(K\delta^2/8)(1-\delta^2)^{K/2}
 \le\exp(-3K\delta^2/8).
\]
Substitute the bounds on $K$ and $\delta$ and absorb the factor
$r^2R$ and the absolute constants into $C$.
\end{proof}

\proofstep{Conditioning on success}
Fixing the classical record makes the quantum wiring definite.
Refine the successful records as in Corollary~\ref{cor:post},
using pure product ancillary states and resolving discards in a
product basis. Absorbing one-qubit operations into the wires and
retaining scalar factors gives a network of the stated form with
at most one internal vertex per two-qubit operation.

Let $0<\varepsilon\le\varepsilon_0<1$. Write
$H=\min\{n,\ln(2+\ln(2T/\varepsilon))\}$, which equals $h$ in
\eqref{eq:postscale} for one copy. Take
\[
 r=\max\left\{1,\min\left\{\lfloor n/80\rfloor,
       \left\lfloor\frac{\log_2\log_2(T/\varepsilon)}{8}
       \right\rfloor\right\}\right\}.
\]
Then $r=\Theta(H)$ uniformly as $T$ grows. If $\varepsilon\ge1/T$,
the exponent $T\exp(-Cr^2 2^r)$ in Lemma~\ref{lem:elementary}
is at least $T^{1-o(1)}$. Otherwise
$r^2 2^r=o(\ln(1/\varepsilon))$ and the exponent is at least
$\sqrt\varepsilon$. In both cases, for all sufficiently large $T$,
every nonzero refined successful record with a planar graph and
at most $cTr$ two-qubit operations satisfies
$1-\gamma^2>\varepsilon$. In the second case this uses
$1-e^{-\sqrt\varepsilon}>\varepsilon$ for sufficiently small
$\varepsilon$.

With $N=2^T$, the second-moment argument of Section~\ref{depth}
gives conditional mean at most $(1+1/N)\varepsilon/2$ for
$1-\gamma^2$ on successful records at $I/N$. Hence records with
$1-\gamma^2\le\varepsilon$ have conditional probability at least
$(1-1/N)/2$. This proves the $\Omega(TH)$ lower bound both in
conditional expectation and on the worst successful branch. For
the linear budget of Proposition~\ref{prop:bb}, take a fixed
integer $r>A_0/c$. It is admissible for all sufficiently large
$n$, and Lemma~\ref{lem:elementary} then gives exponential decay
in $T$.

\end{document}